\documentclass[
    11pt,
    a4paper,
    bibliography=totoc
]{scrartcl}

\usepackage[
    colorlinks=true,
    linkcolor=blue!50!black,
    citecolor=blue!50!black,
    urlcolor=blue!50!black
]{hyperref}
\usepackage[T1]{fontenc}
\usepackage{lmodern}
\usepackage{graphicx}%
\usepackage{multirow}%
\usepackage{amsmath,amssymb,amsfonts}%
\usepackage{amsthm}%
\usepackage{mathrsfs}%
\usepackage[title]{appendix}%
\usepackage{xcolor}%
\usepackage{textcomp}%
\usepackage{manyfoot}%
\usepackage{booktabs}%
\usepackage{algorithm}%
\usepackage{algorithmicx}%
\usepackage{algpseudocode}%
\usepackage{listings}%

\usepackage{csquotes}%
\usepackage{tikz}%
\usepackage{import}
\usepackage{subcaption}%
\usepackage{xfrac}
\usepackage{enumitem}%
\usepackage[capitalise,nameinlink]{cleveref}

\usetikzlibrary{calc}
\usetikzlibrary{positioning}
\usetikzlibrary{shadows}

\usepackage{stmaryrd}
\DeclareFontFamily{U}{stmry}{}
\DeclareFontShape{U}{stmry}{m}{n}{
    <-6> stmary5
    <6-7> stmary6
    <7-8> stmary7
    <8-9> stmary8
    <9-10> stmary9
    <10-12> stmary10
    <12-> stmary10
}{}

\usepackage[margin=2.6cm]{geometry}

\usepackage{diagbox}
\usepackage{soul}
\usepackage{csquotes}
\usepackage{graphicx}
\usepackage{url}
\usepackage[export]{adjustbox}
\usepackage{ifthen}
\usetikzlibrary{math}
\usetikzlibrary{patterns}
\usetikzlibrary{decorations.pathmorphing}
\usetikzlibrary{arrows.meta,automata,shadows,shapes,calc}
\usetikzlibrary{intersections}

\tikzset{
    x=1ex, y=1ex,
    >=Stealth,
    hwblock/.style={
        draw,
        rectangle,
        rounded corners=.3,
        thick,
        fill=white,
        drop shadow={shadow xshift=.5ex,shadow yshift=-.5ex},
        font=\sffamily,
        minimum height=5ex,
        align=center
    },
    hwbus/.style={very thick, black!50, >={Classical TikZ Rightarrow[length=3pt]}}
}

\newcommand{\drawshift}[2]{
    \ifthenelse{\equal{#2}{0}}{}{
        \draw[thick, ->, >=latex, blue] (#1) ++(1.6,0.1) -- ++(-3.1,0)
            node[pos=.5, above right, fill=white, inner sep=1pt]
            {\scriptsize #2};
    }
}

\newcommand{\drawsign}[3]{
    \if#3L \def\signxoffset{-1.5} \else \def\signxoffset{1.5} \fi
    \ifthenelse{\equal{#2}{-1}}{\def\signsymbol{-}}{\def\signsymbol{+}}
    \draw (#1) ++(\signxoffset,-1.2) node[red, font=\bfseries] {\scriptsize $\signsymbol$};
}

\newcommand{\addnode}[8]{%
    \node[inner sep=0pt, outer sep=0pt] (#2op) at (#1) {};
    \ifthenelse{\equal{#3}{0} \AND \equal{#4}{0}}{%
        \draw[hwbus] (#2op) -- ++(-2,0) -- ++(0,2) coordinate (#2i0);
        \draw[hwbus] (#2op) -- ++(2,0) -- ++(0,2) coordinate (#2i1);
    }{%
        \path (#2op) ++(-2.5,2) coordinate (#2i0shift);
        \path (#2op) ++(2.5,2) coordinate (#2i1shift);
        \draw[hwbus] (#2op) -- ++(-2.5,0) -- ++(0,4) coordinate (#2i0);
        \draw[hwbus] (#2op) -- ++(2.5,0) -- ++(0,4) coordinate (#2i1);
        \drawshift{#2i0shift}{#3}
        \drawshift{#2i1shift}{#4}
    }
    \drawsign{#2op}{#5}{L}
    \drawsign{#2op}{#6}{R}
    \node (#2) [hwblock, minimum width=6ex, minimum height=3ex, below=\dimexpr\pgfkeysvalueof{/tikz/hwgap}+1ex\relax of #2op] {#7};
    \draw[hwbus, ->] (#2op) -- (#2.north);
    \path (#2.south) ++(0,-1) coordinate (#2o);
    \ifthenelse{\equal{#8}{1}}{
        \draw[hwbus] (#2.south) -- (#2o);
    }{}
}

\newcommand{\addinput}[3]{%
    \node (#2) [hwblock, minimum width=6ex, minimum height=3ex] at (#1) {#3};
    \draw[hwbus, ->] (#2.north) ++(0,2) -- (#2.north);
}

\newcommand{\drawshiftH}[3]{
    \ifthenelse{\equal{#2}{0}}{}{
        \if#3H \def\shiftyoffset{1.3} \else \def\shiftyoffset{-1.3} \fi
        \node at ($(#1) + (-0.8,\shiftyoffset)$) {\scriptsize $\textcolor{blue}{\ll #2}$};
    }
}

\newcommand{\drawsignH}[3]{
    \if#3L \def\signyoffset{-1.5} \else \def\signyoffset{1.5} \fi
    \ifthenelse{\equal{#2}{-1}}{\def\signsymbol{-}}{\def\signsymbol{+}}
    \draw (#1) ++(1.2,\signyoffset) node[red, font=\bfseries] {\scriptsize $\signsymbol$};
}
\tikzset{
    hwgap/.initial=2.2ex 
}

\newcommand{\addnodeH}[8]{%
    \node[inner sep=0pt, outer sep=0pt] (#2op) at (#1) {};
    \ifthenelse{\equal{#3}{0} \AND \equal{#4}{0}}{%
        \draw[hwbus] (#2op) -- ++(0,-2) -- ++(-2,0) coordinate (#2i0);
        \draw[hwbus] (#2op) -- ++(0,2) -- ++(-2,0) coordinate (#2i1);
    }{%
        \path (#2op) ++(-2,-2.5) coordinate (#2i0shift);
        \path (#2op) ++(-2,2.5) coordinate (#2i1shift);
        \draw[hwbus] (#2op) -- ++(0,-2.5) -- ++(-5,0) coordinate (#2i0);
        \draw[hwbus] (#2op) -- ++(0,2.5) -- ++(-5,0) coordinate (#2i1);
        \drawshiftH{#2i0shift}{#3}{H}
        \drawshiftH{#2i1shift}{#4}{B}
    }
    \drawsignH{#2op}{#5}{L}
    \drawsignH{#2op}{#6}{R}
    \node (#2) [hwblock, minimum width=6ex, minimum height=3ex, right=\dimexpr\pgfkeysvalueof{/tikz/hwgap}+1ex\relax of #2op] {#7};
    \draw[hwbus, ->] (#2op) -- (#2.west);
    \path (#2.east) ++(1,0) coordinate (#2o);
    \ifthenelse{\equal{#8}{1}}{
        \draw[hwbus] (#2.east) -- (#2o);
    }{}
}

\newcommand{\interhalfcircle}[3]{%
    \path[name intersections={of=#1 and #2, by=I}];
    \fill[white] (I) circle (3pt);
    \draw[black!50, line width=1.25pt] (I) ++(90+#3:3pt) arc (90+#3:-90+#3:3pt);
    \draw[black!50, line width=1.25pt] ($(I)+(#3:-3pt)$) -- ($(I)+(#3:3pt)$);
}

\newtheoremstyle{thmstyleone}
  {\baselineskip}       
  {\baselineskip}       
  {\itshape}  
  {}          
  {\bfseries} 
  {.}         
  {.5em}      
  {}          

\newtheoremstyle{thmstyletwo}
  {3pt}       
  {3pt}       
  {}          
  {}          
  {\bfseries} 
  {.}         
  {.5em}      
  {}          

\newtheoremstyle{thmstylethree}
  {3pt}       
  {3pt}       
  {\itshape}  
  {}          
  {\bfseries} 
  {.}         
  {.5em}      
  {}          

\tikzstyle{node}=[circle, draw, inner sep=1pt, minimum size=11pt, font=\scriptsize]

\theoremstyle{thmstyleone}%
\newtheorem{theorem}{Theorem}[section]
\newtheorem{proposition}{Proposition}[section]
\newtheorem{lemma}{Lemma}[section]%
\newtheorem{corollary}{Corollary}[section]

\theoremstyle{thmstyletwo}%
\newtheorem{example}{Example}%
\newtheorem{remark}{Remark}%

\theoremstyle{thmstylethree}%
\newtheorem{definition}{Definition}
\newtheorem{decProb}{Decision Problem}%

\title{Reopening Pandora's Box: Complexity Results of Shift-Addition/Subtraction Sequences}
\subtitle{Technical Report}

\newcommand{\ceil}[1]{\left\lceil #1 \right\rceil}

\newcommand{\bigO}{\ensuremath{\mathcal{O}}}
\newcommand{\NP}{\ensuremath{\mathcal{NP}}}

\newcommand{\VC}{\textnormal{VC}}

\newcommand{\Nat}{\ensuremath{\mathbb{N}}}
\newcommand{\Int}{\ensuremath{\mathbb{Z}}}
\newcommand{\Rat}{\ensuremath{\mathbb{Q}}}
\newcommand{\Q}{\mathbb{Q}}
\newcommand{\eval}{\operatorname{eval}}
\newcommand{\supp}{\operatorname{supp}}

\newcommand{\wt}{\operatorname{wt}}
\newcommand{\stage}{\ensuremath{\mathtt{stage}}}
\newcommand{\lsh}[1][]{\ell_{#1}}
\newcommand{\rsh}[1][]{r_{#1}}
\newcommand{\Aop}{\ensuremath{\mathcal{A}}}
\newcommand{\NatPos}{\ensuremath{\mathbb{N}^{*}}}

\newcommand{\charvec}[1]{\ensuremath{\mathbf{1}_{#1}}}

\author{Nicolai Fiege\textsuperscript{1}, Théo Cantaloube\textsuperscript{2}, Martin Lange\textsuperscript{1}, Christine Solnon\textsuperscript{2}}
\date{}

\begin{document}
\maketitle

\noindent \textsuperscript{1)} Nicolai Fiege and Martin Lange are with the Department of Electrical Engineering and Computer Science, University of Kassel, Kassel, Germany.

\noindent \textsuperscript{2)} Théo Cantaloube and Christine Solnon are with Emeraude team, CITI, INSA Lyon and INRIA, Lyon, France.

\noindent Emails: \{nfiege, martin.lange\}@uni-kassel.de, \{theo.cantaloube, christine.solnon\}@insa-lyon.fr

\begin{abstract}
\noindent\textbf{Abstract:} Multiplication by constants is a fundamental operation in digital hardware design, with applications in many different areas.
Costly generic multipliers are commonly replaced by tailored sequences of shift and add/subtract operations, giving rise to the Single Constant, Multiple Constant and Constant Matrix Multiplication (SCM, MCM, CMM) problems, and their pipelined variants (PSCM, PMCM, PCMM) in which operation outputs are registered and leave the same pipeline stage.
Exact synthesis approaches based on SAT, ILP or CP are routinely observed to scale exponentially, and the problems have long been treated as intractable.
The exact complexity classification of the shift-add straight-line program formulation has remained open, though, and the results usually cited as evidence of \NP-hardness concern different computational models or do not transfer by polynomial-time reduction.

Here we close this gap for five problems: we show that CMM, MCM, PMCM, PCMM, and MCM with fixed topology are all \NP-complete.
\NP-hardness of CMM and PCMM hold for targets over binary vectors with only three non-zero entries already, the remaining three hold for targets with three non-zero digits in Canonical Signed Digit representation.
We also show that these restrictions are tight, because the fragment over two non-zeros is decidable in polynomial time.
Hardness therefore does not stem from complexity of the individual targets but rather from the combinatorial structure of the target set and the interaction between the targets.

\end{abstract}
\newpage

\tableofcontents
\newpage


\section{Introduction}
\label{sec:intro}
This paper is concerned with the computational complexity of optimising circuits dedicated to constant multiplication, a fundamental problem in digital hardware design, with applications ranging from digital signal processing and numerical algorithms to artificial neural network inference. In many such applications, the constants are known at synthesis time \cite{tridgell_unrolling_2019, garrido_constant_2021, kumm_design_2022, garrido_uniformly_2025}, allowing hardware implementations to exploit specialized arithmetic structures instead of relying on generic multipliers.

Typically, the goal is to compute the result $y$ of the multiplication of a known matrix $C$ of $M\times N$ integers with an unknown vector $x$, {\em i.e.} $y=Cx$: as values in $C$ are known at design time, we can optimize the circuit that computes~$y$ from $x$.

\begin{example}[From matrix to circuit]
\label{ex:cmm_intro}
As a concrete example, consider $N = 2$ inputs, $M = 2$ outputs and the following matrix of constants
\begin{equation}
\label{eq:cmm_example}
  \begin{bmatrix} y_1 \\ y_2 \end{bmatrix}
  =
  \begin{bmatrix} 5 & 3 \\ 8 & 5 \end{bmatrix}
  \begin{bmatrix} x_1 \\ x_2 \end{bmatrix}.
\end{equation}
We represent the matrix as a set of row vectors, which are usually called \enquote{targets}: $\mathcal C = \{(5,3), (8,5)\}$.

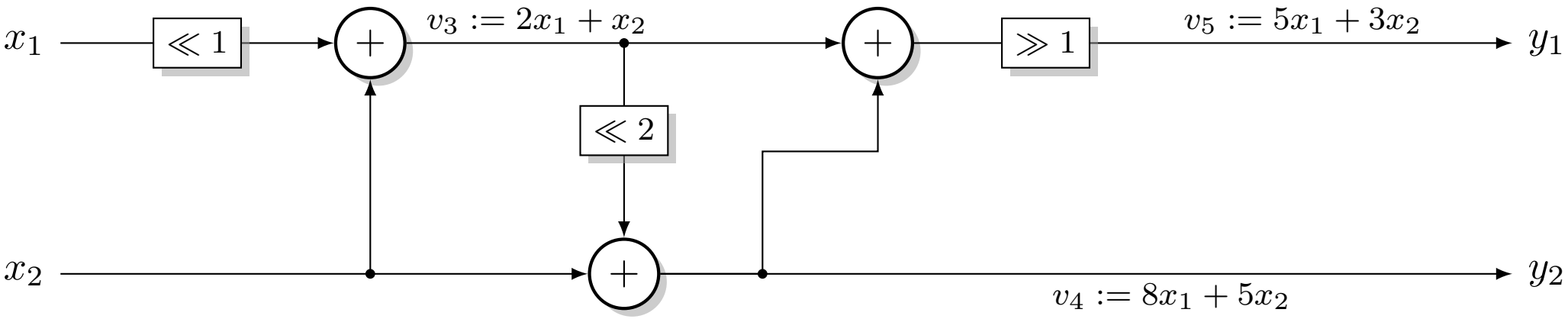
\begin{figure}[btp]
\centering
\begin{tikzpicture}[
    >=latex, x=1.0cm, y=1.25cm,
    font=\small,
    softshadow/.style={drop shadow={shadow xshift=2pt, shadow yshift=-2pt, fill=black!40}},
    adder/.style={draw, circle, thick, fill=white, softshadow, minimum size=6mm, inner sep=0pt},
    sh/.style={draw, rectangle, fill=white, softshadow, font=\scriptsize, inner sep=3.25pt},
    val/.style={font=\scriptsize, inner sep=1pt}
]
\node (x1) at (-0.6, 0.4) {$x_1$};
\node (x2) at (-0.6,-1.2) {$x_2$};

\node[adder] (a1) at (2.4, 0.4) {$+$};
\node[adder] (a2) at (4.6,-1.2) {$+$};
\node[adder] (a3) at (6.8, 0.4) {$+$};

\node (y1) at (12.6, 0.4) {$y_1$};
\node (y2) at (12.6,-1.2) {$y_2$};

\draw[->] (x1) -- node[sh, pos=0.5] {$\ll 1$} (a1);
\draw[->] (2.4,-1.2) -- (a1);
\fill (2.4,-1.2) circle (1.2pt);

\draw[->] (4.6,0.4) -- node[sh, pos=0.45] {$\ll 2$} (a2);
\fill (4.6,0.4) circle (1.2pt);
\draw[->] (x2) -- (a2);

\draw[->] (a1) -- node[val, above=0.25ex, pos=0.3] {$v_3 := 2x_1 + x_2$} (a3);
\draw[->] (a2) -- ++(1.2,0) |- ($(a3.south)+(0,-0.5)$) -- (a3);

\draw[->] (a3) -- node[sh, pos=0.22] {$\gg 1$}
    node[val, above=0.25ex, pos=0.65] {$v_5 := 5x_1 + 3x_2$} (y1);
\draw[->] (a2) -- node[val, below=0.25ex, pos=0.6] {$v_4 := 8x_1 + 5x_2$} (y2);
\fill (5.8,-1.2) circle (1.2pt);
\end{tikzpicture}
\caption{A shift-and-add circuit for the matrix $C$ of Example~\ref{ex:cmm_intro}.
Each circle is an adder, $\ll s$ and $\gg s$ denote left and right shifts by $s$ bit positions.}
\label{fig:cmm_intro_example}
\end{figure}

A circuit that implements the requested computation is given in \cref{fig:cmm_intro_example}.
Instead of dealing with the circuits themselves, we represent them as a series of shift-add operations, called \textit{straight-line program} (SLP).
The SLP corresponding to the circuit of \cref{fig:cmm_intro_example} is:
\begin{align*}
    v_1 \;&:=\; x_1\\
    v_2 \;&:=\; x_2\\
    v_3 \;&:=\; (v_1 \ll 1) + v_2 = 2x_1 + x_2 \\
    v_4 \;&:=\; (v_3 \ll 2) + v_2 = 8x_1 + 5x_2 \\
    v_5 \;&:=\; (v_3 + v_4) \gg 1 = 5x_1 + 3x_2 \\
    y_1 \;&:=\; v_5 \\
    y_2 \;&:=\; v_4 
\end{align*}
where $v_1$ and $v_2$ correspond to input values, $v_3$ to $v_5$ are obtained from previous values by shift-add operations, and each output $y_i$ chooses an appropriate $v_i$.
In general, SLPs with a low number of shift-add operations are preferred due to decreased implementation costs.
\end{example}

This problem of optimising the multiplication of a vector of variables by a matrix of constants is known as the \textit{Constant Matrix Multiplication} (CMM) problem. The special cases where there is only one input variable ({\em i.e.} $N=1$) or only one input and one output variable ({\em i.e.} $N=M=1$) are known as the \textit{Multiple Constant Multiplication} (MCM) and the \textit{Single Constant Multiplication} (SCM) problems, respectively. Finally, we may consider the pipelined versions of MCM and CMM, known as \textit{Pipelined MCM} (PMCM) and \textit{Pipelined CMM} (PCMM) \cite{kumm_2015_dissertation}, where additional buffers are used and constraints are added to synchronize operations.

Numerous exact approaches have been proposed to solve these problems, including formulations based on Boolean Satisfiability (SAT) \cite{fiege_bit-level_2024, fiege_discovering_2026}, Integer Linear Programming (ILP) \cite{kumm_optimal_2018}, Constraint Programming (CP) \cite{cantaloube_2026}, or custom Branch and Bound (BnB) approaches \cite{aksoy_search_2010}.
These approaches usually have exponential run-times with respect to the number of input constants and their bit widths.
For this reason, these problems are widely believed to be computationally intractable.

Existing literature frequently cites classical complexity results on related problems such as Ensemble Computation (EC) \cite{garey_computers_2005}, Addition Sequences (AS) \cite{downey_computing_1981} or Collection of Sums (CoS)~\cite{cappello_complexity_1984}. In particular, many publications reference the work of Cappello and Steiglitz on CoS \cite{cappello_complexity_1984} as evidence of \NP-hardness \cite{gustafsson_towards_2008, Hardieck2018, Bierlee2024, tridgell_unrolling_2019, Kumm2018Ternary, Puschel2005, Zelinski2004, gustafsson_lower_2007, Gustafsson2007Difference, Zhang2015, Merkli2015, Masuda2018, kwan_enhancing_2025, kumm_optimization_2017, fiege_discovering_2026} or \NP-completeness \cite{kumm_optimal_2018, fiege_bit-level_2024, Muller2022, Aksoy2022, kumm_design_2022, de_dinechin_table-based_2019, Binoy2018, Rahmeier2018, Ferradi2018, Zhang2016, Maimut2015, Zhang2014, Aksoy2014Tuto, Aksoy2014Rounded, Aksoy2014Hybrid, Aksoy2013, Aksoy2012Serial, Aksoy2012Complexity, Aksoy2012Linear, Aksoy2012LinearDSP, Aksoy2011Tradeoff, Aksoy2011Hybrid, Aksoy2011Efficient, Aksoy2011Complexity, lopes2011optimallysolvingmcmproblem, Aksoy2010Gate, Jaccottet2010, aksoy_search_2010, Aksoy2009Area, Aksoy2009Design, Aksoy2009VLSI, Aksoy2008BFS, Aksoy2008Approx, Aksoy2008ExactApprox, Aksoy2008Area, Chen2007Cyclotomic, voronenko_multiplierless_2007, Flores2005, Chen2007Reduced, Novo2009, Reznik2007, Gately2012, Wendt2015, Meher2017, Yen2021}.
However, the cited results concern computational models that differ from the shift-add SLP formulations commonly used in hardware synthesis, or even lack a formal proof; we analyze this in detail in \cref{sec:related_work}.

\subsection{Outline}
This technical report is an extended version of a paper presented at FMCAD~2026 \cite{fiege_optimising_2026}, in which the \NP-completeness of CMM was established.
Beyond an improvement of that result, the present report adds four further complexity classifications, for some restricted fragments of MCM, PCMM, and PMCM, all of them within one uniform shift-add SLP model. 
This allows us to tightly identify the source of hardness in this type of SLPs.

The remainder of this article is organized as follows.
In \cref{sec:background}, we introduce the shift-add SLP model, the pipelining framework, and the family of decision problems studied here.
In \cref{sec:related_work}, we discuss related work and in particular why the complexity results usually cited in the hardware synthesis literature do not entail the ones established here. 
We also give an overview of our new complexity results and discuss their relevance.
In \cref{sec:upper_bound}, we settle the upper bounds: all problems studied here are in \NP{} under one standard assumption.
In \cref{sec:cmm,sec:pcmm,sec:mcm,sec:pmcm,sec:mcm-ft}, we give the five reductions establishing \NP-hardness, and in \cref{sec:mcm2} we give deterministic polynomial-time procedures to decide restricted cases of MCM/PMCM and CMM/PCMM.

\subsection{Lean~4 code}\label{sec:lean}
Nearly all proofs in the present document are also formalized as publicly available Lean~4 code:
\url{https://gitlab.uni-kassel.de/uk025743/leancmm}.
Only arguments about deterministic poly-time computability are omitted from Lean and solely argued on paper.
The proofs in this document sometimes vary slightly from their Lean counterparts in favor of a more accessible presentation.

\section{Background} \label{sec:background}

Throughout this article we express a solution to a constant multiplication problem as an SLP with a restricted set of shift--add/subtract operations.
This section fixes the model, adds the pipelining definition on top of it, and derives the family of decision problems whose complexity is settled in \cref{sec:upper_bound,sec:cmm,sec:pcmm,sec:mcm,sec:pmcm,sec:mcm-ft,sec:mcm2}.

\subsection{Notations}
For all $i \leq j \in \mathbb{N}$, we denote by $\llbracket i, j \rrbracket$ the set of all integers ranging from $i$ to $j$, inclusively. For all finite set $A$, we denote its size by $\#A$.
The dimension of vectors is denoted by $N \in \Nat$. Given a vector $v \in \Int^N$, we write $v[i]$ to denote its $i$-th entry, for $i \in \llbracket 1,N\rrbracket$, and 
write $\supp(v) := \{\, i \in\llbracket 1, N\rrbracket \mid v[i] \neq 0 \,\}$ for its \textit{support}. 
Analogously, given an integer $n \ge 1$, we denote by $\supp(n) \subset \Nat$ the set of positions of the 1-bits of the binary representation of $n$, so that $n = \sum_{i \in \supp(n)} 2^i$ and $\#\supp(n)$ is the Hamming weight of $n$.
The two uses of $\supp$ are distinguished by the type of the argument and never occur in the same formula.
For all $A \subseteq \llbracket 1,N \rrbracket$, $\charvec{A} \in \{0, 1\}^N$ denotes its characteristic vector (so that $\supp(\charvec{A})=A$), and $e_i := \charvec{\{i\}}$ denotes the $i$-th standard basis vector.
Finally, $\NatPos := \Nat \setminus \{0\}$ denotes the set of positive integers.

\subsection{Normalising CMM instances} 
\label{sec:normalising_cmm_instances}
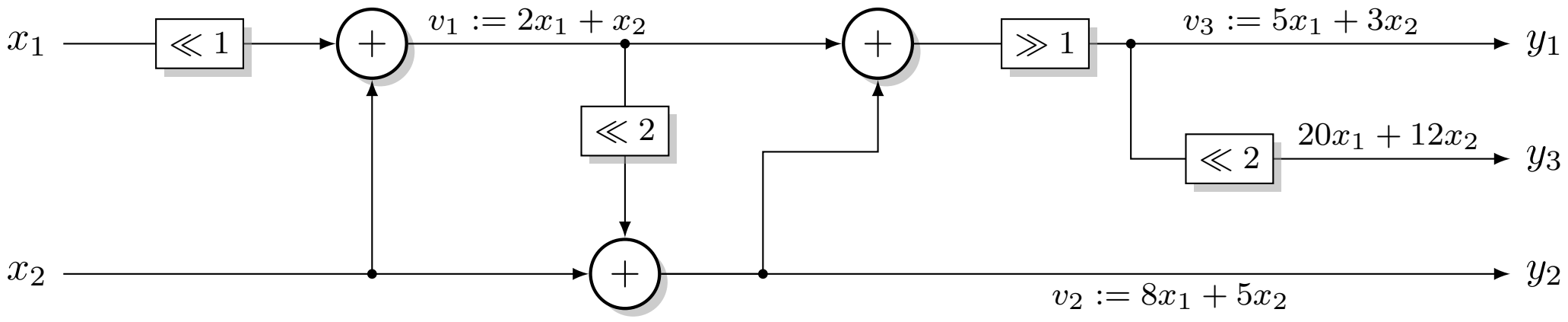
\begin{figure}[tbp]
\centering
\begin{tikzpicture}[
    >=latex, x=1.0cm, y=1.25cm,
    font=\small,
    softshadow/.style={drop shadow={shadow xshift=2pt, shadow yshift=-2pt, fill=black!40}},
    adder/.style={draw, circle, thick, fill=white, softshadow, minimum size=6mm, inner sep=0pt},
    sh/.style={draw, rectangle, fill=white, softshadow, font=\scriptsize, inner sep=3.25pt},
    val/.style={font=\scriptsize, inner sep=1pt}
]
\node (x1) at (-0.6, 0.4) {$x_1$};
\node (x2) at (-0.6,-1.2) {$x_2$};

\node[adder] (a1) at (2.4, 0.4) {$+$};
\node[adder] (a2) at (4.6,-1.2) {$+$};
\node[adder] (a3) at (6.8, 0.4) {$+$};

\node (y1) at (12.6, 0.4) {$y_1$};
\node (y2) at (12.6,-0.4) {$y_3$};
\node (y3) at (12.6,-1.2) {$y_2$};

\draw[->] (x1) -- node[sh, pos=0.5] {$\ll 1$} (a1);
\draw[->] (2.4,-1.2) -- (a1);
\fill (2.4,-1.2) circle (1.2pt);

\draw[->] (4.6,0.4) -- node[sh, pos=0.45] {$\ll 2$} (a2);
\fill (4.6,0.4) circle (1.2pt);
\draw[->] (x2) -- (a2);

\draw[->] (a1) -- node[val, above=0.25ex, pos=0.3] {$v_1 := 2x_1 + x_2$} (a3);
\draw[->] (a2) -- ++(1.2,0) |- ($(a3.south)+(0,-0.5)$) -- (a3);

\draw[->] (a3) -- node[sh, pos=0.22] {$\gg 1$}
    node[val, above=0.25ex, pos=0.65] {$v_3 := 5x_1 + 3x_2$} (y1);
\draw[->] (9.0,0.4) |- node[sh, pos=0.63] {$\ll 2$}
    node[val, above=0.25ex, pos=0.84] {$20x_1 + 12x_2$} (y2);
\fill (9.0,0.4) circle (1.2pt);
\draw[->] (a2) -- node[val, below=0.25ex, pos=0.6] {$v_2 := 8x_1 + 5x_2$} (y3);
\fill (5.8,-1.2) circle (1.2pt);
\end{tikzpicture}
\caption{A shift-and-add circuit for \eqref{eq:cmm_norm_example} based on the solution for Example~\ref{ex:cmm_intro}.
Note that $y_3$ is obtained from $y_1$ by left-shifting by two bits.}
\label{fig:cmm_norm_example}
\end{figure}

Consider again the example from \cref{ex:cmm_intro}, and now suppose that the requested matrix multiplication is
\begin{equation}
\label{eq:cmm_norm_example}
  \begin{bmatrix} y_1 \\ y_2 \\ y_3 \end{bmatrix}
  =
  \begin{bmatrix} 5 & 3 \\ 8 & 5 \\ 20 & 12 \end{bmatrix}
  \begin{bmatrix} x_1 \\ x_2 \end{bmatrix}.
\end{equation}
instead of \eqref{eq:cmm_example}, so $y_3 = 4 \cdot y_1 = y_1 \ll 2$.
Hence, $y_3$ can be obtained by left-shifting $y_1$ by two bits.
Remembering that shift operations are free, we delete all zero-vectors (we do not need any circuitry to compute the value zero) and normalise each matrix row by repeated division by 2 such that they contain at least one odd entry.
That way, \eqref{eq:cmm_norm_example} and \eqref{eq:cmm_example} result in the same set of targets $\mathcal C = \{(5,3), (8,5)\}$ and we can directly construct a solution for \eqref{eq:cmm_norm_example} from \cref{fig:cmm_intro_example}, as shown in \cref{fig:cmm_norm_example}.

This procedure can clearly also be applied if the matrix contains any fractional numbers of the form $2^{-s} c$, where $s \in \Nat$ and $c \in \Int$, and we normalise them by repeated multiplication by 2 until each row is purely integer-valued with at least one odd entry.
In that case, the original targets can be obtained by right-shifting their integer-valued counterparts.
Therefore, the set of admissable $N$-dimensional targets for \emph{circuit synthesis} are the dyadic numbers $\mathbb{Z}[\frac{1}{2}]^N$.
After normalisation, each target vector is guaranteed to be in $\mathbb{Z}^N$ with at least one odd entry.

This is also in accordance with practical approaches for solving MCM and CMM instances \cite{dempster_constant_1994, dempster_use_1995, voronenko_multiplierless_2007, aksoy_search_2010, kumm_optimal_2018, Garcia2022, fiege_bit-level_2024, cantaloube_2026, dempster_towards_2003, gustafsson_low-complexity_2004, kumm_optimization_2017, fiege_discovering_2026}, and it was shown that all resulting circuits can be normalised such that each intermediate result is also odd \cite{dempster_constant_1994}.

\subsection{Straight-line programs} \label{sec:background_slp}

\begin{definition}[Straight-line program (SLP)] \label{def:slp}
    An SLP over $\Int^N$ is a sequence $P = (I_{N+1}, \dots, $ $I_{N+K})$ of instructions. For each $t\in \llbracket N+1,N+K\rrbracket$, instruction $I_t$ is a 5-tuple:
    \begin{equation} \label{eq:instruction_definition}
        I_t = (x_t, y_t, \mathsf{op}_t, \lsh[t], \rsh[t]) \in \llbracket 1, t-1 \rrbracket^2 \times \{\mathsf{add}, \mathsf{sub}_\ell, \mathsf{sub}_r\} \times \mathbb{N}^2
    \end{equation}
    The \textit{length} of $P$, denoted as $\#P$, is $K$.
\end{definition}

SLPs can be executed in order to compute effective vectors with shift-add operations, starting from standard basis vectors, \textit{i.e.}, vectors that contain exactly one~1 and 0s otherwise.

\begin{definition}[Evaluation of an SLP -- $\eval(P)$] \label{def:slp_eval}
    Let $P = (I_{N+1},\dots,I_{N+K})$ be an SLP over $\Int^N$.
    The evaluation of $P$ is the sequence $\eval(P) = (v_1, \dots, v_{N+K})$ such that for $i \in \llbracket 1, N \rrbracket$, $v_i = \charvec{\{i\}}$, and for $t \in \llbracket N+1,N+K \rrbracket$, we obtain $v_{t}$ by applying $\mathsf{op}_t$ and left and right shifts $\lsh[t]$ and $\rsh[t]$ to $v_{x_t}$ and $v_{y_t}$:
    \[
        v_{t} = \begin{cases}
            (2^{\lsh[t]} v_{x_t} + v_{y_t}) / 2^{\rsh[t]} \qquad \text{if } \mathsf{op}_t = \mathsf{add}, \\
            (2^{\lsh[t]} v_{x_t} - v_{y_t}) / 2^{\rsh[t]} \qquad \text{if } \mathsf{op}_t = \mathsf{sub}_\ell, \\
            (v_{x_t} - 2^{\lsh[t]} v_{y_t}) / 2^{\rsh[t]} \qquad \text{if } \mathsf{op}_t = \mathsf{sub}_r.
        \end{cases}
    \]
    We use $\subseteq$ to denote inclusion in $\eval(P)$, \textit{i.e.}, given a finite set ${\cal C}\subset \Int^N$, we write $\mathcal{C} \subseteq \eval(P)$ whenever $\forall \ v \in {\cal C}, \exists \ i \in \llbracket 1, N+K \rrbracket$ s.t.\ $v=v_i$.
    
    If all values in vectors $v_{N+1},\ldots,v_{N+K}$ generated by $P$ are in $\llbracket -2^{W-1},2^{W-1}-1 \rrbracket$ for $W \in \Nat$ then we say that $P$ \textit{works over signed word length} $W$.
    If they are in $\llbracket 0,2^{W}-1 \rrbracket$, then $P$ works over \textit{unsigned word length} $W$.
    In both cases, $\max \{ \lsh[t], \rsh[t] \mid t \in \llbracket N+1,N+K \rrbracket \} \le W$.
\end{definition}

For two vectors $x, y$, we denote by $\Aop(x,y)$ the set of all integral vectors obtained from $x$ and $y$ by one instruction, i.e., by any choice of $\mathsf{op} \in \{\mathsf{add}, \mathsf{sub}_\ell, \mathsf{sub}_r\}$, $\lsh, \rsh \in \Nat$ and of the order of the two operands. Therefore, $v_{t} \in \Aop(v_{x_t}, v_{y_t})$. We extend this notation to sets, such that $\Aop(X,Y) = \bigcup_{x \in X}\bigcup_{y \in Y} \Aop(x,y)$.

\begin{remark}[Choice of the operations] \label{rem:ops}
    The literature usually models one adder by an operation of the form $\Aop = |2^{\ell_1} x \pm 2^{\ell_2} y| / 2^{r}$ on positive odd values~\cite{voronenko_multiplierless_2007}, which is symmetric in its two operands.
    Our instruction format \eqref{eq:instruction_definition} deliberately breaks these symmetries.
    The operand order is significant (e.g., $(v_{x_t} + 2^{\lsh[t]} v_{y_t})/2^{\rsh[t]}$ can only be obtained by exchanging $x_t$ and $y_t$), only one operand carries a left shift, and values are signed instead of being normalised by an absolute value.
    In particular, we do not include the fourth sign combination $(-2^{\lsh[t]} v_{x_t} - v_{y_t})/2^{\rsh[t]}$, \textit{i.e.} $z = (-(x \ll \lsh) - y) \gg \rsh$.
    The instruction format is identical to the one of the conference version~\cite{fiege_optimising_2026}. 
    The symmetric notation $\Aop$ is only used as a shorthand in the proofs.
\end{remark}

\begin{figure}[t]
    \centering
    \begin{tabular}{rlrl}
        &&$\eval(P)=($& $v_1 = (1,0)$, \\
        &&& $v_2 = (0,1)$, \\
        $P=($&$I_3 = (1,2,\mathsf{add},1,0)$, && $v_3 = (2^1v_1 + v_2)/2^0 = (2,1)$, \\
        &$I_4 = (1,3,\mathsf{add},0,0)$, && $v_4 = (2^0v_1+v_3)/2^0 = (3,1)$, \\
        &$I_5 = (4,4,\mathsf{sub}_\ell,3,0)$, && $v_5 = (2^3v_4-v_4)/2^0 = (21,7)$, \\
        &$I_6 = (3,4,\mathsf{add},2,0)$, && $v_6 = (2^2v_3+v_4)/2^0 = (11,5)$, \\
        &$I_7 = (2,5,\mathsf{add},5,0))$ && $v_7 = (2^5v_2+v_5)/2^0 = (21,39))$
    \end{tabular}
    
    \par\vspace{5pt}
    
    \scalebox{0.8}{
    \begin{tikzpicture}
        \addnodeH{-4,1.5}{v1a1}{0}{1}{1}{1}{$v_3=(2,1)$}{1}
    
        \addnodeH{15,6}{v1a2}{0}{0}{1}{1}{$v_4=(3,1)$}{1}
    
        \addnodeH{37,1.5}{v1a3}{2}{0}{1}{1}{$v_6=(11,5)$}{0}
        \addnodeH{37,9}{v2a3}{0}{3}{-1}{1}{$v_5=(21,7)$}{1}
    
        \addnodeH{60,-3}{v1a4}{5}{0}{1}{1}{$v_7=(21,39)$}{0}
    
        \draw (-16,6) node(e1)[hwblock, minimum width=6ex, minimum height=3ex] {$v_1=(1,0)$};
        \draw (-16,-3) node(e2)[hwblock, minimum width=6ex, minimum height=3ex] {$v_2=(0,1)$};
    
        \draw[hwbus, ->] (e1.west)++(-2,0) -- (e1.west);
        \draw[hwbus, ->] (e2.west)++(-2,0) -- (e2.west);
        \draw[hwbus, ->] (v1a3.south) -- ++(0,-2);
        \draw[hwbus, ->] (v1a4.east) -- ++(2,0);
        \draw[hwbus] (e1) -- ++(7,0) coordinate (e1);
        \draw[hwbus] (e2) -- ++(7,0) coordinate (e2);
    
        \draw[hwbus] (e1.east) |- (v1a1i1);
        \draw[hwbus] (e2.east) |- (v1a1i0);
        \draw[hwbus] (v1a1o) |- (v1a2i0);
        \draw[hwbus] (e1.east) |- (v1a2i1);
        \draw[hwbus] (v1a1o) |- (v1a3i0);
        \draw[hwbus] (v1a2o) |- (v1a3i1);
        \draw[hwbus] (v1a2o) |- (v2a3i1);
        \draw[hwbus] (v1a2o) |- (v2a3i0);
        \draw[hwbus] (v2a3o) |- (v1a4i1);
        \draw[hwbus] (e2.east) |- (v1a4i0);
    \end{tikzpicture}
}
    \caption{Top-left: Example of SLP $P$ with $N=2$. Top-right: $\eval(P)$. Bottom: $G_l(P)$. Each vertex $t$ of $G_l(P)$ is represented by a rectangle box labeled with $v_t$; non-zero left shifts $\lsh[t]$ are displayed in blue (all right shifts $\rsh[t]$ are 0 in this example); and red signs $+$ and $-$ indicate whether $\mathsf{op}_t$ is an addition or a subtraction. }
    \label{fig:ex_SLP}
\end{figure}
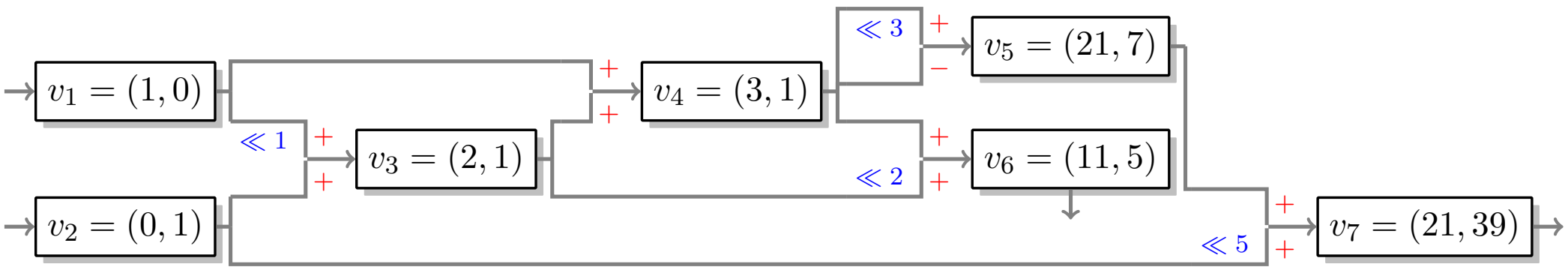

Generally speaking, division operations in the evaluation of an SLP may produce fractional numbers in $\Rat^N$ rather than $\Int^N$.
An SLP $P$ with $\eval(P) \subseteq \Int^N$ is called \textit{well-formed}.
As we can easily transform each non-well-formed SLP into a well-formed one by changing the value of the shifts of the instructions without increasing its length, we will henceforth assume all SLPs to be well-formed (the proof by Demster and Macleod \cite{dempster_constant_1994} can be adapted to our model; the proof in \cref{lem:pmcm_slp_odd} is given for MCM/PMCM, but also works for CMM/PCMM). 
This transformation considerably reduces the size of the search space without losing any information.

Also, we assume that shifts of binary numbers cannot erase 1-bits, \textit{i.e.}, we cannot right-shift a 1-bit beyond the least significant bit. 
Along with the previous remark, this implies that the right shift $\rsh[t]$ of instruction $I_t$ is bounded by $\rsh[t] \leq \nu_2(s_t)$, where $s_t \in \Int^N$ is the result of the shift-add operation before the right shift, and $\nu_2(s_t) := \min\{\nu_2(s[k]) \mid s[k] \neq 0\}$ is the minimum 2-adic valuation of its non-zero entries (for $N = 1$ we have $\nu_2(s) = \min \supp(|s|)$).

Each instruction of an SLP is used to compute a vector from two existing vectors, and this dependency relation between vectors is used to define a multi-graph called {\em adder graph}.

\begin{definition}[Adder graph $G(P)$]
\label{def:adder_graph}
    The adder graph associated with an SLP $P=(I_{N+1},\ldots,$ $I_{N+K})$  over $\mathbb{Z}^N$ is defined by $G(P) = (V,E)$ with $V = \llbracket 1, N+K \rrbracket$, and the multiset of arcs $E=\{\!\{(x_t,t),(y_t,t) \ | \ t \in \llbracket N+1, N+K \rrbracket \}\!\}$. 
\end{definition}
$G(P)$ is acyclic as $x_t<t$ and $y_t<t$ for each $t\in \llbracket N+1,N+K\rrbracket$. Every vertex $t\in \llbracket 1,N \rrbracket$ has no predecessor, whereas every vertex $t\in \llbracket N+1,N+K \rrbracket$ has exactly two incoming arcs (counted with multiplicity, since $x_t = y_t$ is allowed).

\begin{remark}[Adder graphs abstract information contained in SLPs] \label{rem:adder_graph}
    $G(P)$ only represents the \textit{topology} of the straight-line program $P$. 
    Neither the operations $\mathsf{op}_t$ nor the shifts $\lsh[t], \rsh[t]$ or produced vectors $v_t$ are part of it, and the two incoming arcs of a vertex are not ordered, \textit{i.e.} $G(P)$ does \emph{not} distinguish the $x$- from the $y$-operand.
    This is intentional. 
    In MCM-FT (\cref{dp:mcm-ft}) the topology is given and the operations, shifts and operand order are exactly what has to be found.
    In particular, an SLP $P$ with $G(P) = (V,E)$ may realise every vertex by any instruction in $\Aop(\cdot,\cdot)$ of its two predecessors, which re-introduces the operand symmetry broken by \cref{def:slp} (cf.~\cref{rem:ops}).
\end{remark}

\begin{definition}[Labeled adder graph $G_l(P)$]\label{def:labeled_adder_graph}
    The labeled adder graph associated with an SLP $P = (I_{N+1}, \ldots, I_{N+K})$  over $\mathbb{Z}^N$ is defined by $G_l(P) = (G,l)$ where $G = G(P)$ is the adder graph associated with $P$, and $l : V \rightarrow \mathbb{Z}^N$ is the labeling function such that, for each vertex $t\in V$, $l(t)$ is the vector $v_t$ associated with $t$ in $\eval(P)$.
\end{definition}

\begin{remark}[Information contained in a labeled adder graph]\label{rem:labeled_adder_graph}
    $G_l(P)$ allows one to fully reconstitute the initial SLP $P$ in polynomial time, provided that the number of bits used to encode a value is upper bounded by $w$: for each vertex $t\in V$, we can reconstitute the operations $\mathsf{op}_t$ and the shifts $\lsh[t]$ and $\rsh[t]$ by testing all possible combinations until finding one that allows $l(t)$ to be computed from the two parents of $t$. As there are 3 possible operations, and $w$ possible values for $\lsh[t]$ and $\rsh[t]$, there are only ${\cal O}(w^2)$ combinations to test.
\end{remark}
\Cref{fig:ex_SLP} shows an example of an SLP $P$, its evaluation $\eval(P)$ and its labeled adder graph $G_l(P)$.

\subsection{Pipeline stages and depth} \label{sec:background_stage}

Stages of adder graph vertices correspond to longest path lengths, and are used to ensure that pipelines are well-formed.

\begin{definition}[Stages] \label{def:stage}
    Let $P=(I_{N+1},\ldots,I_{N+K})$ be an SLP over $\mathbb{Z}^N$. For each $i\in \llbracket 1, N+K \rrbracket$, the stage of $i$, denoted $\stage(i)$, is the length of the longest path in $G(P)$ ending at $i$. 
    We use $\stage(t)$, $\stage(I_t)$ and $\stage(z_t)$ interchangeably depending on context; they all represent the same value.
    Stages of inputs are fixed at zero.
    The stage of $P$ corresponds to the depth of $G(P)$ and is the maximum stage:
    \begin{equation*}
        \stage(P) := \max_{i\in \llbracket 1,N+K\rrbracket} \stage(i).
    \end{equation*} 
    For each stage $k\in \llbracket 0, \stage(P)\rrbracket$, the \textit{stage-$k$ values} of $P$ are the vectors produced at stage $k$:
    \begin{equation*}
        \sigma_k(P) := \{\, v_i \mid  \stage(i) = k \,\}.
    \end{equation*}
\end{definition}

In the example of \cref{fig:ex_SLP}, we have $\stage(1) = \stage(2) = 0$, $\stage(3)=1$, $\stage(4)=2$, $\stage(5)=\stage(6)=3$, and $\stage(7)=4=\stage(P)$. Also, $\sigma_0(P) = \{(1,0),(0,1)\}$, $\sigma_1(P)=\{(2,1)\}$, $\sigma_2(P)=\{(3,1)\}$, $\sigma_3(P) = \{(21,7),(11,5)\}$, and $\sigma_4(P)=\{(21,39)\}$.

In the unpipelined setting, $\stage(P)$ bounds the critical path delay of the circuit from above.
In the pipelined setting, $\stage(i)$ is the stage in which vector $v_i$ becomes available, and $\stage(P)$ is the number of pipeline stages, \textit{i.e.} the latency of the circuit in clock cycles.
Both readings motivate an upper bound $X$ on $\stage(P)$, which we shall attach as an optional parameter to the decision problems defined in \cref{sec:background_problems}.

A pipelined circuit additionally respects the two following conditions:
\begin{definition}[Pipeline] \label{def:wf_pipe}
    Let $\mathcal{C}$ be a set of target vectors.
    An SLP $P$ is \textit{pipelined} with respect to $\mathcal{C}$ if the two operands of each instruction $I_t = (x_t, y_t, \mathsf{op}_t, \lsh[t], \rsh[t])$ of $P$ have the same stage, {\em i.e.}, 
    \begin{equation} \label{eq:wf_pipe_operands}
        \stage(x_t) = \stage(y_t)
    \end{equation}
    and if all targets are produced within the same stage, {\em i.e.}, 
    \begin{equation} \label{eq:wf_pipe_targets}
        \exists \ k \in \llbracket 0, \stage(P) \rrbracket, \ \mathcal{C} \subseteq \sigma_k(P) .
    \end{equation}
\end{definition}

\begin{remark}[Parent stages]
    Note that, as $x_t$ and $y_t$ are parents of $t$ in the adder graph, and the length of the longest path that ends on $t$ is equal to the length of the longest path that ends on one of its parents plus one, we have $\stage(x_t) = \stage(y_t) = \stage(t)-1$.
\end{remark}

\begin{remark}[Well-formed targets in literature]
    Previous work on pipelined constant multiplication required that the targets are produced in the last stage \cite{kumm_pipelined_2012, kumm_fir_2013, garcia_multiple_2023}; our definition is slightly more permissive in that regard and the two definitions always agree for minimal SLPs (otherwise all instructions in stages greater than the $k$ from \eqref{eq:wf_pipe_targets} could be deleted).
    Additionally, the reductions used to prove \NP-hardness of pipelined constant multiplication problems in \cref{sec:pcmm} and \cref{sec:pmcm} also force all targets to be produced in the last stage.
\end{remark}

The SLP example of \cref{fig:ex_SLP} is not a valid pipeline because Condition \eqref{eq:wf_pipe_operands} is not satisfied for $I_4$, $I_6$, and $I_7$. 
Also, if ${\mathcal C}=\{(11,5),(21,39)\}$, then the pipeline is not well-formed because $(11,5)$ belongs to $\sigma_3(P)$ whereas $(21,39)$ belongs to $\sigma_4(P)$.

\begin{remark}[Re-alignment registers are expressible] \label{rem:delay}
    Conditions \eqref{eq:wf_pipe_operands} and \eqref{eq:wf_pipe_targets} are restrictions that can always be met by increasing the SLP length. Indeed, the instruction $(x, x, \mathsf{sub}_\ell, 1, 0)$ evaluates to $2 v_x - v_x = v_x$ and has stage $\stage(x) + 1$, \textit{i.e.} it implements a pure delay register.
    Hence any non-pipelined adder graph can be turned into a pipelined one by inserting delays, at a cost of one instruction per delay.
    Similarly, if $\mathcal{C}\subseteq \eval(P)$ but some targets of $\cal C$ are produced at an earlier stage than others, we can delay the production of early-stage targets to produce all targets within the same stage.
\end{remark}

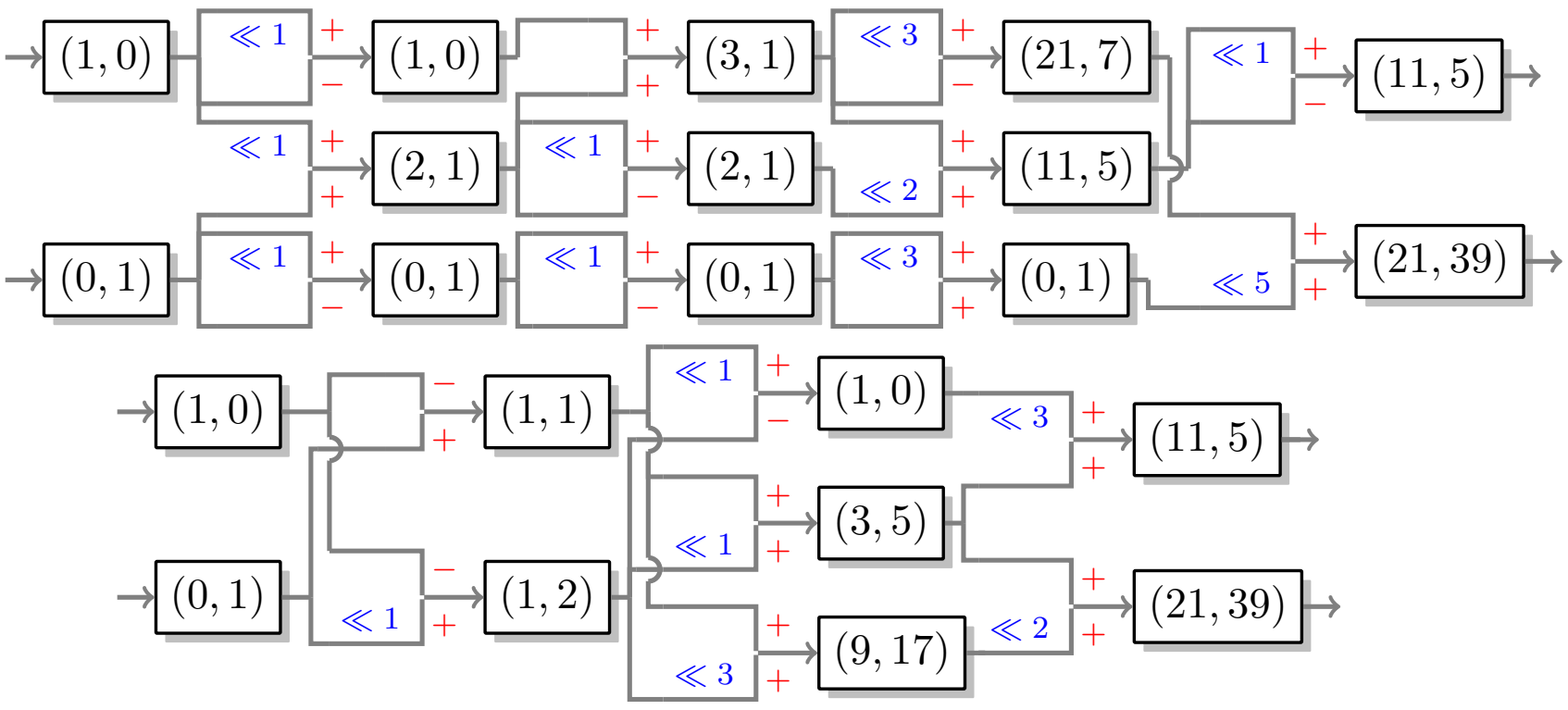
\begin{figure}[t]
    \centering
    \scalebox{0.8}{
    \begin{tikzpicture}
        \begin{scope}[yshift=3cm, xshift=-1cm]
            \addnodeH{-5,6}{v1a1}{0}{1}{-1}{1}{$(1,0)$}{1}
            \addnodeH{-5,0}{v2a1}{0}{1}{1}{1}{$(2,1)$}{1}
            \addnodeH{-5,-6}{v3a1}{0}{1}{-1}{1}{$(0,1)$}{1}
        
            \addnodeH{12,6}{v1a2}{0}{0}{1}{1}{$(3,1)$}{1}
            \addnodeH{12,0}{v2a2}{0}{1}{-1}{1}{$(2,1)$}{1}
            \addnodeH{12,-6}{v3a2}{0}{1}{-1}{1}{$(0,1)$}{1}
            
            \addnodeH{29,6}{v1a3}{0}{3}{-1}{1}{$(21,7)$}{1}
            \addnodeH{29,0}{v2a3}{2}{0}{1}{1}{$(11,5)$}{1}
            \addnodeH{29,-6}{v3a3}{0}{3}{1}{1}{$(0,1)$}{1}
            
            \addnodeH{48,5}{v1a4}{0}{1}{-1}{1}{$(11,5)$}{0}
            \addnodeH{48,-5}{v2a4}{5}{0}{1}{1}{$(21,39)$}{0}
    
            \draw (-16,-6) node(e2)[hwblock, minimum width=6ex, minimum height=3ex] {$(0,1)$};
            \draw (-16,6) node(e1)[hwblock, minimum width=6ex, minimum height=3ex] {$(1,0)$};
        
            \draw[hwbus, ->] (e1.west)++(-2,0) -- (e1.west);
            \draw[hwbus, ->] (e2.west)++(-2,0) -- (e2.west);
            \draw[hwbus, ->] (v1a4.east) -- ++(2,0);
            \draw[hwbus, ->] (v2a4.east) -- ++(2,0);
            \draw[hwbus] (e1) -- ++(5,0) coordinate (e1);
            \draw[hwbus] (e2) -- ++(5,0) coordinate (e2);
            \draw[hwbus, name path=v2a3zigouigoui] (v2a3o) -- ++(1,0) coordinate (v2a3o);
                  
            \draw[hwbus] (e1.east) |- (v1a1i0);
            \draw[hwbus] (e1.east) |- (v1a1i1);
            \draw[hwbus] (e2.east) |- (v2a1i0);
            \draw[hwbus] (e1.east) |- (v2a1i1);
            \draw[hwbus] (e2.east) |- (v3a1i0);
            \draw[hwbus] (e2.east) |- (v3a1i1);
    
            \draw[hwbus] (v1a1o) |- (v1a2i1);
            \draw[hwbus] (v2a1o) |- (v1a2i0);
            \draw[hwbus] (v2a1o) |- (v2a2i0);
            \draw[hwbus] (v2a1o) |- (v2a2i1);
            \draw[hwbus] (v3a1o) |- (v3a2i1);
            \draw[hwbus] (v3a1o) |- (v3a2i0);
            
            \draw[hwbus] (v1a2o) |- (v1a3i0);
            \draw[hwbus] (v1a2o) |- (v1a3i1);
            \draw[hwbus] (v1a2o) |- (v2a3i1);
            \draw[hwbus] (v2a2o) |- (v2a3i0);
            \draw[hwbus] (v3a2o) |- (v3a3i0);
            \draw[hwbus] (v3a2o) |- (v3a3i1);
            
            \draw[hwbus] (v2a3o) |- (v1a4i0);
            \draw[hwbus] (v2a3o) |- (v1a4i1);
            \draw[hwbus] (v3a3o) |- (v2a4i0);
            \draw[hwbus, name path=v1a3v2a4] (v1a3o) |- (v2a4i1);
            \interhalfcircle{v2a3zigouigoui}{v1a3v2a4}{0}
        \end{scope}
    
        \addnodeH{-5,-5}{v1a1}{1}{0}{1}{-1}{$(1,2)$}{1}
        \addnodeH{-5,5}{v2a1}{0}{0}{1}{-1}{$(1,1)$}{1}
    
        \addnodeH{13,-8}{v1a2}{3}{0}{1}{1}{$(9,17)$}{1}
        \addnodeH{13,-1}{v2a2}{1}{0}{1}{1}{$(3,5)$}{1}
        \addnodeH{13,6}{v3a2}{0}{1}{-1}{1}{$(1,0)$}{1}
        
        \addnodeH{30,-5.5}{v1a3}{2}{0}{1}{1}{$(21,39)$}{0}
        \addnodeH{30,3.5}{v2a3}{0}{3}{1}{1}{$(11,5)$}{1}

        \draw (-16,-5) node(e2)[hwblock, minimum width=6ex, minimum height=3ex] {$(0,1)$};
        \draw (-16,5) node(e1)[hwblock, minimum width=6ex, minimum height=3ex] {$(1,0)$};
    
        \draw[hwbus, ->] (e1.west)++(-2,0) -- (e1.west);
        \draw[hwbus, ->] (e2.west)++(-2,0) -- (e2.west);
        \draw[hwbus, ->] (v1a3.east) -- ++(2,0);
        \draw[hwbus, ->] (v2a3.east) -- ++(2,0);
        \draw[hwbus] (e1) -- ++(6,0) coordinate (e1);
        \draw[hwbus] (e2) -- ++(5,0) coordinate (e2);
        \draw[hwbus] (v2a1o) -- ++(1,0) coordinate (v2a1o);
              
        \draw[hwbus, name path=e1v1a1] (e1.east) |- (v1a1i1);
        \draw[hwbus] (e2.east) |- (v1a1i0);
        \draw[hwbus] (e1.east) |- (v2a1i1);
        \draw[hwbus, name path=e2v2a1] (e2.east) |- (v2a1i0);
        \interhalfcircle{e1v1a1}{e2v2a1}{0}

        \draw[hwbus] (v1a1o) |- (v1a2i0);
        \draw[hwbus, name path=v2a1v1a2] (v2a1o) |- (v1a2i1);
        \draw[hwbus, name path=v1a1v2a2] (v1a1o) |- (v2a2i0);
        \draw[hwbus] (v2a1o) |- (v2a2i1);
        \draw[hwbus] (v2a1o) |- (v3a2i1);
        \draw[hwbus, name path=v1a1v3a2] (v1a1o) |- (v3a2i0);
        \interhalfcircle{v2a1v1a2}{v1a1v3a2}{0}
        \interhalfcircle{v2a1v1a2}{v1a1v2a2}{0}
        
        \draw[hwbus] (v1a2o) |- (v1a3i0);
        \draw[hwbus] (v2a2o) |- (v1a3i1);
        \draw[hwbus] (v3a2o) |- (v2a3i1);
        \draw[hwbus] (v2a2o) |- (v2a3i0);
    \end{tikzpicture}
}
    \caption{Top: Adder graph obtained from the SLP of \cref{fig:ex_SLP} by delaying the production of $v_1$, $v_2$, $v_3$, and $v_6$ to obtain a pipelined adder graph for ${\cal C} = \{(11,5),(21,39)\}$. The corresponding SLP has 11 instructions.
    Bottom: Pipelined adder graph for ${\cal C} = \{(11,5), (21,39)\}$. The corresponding SLP has 7 instructions.}
    \label{fig:ex_PCMM}
\end{figure}

For example, we display in \cref{fig:ex_PCMM} the adder graph obtained from the SLP of \cref{fig:ex_SLP} by delaying instructions to obtain a pipeline with respect to ${\cal C}=\{(11,5),(21,39)\}$. This increases the number of instructions by 6, and an adder graph with fewer instructions is displayed in the bottom part of the figure.
    
This is precisely why PMCM and PCMM are not simply special cases of MCM and CMM, and why the tight instruction budgets in the reductions of \cref{sec:pcmm} and \cref{sec:pmcm} have to account for the possibility of such delays.

\subsection{The decision problems} \label{sec:background_problems}

Even though synthesizing constant multiplication circuits is ultimately an optimization problem in which the goal is to find the \textit{shortest} SLP realizing the required multiplication, we phrase it as a decision problem by parameterizing it over the length of SLPs.
This is in accordance with previous work \cite{kumm_optimization_2017, fiege_discovering_2026} in this area and standard practice in complexity analysis.
The same is true for the minimization of the adder stages.

\begin{decProb}[Constant Matrix Multiplication (CMM)] \label{dp:cmm}~
    \begin{description}
        \item[Input:] A dimension $N \in \Nat$, a length $K \in \Nat$ and a finite set $\mathcal{C} \subset \Int^N$ of target vectors such that each vector in ${\cal C}$ contains at least one odd value and is distinct from all standard basis vectors.
        \item[Question:] Is there an SLP $P$ over $\Int^N$ of length at most $K$ such that $\mathcal{C}\subseteq \eval(P)$?
    \end{description}
\end{decProb}

It might be tempting to assume that $N$ and $K$ must be encoded in unary because a witness to \cref{dp:cmm} (i.e., an SLP together with its evaluation) has a size linear in both $N$ and $K$, but this will be shown to be unnecessary.
The parameters' encodings are discussed in detail in \cref{sec:upper_bound}.

Standard basis vectors obviously always belong to $\eval(P)$, so they can be discarded from $\mathcal{C}$.
The parity condition is more interesting and directly follows from the normalisation of CMM instances discussed in \cref{sec:normalising_cmm_instances}

MCM is obtained from \cref{dp:cmm} by restricting the dimension to $N = 1$: the single standard basis vector of $\Int^1$ is the number $1$, and normalisation conditions of \cref{dp:cmm} degenerate to \enquote{odd and different from~$1$}.
Literature on MCM circuit optimization usually restricts all targets and all intermediate values to $\Nat$ instead of $\Int$ (i.e., all numbers are nonnegative).
This is motivated by the observation that MCM circuits are usually embedded into surrounding systems (e.g. as part of the multiplier block of a digital filter \cite{kumm_design_2022}), and negative values can be obtained from positive ones \enquote{for free}, for example, by turning an adder from the surrounding system into a subtracter.
This restricts the search space to be explored by an optimizer even further.

We intentionally avoid this restriction due to the following reasons.
First of all, this would make MCM not a proper special case of CMM anymore, as CMM permits, and even requires, negative numbers.
For example, the target $\mathcal C = \{(7, -13)\}$ cannot be constructed from the value $(7, 13)$, since multiplication by $-1$ would turn it into $(-7, -13)$, instead.
Furthermore, the proof of \NP-hardness of integer-valued MCM also works for the positives-only case.
The reductions in \cref{sec:pmcm}--\cref{sec:mcm} never produce negative targets, and the SLPs constructed for the completeness direction only produce positive intermediates.
Additionally, the soundness proofs directly translate to $\Nat$-only MCM since they work over $\Int$ and $\Nat \subset \Int$, so they can directly be applied.
It should only be noted that some cases in the case splits become obsolete when working over $\Nat$.

\begin{decProb}[Multiple Constant Multiplication (MCM)] \label{dp:mcm}~
    \begin{description}
        \item[Input:] A length $K \in \Nat$ and a finite set $\mathcal{C} \subset \Int$ of odd target numbers different from~$1$.
        \item[Question:] Is there an SLP $P$ over $\Int$ such that $\#P \leq K$ and $\mathcal{C}\subseteq \eval(P)$?
    \end{description}
\end{decProb}

Sum of product (SoP) and SCM are obtained from CMM and MCM, respectively, by restricting the cardinality of $\cal C$ to 1. We do not study these problems in this article.

The depth-bounded variants $\mathrm{CMM}_X$ and $\mathrm{MCM}_X$ are obtained from \cref{dp:cmm} and \cref{dp:mcm} by adding a depth bound $X \in \Nat$ to the problem instance and requiring $\stage(P) \le X$, but \textit{without} imposing the pipeline conditions~\eqref{eq:wf_pipe_operands} and~\eqref{eq:wf_pipe_targets}. 
The idea behind such a variant is that circuits with low adder depth have a shorter critical path delay together with reduced glitches, and hence yield higher operating frequencies and lower power consumption \cite{dempster_designing_2002, faust_minimal_2010, fiege_discovering_2026}.
We also do not study these two variants here.

MCM-FT is obtained from \cref{dp:mcm} by fixing the topology of the adder graph $(V,E)$ (cf.~\cref{def:adder_graph}). 
In this case, the SLP budget $K$ is no longer an input parameter as it is derived from the number of vertices of the adder graph: the SLP has $K = \#V-1$ instructions, one for each vertex except the input vertex.
We define the predecessors for each vertex via two functions $f, g$:

\begin{decProb}[Multiple Constant Multiplication with fixed topology (MCM-FT)] \label{dp:mcm-ft}~
    \begin{description}
        \item[Input:] Two functions $f, g : \llbracket N+1, N+K \rrbracket \rightarrow \llbracket 1, N+K \rrbracket$ such that $\forall \ t \in \llbracket N+1, N+K \rrbracket, \ f(t), g(t) < t$, and a finite set $\mathcal{C} \subset \Int$ of odd target numbers different from~$1$.
        \item[Question:] Is there an SLP $P$ over $\Int$ such that $\forall \ t \in \llbracket N+1, N+K \rrbracket, \ \{ f(t), g(t) \} = \{ x_t, y_t \}$ and $\mathcal{C}\subseteq \eval(P)$?
    \end{description}
\end{decProb}

We cannot entirely break symmetries by, for instance, imposing $f(t) = x_t$ and $g(t) = y_t$ because $x_t$ and $y_t$ play asymmetric roles.
Let us define $V = \llbracket 1, N + K \rrbracket$ and $A = \{ (f(t), t), (g(t),t) \mid t \in \llbracket N+1, N+K \rrbracket \}$.
Then, the constraints in \cref{dp:mcm-ft} relating $f$ and $g$ to $x$ and $y$ are equivalent to requiring that $G(P)=(V,A)$. This formulation simplifies the verification process, as it avoids the need to solve a graph isomorphism problem.

Finally, PCMM and PMCM are obtained from \cref{dp:cmm} and \cref{dp:mcm}, respectively, by adding depth bounds and pipelining constraints.

\begin{decProb}[Pipelined Constant Matrix Multiplication (PCMM)] \label{dp:pcmm}~
    \begin{description}
        \item[Input:] A dimension $N \in \Nat$, a length $K \in \Nat$, a depth $X \in \Nat$ and a finite set $\mathcal{C} \subset \Int^N$ of target vectors, each containing at least one odd entry.
        \item[Question:] Is there a pipelined SLP $P$ with respect to $\mathcal{C}$ over $\Int^N$ such that $\#P \leq K$, $\stage(P) \leq X$ and $\mathcal{C} \subseteq \eval(P)$?
    \end{description}
\end{decProb}

\begin{decProb}[Pipelined Multiple Constant Multiplication (PMCM)] \label{dp:pmcm}~
    \begin{description}
        \item[Input:] A length $K \in \Nat$, a depth $X \in \Nat$ and a finite set $\mathcal{C} \subset \Int$ of odd target numbers.
        \item[Question:] Is there a pipelined SLP $P$ with respect to $\mathcal{C}$ over $\Int$ such that $\#P \leq K$, $\stage(P)\leq X$ and $\mathcal{C} \subseteq \eval(P)$?
    \end{description}
\end{decProb}

Some comments on the pipelined problems:
\begin{enumerate}[label=(\arabic*)]
    \item In contrast to \cref{dp:cmm} and \cref{dp:mcm}, basis vectors---and in particular the number $1$ when $N=1$---are admissible targets.
    Indeed, in the pipelined setting, requesting $\charvec{\{i\}} \in \mathcal{C}$ means that the corresponding output must either be delayed appropriately or re-computed so that it arrives in the same pipeline stage as the other non-trivial targets.
    \item There are instances for which MCM admits a solution but not PMCM, because the stage constraints of PMCM cannot be satisfied.
    Conversely, solutions of PMCM with $1 \notin \mathcal C$ are always solutions of MCM.
    The same holds for CMM vs. PCMM whenever unit vectors are not in $\mathcal C$.
    \item In a minimal SLP $P$, any instruction $I_t$ that produces a non-target vector $v_t\not\in{\cal C}$ is such that $\stage(t)<\stage(P)$ (as whenever $\stage(t)=\stage(P)$, $v_t$ is not used to produce vectors and therefore $I_t$ can be removed from $P$ without affecting the generated targets).
\end{enumerate}

\subsection{Canonical Signed Digit representation} \label{sec:background_csd}

Three of the five reductions (\cref{sec:pmcm,sec:mcm,sec:mcm-ft}) produce scalar targets, and their hardness statements are parameterized by the number of non-zero digits of the targets in \textit{Canonical Signed Digit} (CSD) representation.
A Signed Digit (SD) representation of $n \in \Int$ is a sequence of digits
\begin{align}
    d_i \in \{0,1,-1\} && \text{such that} && n = \sum_i d_i 2^i .
\end{align}
We often use the abbreviation $\bar{1} := -1$.
A CSD representation of $n$ is an SD representation of $n$ such that no two non-zero digits are adjacent.
Every integer has a unique CSD representation, and among all signed-digit representations it minimizes the number of non-zero digits \cite{Hewlitt2000}.

A simple polynomial algorithm can be used in order to compute a CSD representation. The key idea is based on the following equalities: $11 = 10\bar{1}$, $\bar{1}\bar{1} = \bar{1}01$, $1\bar{1} = 1$ and $\bar{1}1 = \bar{1}$.
Let us consider $23 = 10111_{bin}$:
\begin{equation*}
    10111 = 10100 + 11 = 10100 + 10\bar{1} = 1100\bar{1} = 11000 + \bar{1} = 10\bar{1}000 + \bar{1} = 10\bar{1}00\bar{1} 
\end{equation*}
This algorithm---successively replacing pairs of non-zero digits from right to left and propagating carries---may also be used to compute a CSD representation from an SD one.
For any number $n \in \Int$, we denote the number of non-zero digits of its CSD representation via $\wt(n)$.
If $n$ is a vector $n \in \Int^N$, then the CSD weight is defined as the sum of all individual weights of its entries:
\[
\wt(n) := \sum_{i=1}^N \wt(n[i]) .
\]

\begin{figure}
    \centering
    \scalebox{0.8}{
    \begin{tikzpicture}[x=1ex, y=1ex, >=Stealth,
        v/.style={draw, rounded corners=1pt, minimum height=3ex, minimum width=4.5ex, inner sep=2pt, font=\small},
        a/.style={->, thick, black!60},
        op/.style={font=\scriptsize, inner sep=1pt},
        ttl/.style={font=\small\bfseries}]
        \node[font=\small] at (42,15) {$c  = 217 = (11011001)_2 = (100\bar{1}0\bar{1}001)_{\mathrm{CSD}} = 2^8 - 2^5 - 2^3 + 1$};
        \node[ttl] at (25,9) {Trivial (3 adders)};
        \addnodeH{10,3}{a1}{8}{0}{1}{1}{$257$}{1}
        \addnodeH{26,3}{a2}{5}{0}{-1}{1}{$225$}{1}
        \addnodeH{42,3}{a3}{3}{0}{-1}{1}{$217$}{0}
        \draw (-1,3) node(e1)[hwblock, minimum width=6ex, minimum height=3ex] {$1$};
    
        \draw[hwbus, ->] (e1.west)++(-2,0) -- (e1.west);
        \draw[hwbus] (e1) -- ++(5,0) coordinate (e1);
        \draw[hwbus, ->] (a3.east) -- ++(2,0);
              
        \draw[hwbus] (e1.east) |- (a1i0);
        \draw[hwbus] (e1.east) |- (a1i1);
        \draw[hwbus] (e1.east) |- (a2i0);
        \draw[hwbus] (a1o) |- (a2i1);
        \draw[hwbus] (e1.east) |- (a3i0);
        \draw[hwbus] (a2o) |- (a3i1);

        \begin{scope}[xshift=64ex]
            \node[ttl] at (17,9) {Optimal (2 adders)};

            \addnodeH{10,3}{a1}{3}{0}{1}{-1}{$7$}{1}
            \addnodeH{26,3}{a2}{5}{0}{1}{-1}{$217$}{0}
            \draw (-1,3) node(e1)[hwblock, minimum width=6ex, minimum height=3ex] {$1$};
        
            \draw[hwbus, ->] (e1.west)++(-2,0) -- (e1.west);
            \draw[hwbus] (e1) -- ++(5,0) coordinate (e1);
            \draw[hwbus, ->] (a2.east) -- ++(2,0);
                  
            \draw[hwbus] (e1.east) |- (a1i0);
            \draw[hwbus] (e1.east) |- (a1i1);
            \draw[hwbus] (a1o) |- (a2i0);
            \draw[hwbus] (a1o) |- (a2i1);
        \end{scope}
    \end{tikzpicture}
}
    \caption{Top: Example of binary constant $c = 217$ with 5 non-zero bits, together with its CSD representation with $\wt(217)=4$ ($\bar{1}$ denotes the digit $-1$). Bottom left: Trivial adder graph with 3 adders that produces $c$ by adding/subtracting a shifted 1 for each non-zero digit except for the first one. Bottom right: Optimal adder graph with 2 adders that produces $c = 7 \cdot 31$.}
    \label{fig:ex-csd}
\end{figure}
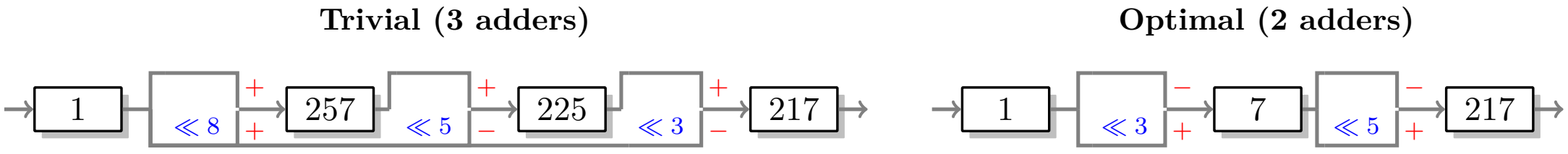

In hardware synthesis, the CSD weight (i.e., the number of non-zero CSD digits of a given number) can be seen as a measure of its \enquote{arithmetic width}: given the CSD representation of a non-negative constant $c$ with $\wt(c) = d$ non-zero digits, a trivial SLP of length $d-1$ is obtained by adding (resp. subtracting) a shifted 1 for each 1 (resp. $-1$) of $c$'s CSD representation but the first one. 
If $c$ is negative, one more instruction is needed in case no $d_i$ is positive.
However, in many cases, this upper bound is not tight, as illustrated in \cref{fig:ex-csd}.

Stating \NP-hardness for a reduction with targets having a \textit{constant} number of non-zero CSD digits therefore means that the instances produced by the reduction are as arithmetically simple as possible.
The hardness is then caused by the interaction between the targets, not by any single one of them.

\section{Related work} \label{sec:related_work}

The hardware synthesis community has long treated CMM and its variants (e.g., restrictions of the form $N=1$ or $\#\mathcal{C}=1$) as computationally intractable, but the exact complexity status of the standard shift-add SLP formulation remained unresolved.
This section reviews the results that are commonly cited as settling the question, explains why they do not, and then states which problems are analysed in this article.

\subsection{The problems usually cited} \label{sec:related_problems}

A few classical problems are often cited in the literature as alleged sources of \NP-hardness for constant multiplication.

\begin{decProb}[Ensemble Computation (EC) \cite{garey_computers_2005}] \label{dp:ec}~
    \begin{description}
        \item[Input:] A number $N \in \Nat$, a collection $\mathcal{C}$ of subsets of $\llbracket 1, N \rrbracket$ and a bound $K \in \Nat$.
        \item[Question:] 
        Is there a sequence $v_1, \dots, v_{N+K}$ such that:
        \begin{itemize}
            \item $\mathcal{C} \subseteq \{v_1, \dots v_{N+K} \}$
            \item $\forall \ t \in \llbracket 1, N \rrbracket, \ v_t = \{t\}$
            \item $\forall \ t \in \llbracket N+1, N+K \rrbracket, \exists \ i,j \in \llbracket 1, t-1 \rrbracket, \ v_t = v_i \cup v_j$ and $v_i\cap v_j= \emptyset$?
        \end{itemize}
    \end{description}
\end{decProb}

\begin{decProb}[Addition Sequence (AS) \cite{downey_computing_1981}] \label{dp:as}~
    \begin{description}
        \item[Input:] A finite set $\mathcal{C} \subset \Nat$ and a bound $K \in \Nat$.
        \item[Question:] 
        Is there a sequence $v_1, \dots, v_{K+1}$ such that:
        \begin{itemize}
            \item $\mathcal{C} \subseteq \{v_1, \dots v_{K+1} \}$
            \item $v_1 = 1$
            \item $\forall \ t \in \llbracket 2, K+1 \rrbracket, \exists \ i,j \in \llbracket 1, t-1 \rrbracket, \ v_t = v_i + v_j$?
        \end{itemize}
    \end{description}
\end{decProb}

\begin{decProb}[Vectorial Addition Sequence (VAS) \cite{olivos_vectorial_1981}] \label{dp:vas}~
    \begin{description}
        \item[Input:] A dimension $N \in \Nat$, a finite set $\mathcal{C} \subset \Nat^N$ and a bound $K \in \Nat$.
        \item[Question:] 
        Is there a sequence $v_1, \dots, v_{N+K}$ such that:
        \begin{itemize}
            \item $\mathcal{C} \subseteq \{v_1, \dots v_{N+K} \}$
            \item $\forall \ t \in \llbracket 1, N \rrbracket, \ v_t = e_t = \charvec{\{t\}}$ over $\Nat^N$
            \item $\forall \ t \in \llbracket N+1, N+K \rrbracket, \exists \ i,j \in \llbracket 1, t-1 \rrbracket, \ v_t = v_i + v_j$?
        \end{itemize}
    \end{description}
\end{decProb}

Expressed in the model of \cref{sec:background}, AS (resp. VAS) is MCM (resp. CMM), where shifts $\lsh[t]$ and $\rsh[t]$ are constrained to be zero and $\mathsf{op}_t = \mathsf{add}$ throughout.

\subsection{Why the cited results do not transfer} \label{sec:related_gap}

Most of the time it is the complexity analysis by Cappello and Steiglitz \cite{cappello_complexity_1984} that is cited as a reference for MCM's \NP-completeness. The validity of their argument is usually not questioned.
Let us review their work by citing:

\begin{displayquote}[{\cite[p.2]{cappello_complexity_1984}}]    
    \small
    \textit{Collecting powers of 2, we obtain:}
    $$ y_n = 2^4 (w_3) + 2^3 (w_3) + 2^2 (w_0 + w_1 + w_3) + 2^1 (w_0 + w_3) + 2^0 (w_0 + w_1 + w_2 + w_4 + w_5) $$
    \textit{That is, $y_n = \sum_{i= 0}^4 2^i \cdot \text{sum}_i$.}

    \textit{We are now in position to realize some computational savings. Notice that $w_0 + w_3$ appears in both sum$_2$ and sum$_1$. We can save additions by remembering this partial sum and using it wherever it is needed. The question arises as to how much can be saved this way: can we produce the set of sum$_i$'s using only, say, five additions?}
    
    \textit{We state this question more formally.}
    
    \textbf{Collection of Sums:}
    \begin{itemize}
        \item \textbf{Input:} \textit{A collection $C$ of expressions of the form $a_{i1} + a_{i2} + \dots + a_{ij}$, all $a_{ik} \in A$, a finite set, where an element of $A$ appears at most once in any expression, but may appear in any number of expressions, and a positive integer $J$.}
        \item \textbf{Question:} \textit{Is there a sequence $S$ of $J$ or fewer additions that computes all the expressions in $C$?}
        \item \textbf{Complexity:} \textit{$\mathcal{NP}$-complete, see \cite{garey_computers_2005}, \enquote{Ensemble Computation}. This problem remains $\mathcal{NP}$-complete even when expressions are restricted to contain no more than three elements of $A$. Note also that computing a collection of expressions involving both addition and subtraction is a more general problem and, therefore, at least as hard.}
    \end{itemize}
\end{displayquote}

We identify three major problems in this line of reasoning regarding the computational complexity of any MCM or CMM variants:
\begin{itemize}
    \item definitions and statements are ambiguous and lack formal proof;
    \item \cite{cappello_complexity_1984} refers to a vague notion of being \enquote{more general};
    \item most importantly, \cite{cappello_complexity_1984} proves the \NP-completeness of CoS which \emph{is not} the same as MCM/CMM.
\end{itemize}

First, we claim that CoS is VAS with target vectors in $\{0, 1\}^N$ instead of general $\Nat^N$. Indeed, each element $a_{ik}$ corresponds to some $w_k$ which can be modeled as a elementary vector, and target constants sum$_i$ are sums of these $w_k$, so vectors of $\{0,1\}^N$.
Note that this abstraction loses information about the relationship between the individual $w_k$ (e.g., relationships of the form $w_1 + w_2 = w_3 - w_4$).
However, this is no real issue since we lose the same information when dealing with CMM or SoP instances.

Next, what is needed for the conclusion regarding complexity is the possibility to form a \emph{polynomial reduction} from EC to CoS, not just a homomorphic embedding.
We must ensure that positive instances of EC are mapped to positive instances of CoS, but also that positives instances of CoS are mapped to positive instances of EC.
This is not trivially given. Indeed, CoS does not forbid intermediate results outside $\{0,1\}^N$ (for example, $(1,2,1) = (1,1,0) + (0,1,1)$), and this operation does not map to an operation of EC, as $(1,1,0)$ and $(0,1,1)$, which represent the sets $\{1,2\}$ and $\{2,3\}$, are not disjoint. 
However, $(1,2,1)$ cannot be involved into computations that lead to a target constant in $\{0,1\}^N$, because only additions are used, so that the second coordinate is sentenced to only grow up and never reach $\{0,1\}$ again. 
Therefore, this instruction is \enquote{garbage}, as we can remove it from the SLP without affecting the production of $\mathcal{C}$. 
A proof consequently would need this garbage instruction elimination argument, which was omitted by Cappello and Steiglitz.

However, this argument does not hold when subtractions are also considered.
A counter-example is $\mathcal{C} = \{(1,1,0,0), (1,1,1,0), (1,1,1,1), (0,1,1,1)\}$.

An optimal solution for CoS is:
\begin{align*}
    (1,1,0,0) = (1,0,0,0)+(0,1,0,0); & & (1,1,1,0) = (1,1,0,0)+(0,0,1,0); \\
    (1,1,1,1) = (1,1,1,0)+(0,0,0,1); & & (0,1,1,0) = (0,1,0,0)+(0,0,1,0); \\
    (0,1,1,1) = (0,1,1,0)+(0,0,0,1);
\end{align*}
whereas an optimal solution for CoS with subtractions is:
\begin{align*}
    (1,1,0,0) = (1,0,0,0)+(0,1,0,0); & & (1,1,1,0) = (1,1,0,0)+(0,0,1,0); \\
    (1,1,1,1) = (1,1,1,0)+(0,0,0,1); & & (0,1,1,1) = (1,1,1,1)-(1,0,0,0).
\end{align*}
Therefore, if we fix the budget $K$ to $4$, we have a yes-instance for CoS with subtraction but a no-instance for CoS.
This is why the fact that \enquote{addition and subtraction is a more general problem} does not imply that the \NP-hardness of CoS trivially entails the \NP-hardness of CoS with subtraction.

For the same reason, the fact that CMM is \enquote{more general} than CoS (additional subtraction, right-shift and left-shifts) does not imply that \NP-hardness of CoS trivially entails the \NP-hardness of CMM.

The literature contains several complexity studies of variants of the Addition Sequence problem \cite{pippenger_evaluation_1980, olivos_vectorial_1981, downey_computing_1981, matsuura_formulation_1997}.
Two of them stand out because of an apparent similarity to CMM:
Downey et al. studied AS, which is MCM with all shifts constrained to be zero, and proved it to be \NP-complete \cite{downey_computing_1981}.
Again, allowing non-zero shifts can lead to shorter solutions in MCM, and thus, the straight-forward embedding of AS into MCM is not a reduction.
A simple example is the generation of the single target 17:
\begin{itemize}
    \item One shortest AS requires five instructions: \{1, 2, 4, 8, 16, 17\} which includes four doublings (2, 4, 8, 16) and one final addition to reach 17.
    \item MCM is able to decrease costs to only one instruction (i.e., $\{1, 17\}$) by exploiting a shift by four: $17 = (1 \ll 4) + 1$.
\end{itemize}
Matsuura and Nagoya \cite{matsuura_formulation_1997} studied the Addition-Shift-Sequence (ASS) problem: expressed via SLP, ASS only permits addition (no subtraction) and shift, but in a separate instruction.
Again, a solution to ASS with length $K$ leads to a MCM solution with length $\leq K$ via a straight-forward embedding, but the converse does not hold because the cost model by Matsuura and Nagoya also assigns the cost of one instruction to the shift operation in contrast to CMM where shifts and additions/subtractions are combined into a single instruction.

Voronenko and P\"uschel \cite{voronenko_multiplierless_2007} give a proof for the case $N=1$ and $\#\mathcal{C}=1$ that computing the number of instructions needed to generate a given number under the restriction that all instructions produce results $\leq 2^{b+1}$ is \NP-complete, where $b$ is $c$'s bit length.
However, they assume that MCM with $\#\mathcal{C}=1$ (i.e., SCM) is already \NP-complete, citing Cappello and Steiglitz \cite{cappello_complexity_1984}, so their claim suffers from the same misconclusion.

Boyar et al. already established \NP-hardness of finding the \enquote{shortest linear program} over any field \cite{boyar_shortest_2008, boyar_logic_2013} even if all computed values are either zero or one.
This proof can be applied to CMM as it is defined here by choosing $\Q$ as the field over which the linear program operates.
\Cref{sec:cmm} gives a shorter \NP-hardness proof (compared to the one by Boyar et al.) and we also provide a machine-checked proof in the form of Lean code.

For the pipelined problems the situation is even less settled.
PMCM and PCMM were introduced as optimisation problems in the hardware synthesis literature \cite{kumm_2015_dissertation}, and exact solvers based on ILP and SAT have been proposed for them \cite{garcia_multiple_2023, fiege_discovering_2026}, but we are not aware of any complexity classification prior to the present work---not even an incorrect one.

\subsection{What is settled here} \label{sec:related_contribution}

In this paper, we prove \NP-completeness of CMM, PCMM, MCM, PMCM and MCM-FT.
Interestingly, all reductions constructed in the proofs are quite similar to reductions used in the literature used for CoS, AS, EC, etc., but crucial modifications are needed for the problems studied here.

While the implications of \NP-completeness of CMM, PCMM, MCM and PMCM are obvious, the \NP-completeness of MCM-FT has more subtle consequences.
MCM-FT is relevant when considering the minimised adder graph (MAG) algorithm introduced in \cite{dempster_constant_1994}. In short, it consists of generating all possible adder graph topologies with an increasing number of vertices, say up to $n$, and trying all possible shift and sign combinations to determine all integers reachable using $n$ shift-and-add operations.
This strategy faces two limitations.
The first is the number of adder graphs. Although efforts have been made to reduce their number \cite{Gustafsson2002}, it still remains (empirically) exponential.
The second limitation comes from the number of shift and sign combinations. Indeed, finding an optimal implementation for a given target constant set amounts to trying to produce it using all possible topologies. Therefore, we are interested in finding an efficient strategy to solve the decision problem: “Is there a shift and sign assignment that produces $\mathcal{C}$ for a fixed topology?” \NP-completeness of MCM-FT answers this question: unless $\mathcal{P} = \NP$, no polynomial-time strategy can solve this decision problem in general.

\begin{figure}
    \centering
    \scalebox{0.8}{
    \begin{tikzpicture}[
        >=Stealth,
        NP/.style={
            rectangle,
            draw,
        },
        NPhard/.style={
            fill=red!20,
        },
        trivial/.style={->, thick, blue},
        proved/.style={->, thick, red},
    ]
        \node (SCM) at (0,-10) {SCM};
        \node[NPhard] (SoP) at (0,0) {SoP};
        \node[NPhard] (MCM) at (15,-10) {MCM};
        \node[NPhard] (CMM) at (15,0) {CMM};
        \node[NPhard] (PMCM) at (15,-20) {PMCM};
        \node[NPhard] (PCMM) at (32,-20) {PCMM};
        \node[NPhard] (MCMFT) at (45,-20) {MCM-FT};
        \node[NPhard] (CMMFT) at (61,-20) {CMM-FT};
        
        \node[NP, NPhard] (ASS) at (32,10) {ASS};
        \node[NP] (AC) at (47,10) {AC};
        \node[NP, NPhard] (VAC) at (62,10) {VAC};
        \node[NP, NPhard] (AS) at (47,0) {AS};
        \node[NP, NPhard] (VAS) at (62,0) {VAS};
        \node[NP, NPhard] (CoS) at (62,-10) {CoS};
        \node[NP, NPhard] (EC) at (47,-10) {EC};
        \node[NP, NPhard] (VC) at (32,-5) {VC};
        
        \draw[trivial] (SCM) -- (MCM);
        \draw[trivial] (SoP) -- (CMM);
        \draw[trivial] (SCM) -- (SoP);
        \draw[trivial] (MCM) -- (CMM);
        \draw[trivial] (PMCM) -- (PCMM);
        \draw[trivial] (MCMFT) -- (CMMFT);
        \draw[trivial] (AS) -- (VAS);
        \draw[trivial] (CoS) -- (VAS);
        \draw[trivial] (AC) -- (VAC);
        \draw[trivial] (AC) -- (AS);
        \draw[trivial] (VAC) -- (VAS);
    
        \draw[proved] (VC) -- node[sloped, above, font=\small, text=black] {Sect.~\ref{sec:pcmm}} (PCMM);
        \draw[proved] (VC) -- node[sloped, below, font=\small, text=black] {Sect.~\ref{sec:pmcm}} (PMCM);
        \draw[proved] (VC) -- node[sloped, below, font=\small, text=black] {Sect.~\ref{sec:mcm}} (MCM);
        \draw[proved] (VC) -- node[sloped, below, font=\small, text=black] {Sect.~\ref{sec:cmm}} (CMM);
        \draw[proved] (VC) -- node[sloped, above, font=\small, text=black] {Sect.~\ref{sec:mcm-ft}} (MCMFT);
        \draw[proved] (VC) -- node[sloped, above, font=\small, text=black] {\cite{garey_computers_2005}} (EC);
        \draw[proved] (VC) -- node[sloped, above, font=\small, text=black] {\cite{downey_computing_1981}} (AS);
        \draw[proved] (EC) -- node[sloped, above, font=\small, text=black] {\cite{cappello_complexity_1984}} (CoS);
        \draw[proved] (VC) -- node[sloped, below, font=\small, text=black] {\cite{matsuura_formulation_1997}} (ASS);
        \draw[proved] (AS) -- node[sloped, below, font=\small, text=black] {\cite{olivos_vectorial_1981}} (VAC);
        \draw[proved] (VAC) -- (AS);
        \draw[proved] (MCM) -- node[sloped, below, font=\small, text=black] {\cite{sarband_using_2020}} (SoP);
        \draw[proved] (SoP) -- (MCM);
        
        \node[anchor=north west, align=left] at (-10,-26) {
            \textcolor{blue}{A $\longrightarrow$ B} : \, B trivially harder than A \\[2pt]
            \textcolor{red}{$A \xrightarrow{\textcolor{black}{C}} B$} : \, B proven harder than A in C
        };
        \node[anchor=north west, align=left] at (35,-25) {
            \fcolorbox{red!20}{red!20}{A} : \, A proven \NP-hard \\[2pt]
            \fcolorbox{black}{white}{A} : \, A proven in \NP
        };
    \end{tikzpicture}
}
    \caption{Relationships between the \NP-completeness of problems cited or proven in this paper. The unique root is Vertex Cover (VC), a classical \NP-complete problem \cite{karp_reducibility_1972}.
    In our graph, a problem is \NP-hard if it is reachable from VC.
    Note that we added Addition-Chain (AC) (resp. Vectorial Addition-Chain (VAC)), which are single-target variants of AS and VAS. Also, \cite{olivos_vectorial_1981, sarband_using_2020} showed how to convert minimal instances in polynomial time between AS and VAC and between SoP and MCM.}
    \label{fig:results_relations}
\end{figure}
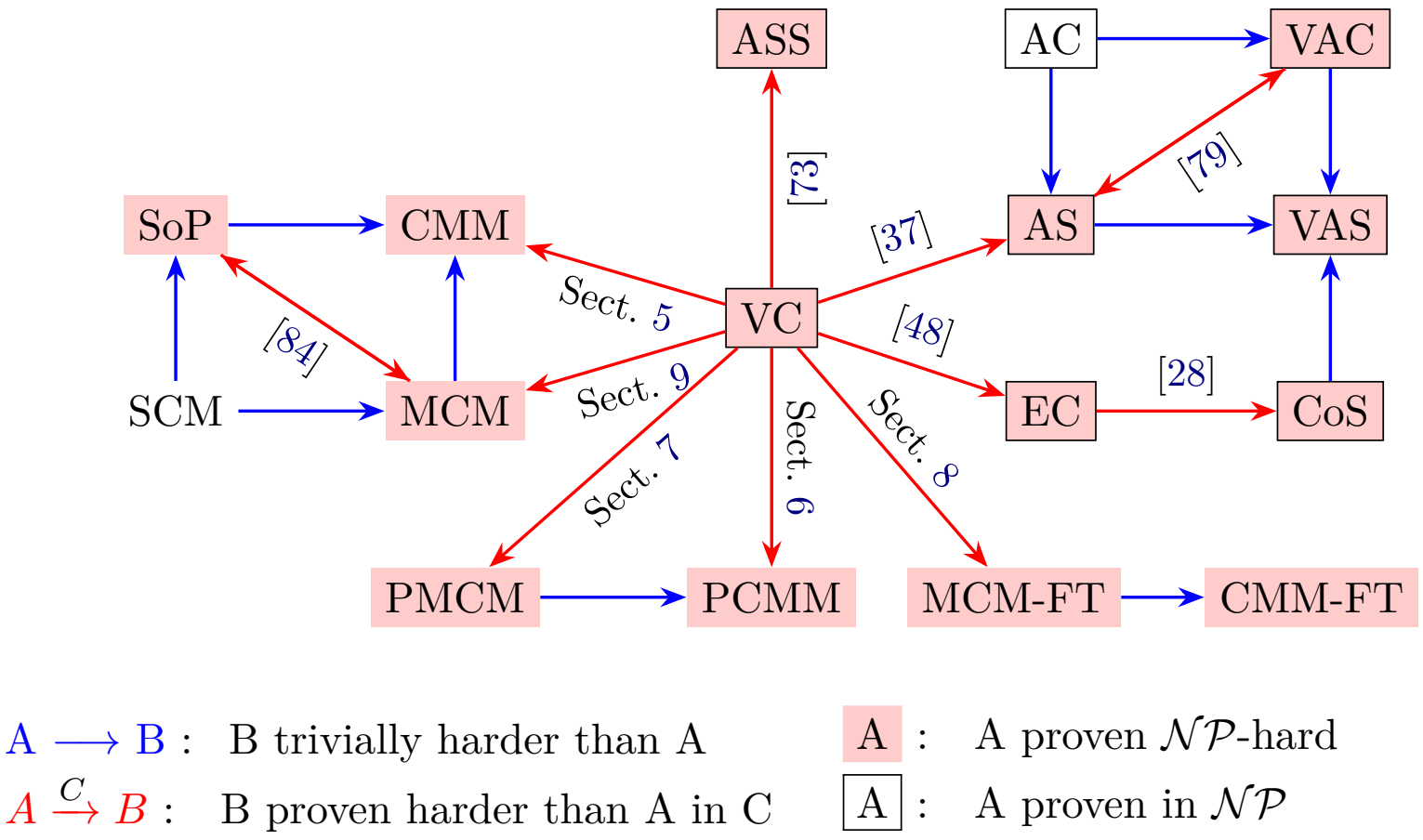

\Cref{tab:results} summarizes the five classifications established in this article, together with the restricted fragment for which hardness already holds as well as the reduction's source problem, and \cref{fig:results_relations} relates them to each other and to the open cases.
Note that the restricted fragments for all but MCM-FT represent \emph{tight bounds} since we also give polynomial-time decision procedures for row weight 2 (CMM, PCMM) and 2 non-zero CSD digits (MCM, PMCM) in \cref{sec:mcm2}.

\begin{table}[t]
    \centering
    \captionsetup{width=\textwidth}
    \caption{The five \NP-completeness results of this article. \enquote{Depth} is the bound $X$ on $\stage(P)$ (for MCM-FT, the depth of the given topology); \enquote{$\mathsf{add}$ only} indicates whether hardness already holds when subtractions and non-zero shifts are forbidden. For some variants, hardness holds when only additions and shifts are allowed ($\mathsf{add}, {\ll}, {\gg}$). 
    VC is Vertex Cover (\cref{dp:vc}).}
    \label{tab:results}
    \small
    \begin{tabular}{@{}lllccl@{}}
        \toprule
        Problem & From & Restricted fragment & Depth & $\mathsf{add}$ only & Sect. \\
        \midrule
        CMM & VC & entries in $\{0,1\}$, row weight 3 & --- & yes & \ref{sec:cmm} \\
        PCMM & VC & entries in $\{0,1\}$, row weight 3 & $2$ & ($\mathsf{add}+{\gg}$) & \ref{sec:pcmm} \\
        PMCM & VC & 3 non-zero CSD digits & $2$ & $\mathsf{add}+{\ll}+{\gg}$ & \ref{sec:pmcm} \\
        MCM-FT & VC & 3 non-zero CSD digits & $2$ & $\mathsf{add}+{\ll}$ & \ref{sec:mcm-ft} \\
        MCM & VC & 3 non-zero CSD digits & --- & $\mathsf{add}+{\ll}$ & \ref{sec:mcm} \\
        \bottomrule
    \end{tabular}
\end{table}

\subsection{What is not settled here} \label{sec:related_open}

Even though we prove \NP-completeness of all these problems, one cannot directly conclude that all other variants are \NP-complete as well, and we encourage future work on constant multiplication not to draw such conclusions.

For example, the hardness of PMCM does not trivially settle MCM: by \cref{rem:delay}, PMCM instances are subject to additional constraints, so a hardness proof for PMCM says nothing about the non-pipelined variant, in either direction.
In the same way, the hardness of MCM$_X$ does not trivially imply the hardness of MCM, as the existence of a shift-and-add implementation with the right budget of adders does not necessarily imply that its adder depth is correctly bounded.

It is also the case for other variants in the literature.
There is no trivial equivalence between instances of MCM and Truncated MCM \cite{Garcia2022}, Reconfigurable MCM \cite{Moller2017}, Bit-adder MCM \cite{fiege_bit-level_2024} and any Single-Constant variant \cite{Bierlee2024}.

\section{Membership in \texorpdfstring{\NP}{NP}} \label{sec:upper_bound}

When establishing that our problems belong to \NP, we face a classical difficulty due to numerical parameters whose values may be exponentially large with respect to the input size. More precisely, the naive certificate-verification algorithms discussed in \cref{thm:all_in_np} require time linear in $K$, the maximum length of our SLP.
The encoding size of an instance of PCMM given by $(N,K,X,\mathcal{C})$ is:
\begin{align}
    \text{Size}_{\text{PCMM}}(N,K,X,\mathcal{C}) \;&=\; \bigO(\log_2(N) + \log_2(K) + \log_2(X) + w \cdot N \cdot \#\mathcal{C}) \\
    \text{where} \quad w \;&=\; \max_{c \in \mathcal{C}} \max_{i=1}^N \ceil{\log_2(|c[i]|+1)}
\end{align}
Consequently, it does not matter whether $N$ is encoded in unary or binary because its value enters linearly in the overall encoding size.
$K$ is exponential with respect to $\bigO(\log_2 K)$, the size of its encoding, thus may be exponentially large with respect to the input size. 
An algorithm whose running time is linear in $K$ is therefore not necessarily polynomial in the input size.

A straightforward way to circumvent this issue would be to assume that $K$ is encoded in unary, or equivalently, polynomially bounded in the size of the remaining inputs. 
However, such an assumption is unnecessary.

Indeed, we rely on simple heuristics to identify instances for which the answer can be determined directly. As we know the size of the potential solutions produced by the heuristics, it is possible to detected situations where the numerical parameters exceed this bound and immediately return \texttt{true}, along with the heuristic solution.
Consequently, whenever these heuristics do not apply, $K$ is guaranteed to satisfy polynomial bounds in the remaining input size.

\subsection{Ensuring the polynomiality of \textit{K}}

We will start by describing basic heuristics for our problems. Let us consider target constants $19$ and $-171$ and their CSD forms:
\begin{align*}
    19 = 10011 = 1010\bar{1}  &= 2^2 \cdot (2^2 \cdot 1 + 1) - 1 \\
    -171 = \bar{1}0\bar{1}0\bar{1}0\bar{1}\bar{1} = \bar{1}01010101 &= 2^2 \cdot (2^2 \cdot (2^2 \cdot (-2^2 \cdot 1+1)+1) + 1) + 1
\end{align*}
For the MCM problem with $\mathcal{C} = \{19, -171\}$, we obtain the following shift-and-add solution:
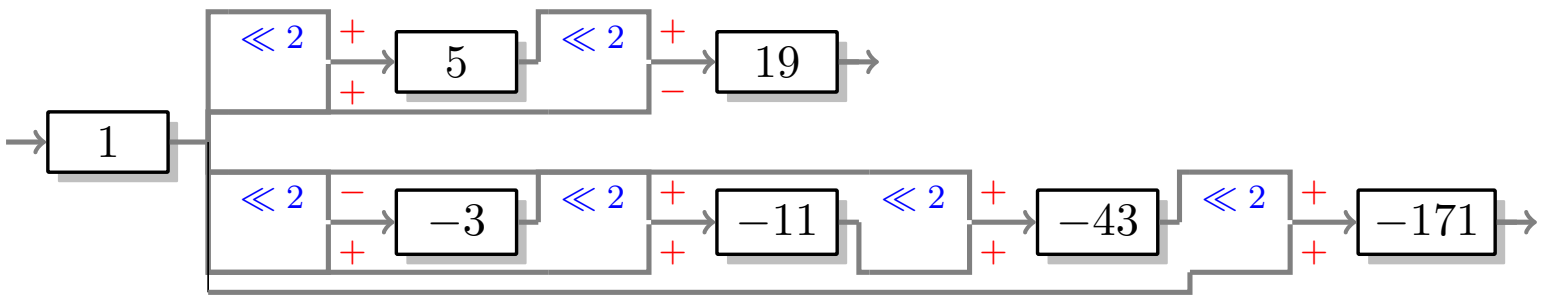
\begin{center}
    \scalebox{0.8}{
    \begin{tikzpicture}
        \addnodeH{10,3}{a1}{0}{2}{1}{1}{$5$}{1}
        \addnodeH{26,3}{a2}{0}{2}{-1}{1}{$19$}{1}
        \addnodeH{10,-5}{a3}{0}{2}{1}{-1}{$-3$}{1}
        \addnodeH{26,-5}{a4}{0}{2}{1}{1}{$-11$}{1}
        \addnodeH{42,-5}{a5}{0}{2}{1}{1}{$-43$}{1}
        \addnodeH{58,-5}{a6}{0}{2}{1}{1}{$-171$}{1}
        \draw (-1,-1) node(e1)[hwblock, minimum width=6ex, minimum height=3ex] {$1$};
    
        \draw[hwbus, ->] (e1.west)++(-2,0) -- (e1.west);
        \draw[hwbus] (e1) -- ++(5,0) coordinate (e1);
        \draw[hwbus, ->] (a2.east) -- ++(2,0);
        \draw[hwbus, ->] (a6.east) -- ++(2,0);
              
        \draw[hwbus] (e1.east) |- (a1i0);
        \draw[hwbus] (e1.east) |- (a1i1);
        \draw[hwbus] (e1.east) |- (a2i0);
        \draw[hwbus] (a1o) |- (a2i1);
        \draw[hwbus] (e1.east) |- (a3i0);
        \draw[hwbus] (e1.east) |- (a3i1);
        \draw[hwbus] (e1.east) |- (a4i0);
        \draw[hwbus] (e1.east) |- (a4i1);
        \draw[hwbus] (a3o) |- (a5i1);
        \draw[hwbus] (a4o) |- (a5i0);
        \draw(e1) -- ++(0,-7.5) coordinate (e1);
        \draw[hwbus] (e1.east) -| (a6i0);
        \draw[hwbus] (a5o) |- (a6i1);
    \end{tikzpicture}
}
\end{center}
The obtained depth is $4$. In fact, with the same number of adders, we can reduce the depth of the part producing $-171$ by using a balanced tree: 
\begin{gather*}
     -171 = \bar{1}01010101 = 2^2 \cdot (2^4 \cdot (-2^2 \cdot 1 + 1) + (2^2 + 1)) + 1 \implies
\end{gather*}
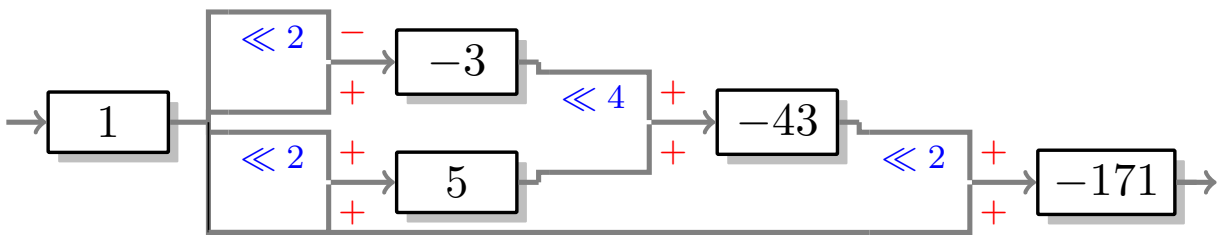
\begin{center}
    \scalebox{0.8}{
    \begin{tikzpicture}
        \addnodeH{10,2}{a3}{0}{2}{1}{-1}{$-3$}{1}
        \addnodeH{10,-4}{a4}{0}{2}{1}{1}{$5$}{1}
        \addnodeH{26,-1}{a5}{0}{4}{1}{1}{$-43$}{1}
        \addnodeH{42,-4}{a6}{0}{2}{1}{1}{$-171$}{1}
        \draw (-1,-1) node(e1)[hwblock, minimum width=6ex, minimum height=3ex] {$1$};
    
        \draw[hwbus, ->] (e1.west)++(-2,0) -- (e1.west);
        \draw[hwbus] (e1) -- ++(5,0) coordinate (e1);
        \draw[hwbus, ->] (a6.east) -- ++(2,0);
              
        \draw[hwbus] (e1.east) |- (a3i0);
        \draw[hwbus] (e1.east) |- (a3i1);
        \draw[hwbus] (e1.east) |- (a4i0);
        \draw[hwbus] (e1.east) |- (a4i1);
        \draw[hwbus] (a3o) |- (a5i1);
        \draw[hwbus] (a4o) |- (a5i0);
        \draw(e1) -- ++(0,-5.5) coordinate (e1);
        \draw[hwbus] (e1.east) -| (a6i0);
        \draw[hwbus] (a5o) |- (a6i1);
    \end{tikzpicture}
}
\end{center}
This way, we obtain a smaller depth of $3$. It amounts to a depth of $\ceil{\log_2 \wt_{\max}}$ where 
\[
    \wt_{\max} = \max_{c \in \mathcal{C}} \wt(c).
\]
Clearly, $\wt_{\max} = \mathcal O (w \cdot N)$.
Note that there can be some situations where all digits are negative, for example with $-5 = \bar{1}0\bar{1}$. 
Since we forbid operation $-x-y$ in our SLP modeling, we propose to compute first the target constant and then negate it, \textit{i.e.} $5 = 2^2 \cdot 1 + 1$ and then $-5 = 5 - 2^1 \cdot 5$, at the cost of as many additional operations as there are target constants and increasing the depth by one. 
Therefore, in the general case, this implementation has depth at most $\ceil{\log_2 \wt_{\max}} + 1$ and number of adders $\sum_{c \in \mathcal{C}} (\wt(c) - 1) + \#C = \sum_{c \in \mathcal{C}} \wt(c)$.

In multiple dimensions we start from this implementation to obtain a shift-and-add solution for the CMM problem with $N = 2$ and $\mathcal{C} = \{(19, -171)\}$:
\begin{equation*}
    (19, -171) = (19, 0) +(0, -171) \implies
\end{equation*}

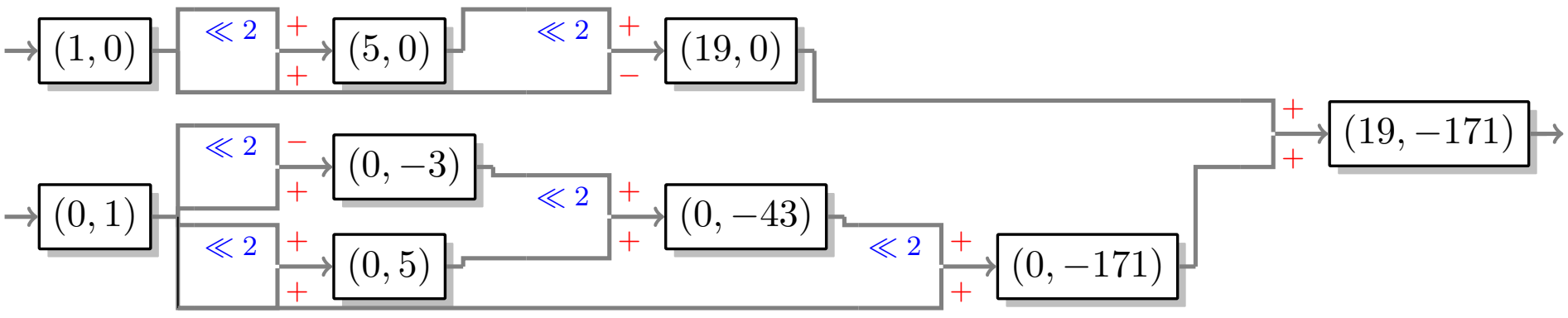
\begin{center}
    \scalebox{0.8}{
    \begin{tikzpicture}
        \addnodeH{10,5}{a1}{0}{2}{1}{1}{$(5,0)$}{1}
        \addnodeH{30,5}{a2}{0}{2}{-1}{1}{$(19,0)$}{1}
        \addnodeH{10,-2}{a3}{0}{2}{1}{-1}{$(0,-3)$}{1}
        \addnodeH{10,-8}{a4}{0}{2}{1}{1}{$(0,5)$}{1}
        \addnodeH{30,-5}{a5}{0}{2}{1}{1}{$(0,-43)$}{1}
        \addnodeH{50,-8}{a6}{0}{2}{1}{1}{$(0,-171)$}{1}
        \addnodeH{70,0}{a7}{0}{0}{1}{1}{$(19,-171)$}{1}
        \draw (-1,5) node(e1)[hwblock, minimum width=6ex, minimum height=3ex] {$(1, 0)$};
        \draw (-1,-5) node(e2)[hwblock, minimum width=6ex, minimum height=3ex] {$(0, 1)$};
    
        \draw[hwbus, ->] (e1.west)++(-2,0) -- (e1.west);
        \draw[hwbus] (e1) -- ++(5,0) coordinate (e1);
        \draw[hwbus, ->] (e2.west)++(-2,0) -- (e2.west);
        \draw[hwbus] (e2) -- ++(5,0) coordinate (e2);
        \draw[hwbus, ->] (a7.east) -- ++(2,0);
              
        \draw[hwbus] (e1.east) |- (a1i0);
        \draw[hwbus] (e1.east) |- (a1i1);
        \draw[hwbus] (e1.east) |- (a2i0);
        \draw[hwbus] (a1o) |- (a2i1);
        \draw[hwbus] (e2.east) |- (a3i0);
        \draw[hwbus] (e2.east) |- (a3i1);
        \draw[hwbus] (e2.east) |- (a4i0);
        \draw[hwbus] (e2.east) |- (a4i1);
        \draw[hwbus] (a3o) |- (a5i1);
        \draw[hwbus] (a4o) |- (a5i0);
        \draw(e2) -- ++(0,-5.5) coordinate (e2);
        \draw[hwbus] (e2.east) |- (a6i0);
        \draw[hwbus] (a5o) |- (a6i1);
        \draw[hwbus] (a6o) |- (a7i0);
        \draw[hwbus] (a2o) |- (a7i1);
    \end{tikzpicture}
}
\end{center}
The obtained depth is 4. In fact, with the same number of adders, we can reduce the depth by sharing bits between coordinates:
\begin{align*}
    (19, -171) &  =  (1010\bar{1}, 0) +(0, \bar{1}01010101) =  (10100, 0) + (\bar{1},0) +(0, \bar{1}01010100) + (0, 1)  \\
    & =  2^2 \cdot (101, 0) + (\bar{1},1) +2^2(0, \bar{1}010101) \implies
\end{align*}
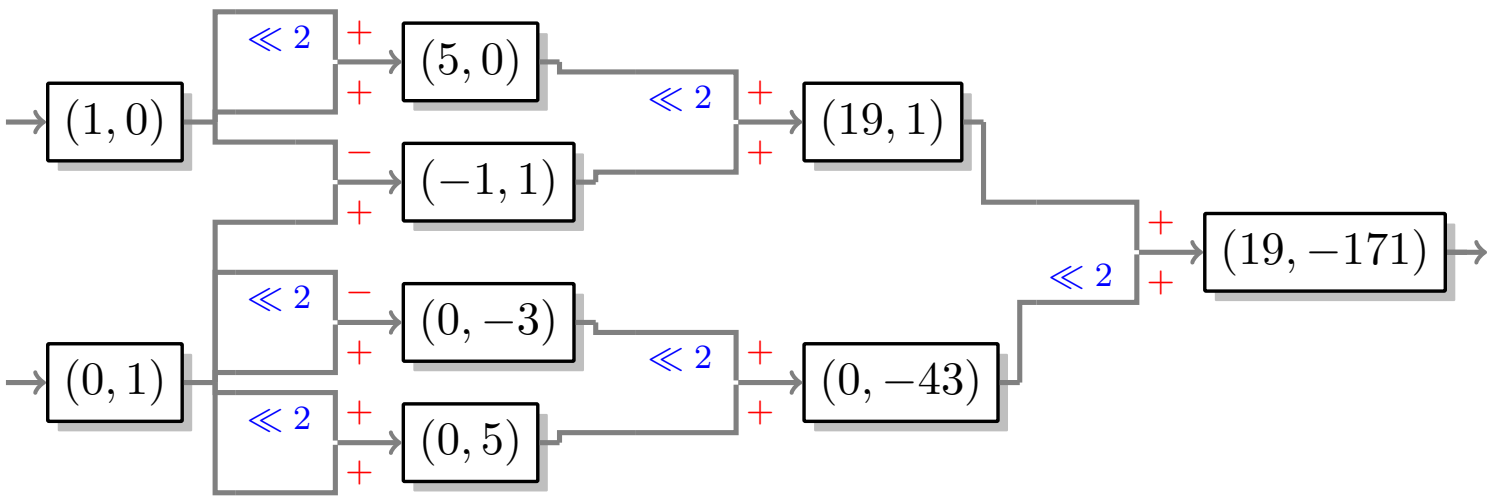
\begin{center}
    \scalebox{0.8}{
    \begin{tikzpicture}
        \addnodeH{10,11}{a1}{0}{2}{1}{1}{$(5,0)$}{1}
        \addnodeH{10,5}{a2}{0}{0}{1}{-1}{$(-1,1)$}{1}
        \addnodeH{10,-2}{a3}{0}{2}{1}{-1}{$(0,-3)$}{1}
        \addnodeH{10,-8}{a4}{0}{2}{1}{1}{$(0,5)$}{1}
        \addnodeH{30,-5}{a5}{0}{2}{1}{1}{$(0,-43)$}{1}
        \addnodeH{30,8}{a6}{0}{2}{1}{1}{$(19,1)$}{1}
        \addnodeH{50,1.5}{a7}{2}{0}{1}{1}{$(19,-171)$}{1}
        \draw (-1,8) node(e1)[hwblock, minimum width=6ex, minimum height=3ex] {$(1, 0)$};
        \draw (-1,-5) node(e2)[hwblock, minimum width=6ex, minimum height=3ex] {$(0, 1)$};
    
        \draw[hwbus, ->] (e1.west)++(-2,0) -- (e1.west);
        \draw[hwbus] (e1) -- ++(5,0) coordinate (e1);
        \draw[hwbus, ->] (e2.west)++(-2,0) -- (e2.west);
        \draw[hwbus] (e2) -- ++(5,0) coordinate (e2);
        \draw[hwbus, ->] (a7.east) -- ++(2,0);
              
        \draw[hwbus] (e1.east) |- (a1i0);
        \draw[hwbus] (e1.east) |- (a1i1);
        \draw[hwbus] (e2.east) |- (a2i0);
        \draw[hwbus] (e1.east) |- (a2i1);
        \draw[hwbus] (e2.east) |- (a3i0);
        \draw[hwbus] (e2.east) |- (a3i1);
        \draw[hwbus] (e2.east) |- (a4i0);
        \draw[hwbus] (e2.east) |- (a4i1);
        \draw[hwbus] (a3o) |- (a5i1);
        \draw[hwbus] (a4o) |- (a5i0);
        \draw[hwbus] (a2o) |- (a6i0);
        \draw[hwbus] (a1o) |- (a6i1);
        \draw[hwbus] (a5o) |- (a7i0);
        \draw[hwbus] (a6o) |- (a7i1);
    \end{tikzpicture}
}
\end{center}
This way, we obtain a smaller depth of $4$. It amounts to $\ceil{\log_2 \wt_{\max}}$ (with vectors, we define $\wt(c) = \sum_{i = 1}^N \wt(c[i])$, where $c[i]$ is the $i$-th coordinate of $c$, so that both definitions of $\wt(c)$ coincide whether in 1-dimension or $N$-dimension). 
Just like in MCM, there can be some situations where all digits are negative, for example with $(-1,-1) = (\bar{1},\bar{1})$, which would require $\#C$ extra computations and one extra depth to negate each target constant vector. 
Therefore, in the general case, this implementation has depth at most $\ceil{\log_2 \wt_{\max}} + 1$ and number of adders $\sum_{c \in \mathcal{C}} (\wt(c) - 1) + \#C  = \sum_{c \in \mathcal{C}} \wt(c)$.

Finally in pipeline form, we just need to delay the production of each fundamental until they are used and target constants until they are all produced. 
A loose upper bound gives that the obtained PCMM has at most $A \cdot B$ adders where $A = \ceil{\log_2 \wt_{\max}} + 1$ and $B = \sum_{c \in \mathcal{C}} \wt(c)$.
This number comes from the observation that the number of instructions per stage is bounded by the total number of instructions needed to produce all values (i.e., $B$), and the depth is bounded by the CSD representations of the targets (i.e., $A$).
In the worst case, each target except for one outlier is directly produced in the first stage and we have to delay them until the target with worst depth is computed.

We denote the set of problems considered in this paper as 
$$\Omega = \{ \textrm{CMM}, \textrm{MCM}, \textrm{PCMM}, \textrm{PMCM}, \textrm{MCM-FT} \}, \quad \Omega^* = \Omega \setminus \{ \textrm{MCM-FT} \}.$$

\begin{lemma} \label{lem:solution}
    For all $P \in \Omega^*$, we can find, in polynomial time, a solution with number of adders $K^* := (\ceil{\log_2 \wt_{\max}} + 1) \cdot \sum_{c \in \mathcal{C}} \wt(c)$ and depth $X^* := \ceil{\log_2 \wt_{\max}} + 1$.
\end{lemma}

\begin{proof}
    This follows directly from the construction above.
\end{proof}

The two next theorems directly result from \cref{lem:solution}. 
Under certain bounding conditions, one can immediately return true.

\begin{theorem} \label{th:yes}
    Let $\mathcal I$ be an instance for any $P \in \Omega^*$ with adder budget $K$ and, if $P \in \{\mathrm{PMCM}, \mathrm{PCMM}\}$, also a depth budget $X$. Then,
    \[
        K \geq K^* \quad \text{and} \quad (P \in \{\mathrm{CMM}, \mathrm{MCM}\} \quad \text{or} \quad X \geq X^*) \implies P(\mathcal I) \text{ is true.}
    \]
\end{theorem}

\begin{proof}
    This directly follows from \cref{lem:solution}.
\end{proof}

This construction allows us to get the following important result on the polynomiality of $K$ when the bounds are not satisfied.

\begin{theorem} \label{th:yes_or_size}
    Let $\mathcal I$ be an instance for any $P \in \Omega$ with adder budget $K$.
    Then, from the following three statements
    \begin{enumerate}
        \item $P(\mathcal I) \text{ is true }$
        \item $P \in \{\mathrm{PCMM}, \mathrm{PMCM}\} \implies \min (K, \#\mathcal C \cdot (2^X - 1) = \text{size}_P(\mathcal I)^{\bigO(1)}$
        \item $P \notin \{\mathrm{PCMM}, \mathrm{PMCM}\} \implies K = \text{size}_P(\mathcal I)^{\bigO(1)}$
    \end{enumerate}
    1. or both 2. and 3. hold.
\end{theorem}

\begin{proof}
    When $P = \textrm{MCM-FT}$, the instance needs to represent the adder graph. Using adjacency lists and because in-degrees in adder graphs are exactly 2, we get that we need $2K\cdot \log_2K$ bits, which implies $K = \text{size}_{\textrm{MCM-FT}}(\mathcal I)^{\bigO(1)}$.

    When $P \in \Omega^*$, from \cref{th:yes}, when $K \geq K^*$ and, in the pipelined form, $X \geq X^*$, we get that $P(\mathcal I)$ is true. Otherwise, either $K < K^*$ or $X < X^*$.

    When $K < K^*$, we use that $\wt(c) = \bigO(w)$, because the CSD form of a number needs at most 1 additional digit, to obtain:
    \begin{equation*}
        K^* = (\ceil{\log_2 \wt_{\max}} + 1) \cdot \sum_{c \in \mathcal{C}} \wt(c) = \bigO(\log_2 (w \cdot N) \cdot \#\mathcal{C} \cdot w \cdot N) = \text{size}_P(\mathcal I)^{\bigO(1)}
    \end{equation*}
    So $K = \text{size}_P(\mathcal I)^{\bigO(1)}$.
    
    Finally, when $X < X^*$, we will use that $K \leq 2^X \cdot \#\mathcal C$.
    This is proved by considering some instruction $I_t$ to see how it is produced.
    Its value only depends on the inputs and instructions from which it is reachable in the corresponding adder graph.
    The number of vertices in the subgraph induced by its ancestors is maximal whenever no sharing occurs (i.e., we have a tree-shaped structure ending in the node $I_t$), with $2^{\stage(t)}-1 \leq 2^X - 1$ instructions in total.
    Applying this to all $\#\mathcal C$ targets yields $K \leq \#\mathcal C \cdot (2^X-1) < \#\mathcal C \cdot 2^X$. We can conclude with:
    \begin{equation*}
        K < 2^X \cdot \# \mathcal{C} < 2^{X^*} \cdot \# \mathcal{C} = 2^{\ceil{\log_2 \wt_{\max}} + 1} \cdot \# \mathcal{C} = \bigO(w \cdot \# \mathcal{C}) = \text{size}_P(\mathcal I)^{\bigO(1)}
    \end{equation*}
    So $K = \text{size}_P(\mathcal I)^{\bigO(1)}$.
\end{proof}

\begin{remark}
    Since SCM is a special case of MCM and SoP is a special case of CMM, the given proof also works for these two variants. 
    It also yields a trivial preprocessing algorithm for instances with large $K$ and $X$.
\end{remark}

\subsection{Certificate-verification algorithm}

Even if we established polynomial bounds on $K$, the size of the fundamentals raises another difficulty. Indeed, the certificate-verification algorithm of \cref{th:nondeterministic} explicitly computes these fundamentals. While the word length of every target constant is bounded by $w$, which is polynomial in the instance size, this does not necessarily hold for non-target fundamentals. Let $W$ denote an upper bound on the word lengths of all fundamentals, with $W \geq w$.

From a practical perspective, assuming a fixed word size is natural: synthesized circuits operate on fixed-width words, which bounds the shift amounts $\lsh[t]$ and $\rsh[t]$ (cf.~\cref{def:slp_eval}) and ensures that all intermediate values fit within $W$ bits. From a theoretical perspective, however, a fixed word size is not necessary to establish membership in $\NP$.
It would be sufficient for $W$ to be polynomially bounded in the instance size.

Proving such a polynomial bound on $W$ appears challenging because shifts can be arbitrary\footnote{Note that Lefèvre found an exponential bound for shifts in SCM \cite{lefevre_multiplication_2001}.
But this bound is only exponential in $\textnormal{size}_P(\mathcal I)$ and it is unclear whether it can easily be adapted to CMM.}, and it is beyond the scope of this report. 
We therefore make the following assumption:
\begin{enumerate}[label=(\Alph*)]
    \item \label{ass:poly_W} $W$ is polynomial in the size of the instance.
\end{enumerate}

It is possible to verify a certificate for our problem instances in polynomial time. 
Throughout the analysis, we adopt the standard bit-complexity model: arithmetic operations (additions, shifts, comparisons, equality tests, etc) are not assumed to take constant time, but rather their running time is accounted for in terms of the bit-lengths of the operands.

\begin{theorem} \label{th:nondeterministic}
    Let $\mathcal I$ be an instance for any $P \in \Omega$, and let $C$ be an SLP which allegedly certifies that $P (\mathcal I)$ is true.
    Assuming \ref{ass:poly_W}, a deterministic verifier can check in polynomial time whether $C$ is a valid certificate.
\end{theorem}

\begin{proof}
    In all cases, the certificate $C$ is composed of the value of the operands, the operations and the left and right shifts.
    Depending on the problem $P$, a verifier needs to check the following properties:
    \begin{itemize}
        \item For all $P \in \Omega$: all vectors in $\mathcal{C}$ are produced. It can be achieved by first computing $eval(P)$, which needs $K$ shift-and-add operations over $W$ bits, and then comparing its value $v_t$ with all target constants. This can be done in time $\bigO(K \cdot W + K \cdot N \cdot \#\mathcal{C} \cdot w)$.
        \item For $P \in \{\mathrm{PMCM}, \mathrm{PCMM}\}$: pipelining is respected. First, determining $\stage$ can be achieved with a simple for-loop, which computes every $$\stage(t) = \max(\stage(x_t), \stage(y_t))+1$$ in time $\bigO(K \cdot \log(N+K))$, as the $\max$ must be computed on $\log_2(N+K)$ bits because $x_t, y_t \leq N+K$. 
        Then, we need to verify the following.
        \begin{itemize}
            \item Operands of $I_t$ come from the stage just before, which can be done with the same complexity (verifying equality between stages needs $\log_2(N+K)$ bits).
            \item There is some stage producing all target constants, which can be done in time $\bigO(K \cdot N \cdot \#\mathcal{C} \cdot w)$ (to compare each value to the target constants).
        \end{itemize}
        \item For $P = \textrm{MCM-FT}$: the adder graph respects the wanted topology. In fixed-topology setting, index conditions can easily be checked by verifying $\{ f(t), g(t) \} = \{x_t, y_t \}$ for every instruction $I_t$. This can be done in time $\bigO(K \cdot \log(N+K))$.
    \end{itemize}

    Assumption \ref{ass:poly_W} yields that $W$ is polynomial in the size of the instance.
    From \cref{th:yes_or_size}, either $P(\mathcal I)$ is true and we can return a true answer to the decision problem or $K$ is polynomial in the size of the instance.
    Therefore, all these costs are polynomial in the size of the input so we get the wanted certificate-verification algorithm.
\end{proof}

\begin{corollary} \label{thm:all_in_np}
    Assuming \ref{ass:poly_W}, we have $P \in \NP$ for all $P \in \Omega$.
\end{corollary}

The lower computational complexity bounds are the substantial part and occupy the following five sections.
\cref{sec:cmm} treats CMM, \cref{sec:pcmm} treats PCMM, \cref{sec:pmcm} treats PMCM, \cref{sec:mcm-ft} treats MCM with fixed topology and \cref{sec:mcm} treats general MCM.
Since all problems are in \NP{} by \cref{thm:all_in_np}, proving \NP-hardness immediately yields \NP-completeness.

\section{CMM is \texorpdfstring{\NP}{NP}-complete} \label{sec:cmm}

We start with the proof of \NP-hardness for CMM.
Instead of covering the reduction from the original conference paper~\cite{fiege_optimising_2026}, we give a new one because it shows \NP-hardness for a more restricted fragment of general CMM.
Membership in \NP{} is established by \cref{thm:all_in_np}, so it remains to show that CMM is \NP-hard.
We do so via a polynomial-time reduction from \emph{Vertex Cover} (VC), known to be \NP-complete~\cite{karp_reducibility_1972}.
Here we adopt the reduction from Vertex Cover to Ensemble Computation by Garey and Johnson \cite{garey_computers_2005}.
Even though the reduction and the completeness direction are essentially the same, the soundness direction is more complicated in our case because of the richer set of allowed instructions: additions, subtractions and shifts for CMM vs. set union of disjoint sets for EC.
This result is equal to the one by Boyar et al.~\cite{boyar_shortest_2008}, with a simplified proof and an accompanying formalization in Lean (cf.~\cref{sec:lean}).

\begin{decProb}[Vertex Cover (VC)] \label{dp:vc}
    \mbox{}\\
    \begin{tabular}{@{}ll@{}}
        \textbf{Input:} &
        \begin{minipage}[t]{0.85\linewidth}
            \begin{itemize}[nosep, leftmargin=*]
                \item a finite set of vertices $V$ with distinct labels,
                \item a finite set of undirected edges $E \subseteq \binom{V}{2}$,
                \item a bound $\kappa \in \Nat$ with $\kappa \leq \#V$.
            \end{itemize}
        \end{minipage}
    \end{tabular}
    
    \noindent\textbf{Question:} Is there some $V' \subseteq V$ with $\#V' \leq \kappa$ such that $\forall \ e = \{u,v\} \in E, \ u \in V'$ or $v \in V'$?
\end{decProb}

\subsection{The reduction}

Let $(V, E, \kappa)$ be a VC instance with $G = (V,E)$ a finite simple graph. We build a CMM instance $(N, K, \mathcal{C})$ as follows. The coordinate set is:
\begin{equation} \label{eq:cmm_coords}
    \mathcal{I} = V \cup \{ z \} \quad \text{and}
    \quad N := \#\mathcal{I} = \#V + 1 ,
\end{equation}
\text{i.e.} one coordinate per vertex and one distinguished \textit{hub} coordinate $z$. The rest of the components of the CMM instance are:
\begin{equation} \label{eq:cmm_bounds}
    \mathcal{C} := \{ \tau_e := \charvec{\{u,v,z\}} \mid e = (u, v) \in E\} \quad \text{and} \quad K := \#E + \kappa.
\end{equation}
Read as a matrix, $\mathcal{C}$ is an $\#E \times (\#V + 1)$ matrix over $\{0, 1\}$ with constant row weight 3. The hub column has weight $\#E$, the column of a vertex $v$ has weight $\deg(v)$.

\begin{lemma} \label{lem:cmm-reduction-poly}
    $(N,K,\mathcal{C})$ can be computed in time polynomial in the size of $(V, E, \kappa)$.
\end{lemma}

\begin{proof}
    Immediate from \eqref{eq:cmm_coords}--\eqref{eq:cmm_bounds}: the instance has $\#E$ target vectors of dimension $N = \#V+1$, each written down in time $\bigO(N)$.
\end{proof}

\begin{figure}[tbp]
    \centering
    \scalebox{0.8}{
    \begin{tikzpicture}
        \node[font=\large] at (3.75,12) {$\kappa=2$};

        \node[circle, draw, inner sep=2pt] (a) at (0,0) {$2$};
        \node[circle, draw, inner sep=2pt] (b) at (7.5,0) {$3$};
        \node[circle, draw, inner sep=2pt] (c) at (3.75,6.45) {$1$};
        \node[circle, draw, inner sep=2pt] (d) at (0,-6.45) {$4$};
        \node[circle, draw, inner sep=2pt] (e) at (7.5,-6.45) {$5$};
        \draw (a) -- (c) -- (b) -- (a) -- (d);
        \draw (e) -- (b);

        \node[font=\huge] at (15,0) {$\Rightarrow$};

        \node[font=\Large, align=left, anchor=west] at (18,0) {
            $\mathcal{C} = \{ \charvec{\{1,2,z\}},\ \charvec{\{2,3,z\}},\ \charvec{\{2,4,z\}},\charvec{\{1,3,z\}},\ \charvec{\{3,5,z\}} \}$ \\[1ex]
            $K = 5 + 2 = 7$
        };
    \end{tikzpicture}
}
    \caption{Example of the reduction from VC to CMM.}
    \label{fig:conversion_instances_cmm}
\end{figure}

\subsection{Completeness} \label{sec:cmm_completeness}

\begin{lemma} \label{lem:cmm_completeness}
    If $(V,E,\kappa)$ has a solution for VC, then $(N, K, \mathcal{C})$ has a solution for CMM.
\end{lemma}

\begin{proof}
    Let $V'$ be a vertex cover with $\#V' \leq \kappa$. For every edge $e = \{ u, v \} \in E$, choose a $\sigma(e) \in V' \cap e$ ($\neq \emptyset$ since $V'$ is a cover) and let $\bar{\sigma}(e) = e \setminus \{ \sigma(e) \}$.
    
    Consider the following sequence of shift-and-add operations:
    \begin{align*}
        \forall v \in V', \quad & c_v = \charvec{\{v\}} & \text{(Basis vectors)} \\
        & c_z = \charvec{\{z\}} & \text{(Basis vectors)} \\
        \forall v \in V', \quad & g_v = \charvec{\{v, z\}} & \text{(Stage 1)} \\
        \forall e \in E, \quad & t_e = g_{\sigma(e)}+ c_{\bar{\sigma}(e)} = \charvec{\{\sigma(e), \bar\sigma(e), z\}} = \tau_e & \text{(Stage 2)}
    \end{align*}
    We write $\mathcal{T} := \{ t_e \mid e \in E \}$.
    \begin{itemize}
        \item Its length is $\#V' + \#E \leq \#E + \kappa = K$.
        \item $t_e = \tau_e$ so $\mathcal{T} = \mathcal{C}$. Then $P$ produces all target constants.
    \end{itemize}
    $P$ therefore witnesses that $(N, K, \mathcal{C})$ is a yes-instance of CMM.
\end{proof}

\begin{figure}[t]
    \centering
    \scalebox{0.85}{
    \begin{tikzpicture}
        \addinput{-8,17}{i1}{$\charvec{\{1\}}$}
        \addinput{0,17}{i2}{$\charvec{\{2\}}$}
        \addinput{8,17}{i3}{$\charvec{\{3\}}$}
        \addinput{18,17}{i4}{$\charvec{\{4\}}$}
        \addinput{38,17}{i5}{$\charvec{\{5\}}$}
        \addinput{48,17}{iz}{$\charvec{\{z\}}$}
        \addnode{2,7}{g2}{0}{0}{1}{1}{$\charvec{\{2,z\}}$}{1}
        \addnode{31,7}{g3}{0}{0}{1}{1}{$\charvec{\{3,z\}}$}{1}
        \addnode{-4,-7}{t12}{0}{0}{1}{1}{$\charvec{\{1,2,z\}}$}{0}
        \addnode{6,-7}{t23}{0}{0}{1}{1}{$\charvec{\{2,3,z\}}$}{0}
        \addnode{16,-7}{t24}{0}{0}{1}{1}{$\charvec{\{2,4,z\}}$}{0}
        \addnode{26,-7}{t13}{0}{0}{1}{1}{$\charvec{\{1,3,z\}}$}{0}
        \addnode{36,-7}{t35}{0}{0}{1}{1}{$\charvec{\{3,5,z\}}$}{0}

        \draw[hwbus] (iz) -- ++(0,-4) coordinate (iz);
        \draw[hwbus] (i1) -- ++(0,-3) coordinate (i1);
        \draw[hwbus] (i2) -- ++(0,-3) coordinate (i2);
        \draw[hwbus, name path=i3i3] (i3) -- ++(0,-5) coordinate (i3);
        \draw[hwbus] (i4) -- ++(0,-3) coordinate (i4);
        \draw[hwbus] (i5) -- ++(0,-3) coordinate (i5);

        \draw[hwbus, ->] (t24.south) -- ++(0,-3);
        \draw[hwbus, ->] (t23.south) -- ++(0,-3);
        \draw[hwbus, ->] (t12.south) -- ++(0,-3);
        \draw[hwbus, ->] (t13.south) -- ++(0,-3);
        \draw[hwbus, ->] (t35.south) -- ++(0,-3);

        \draw[hwbus, name path=i2g2] (i2) -| (g2i0);
        \draw[hwbus, name path=izg2] (iz) -| (g2i1);
        \draw[hwbus, name path=i3g3] (i3) -| (g3i0);
        \draw[hwbus] (iz) -| (g3i1);

        \draw[hwbus] (g2o) -| (t12i1);
        \draw[hwbus] (i1) -| (t12i0);
        \draw[hwbus] (g2o) -| (t23i0);
        \draw[hwbus, name path=i3t23] (i3) -| (t23i1);
        \draw[hwbus, name path=g2t24] (g2o) -| (t24i0);
        \draw[hwbus, name path=i4t24] (i4) -| (t24i1);
        \draw[hwbus] (g3o) -| (t13i1);
        \draw[hwbus, name path=i1t13] (i1) -| (t13i0);
        \draw[hwbus] (g3o) -| (t35i0);
        \draw[hwbus, name path=i5t35] (i5) -| (t35i1);

        \interhalfcircle{i3t23}{g2t24}{-90}
        \interhalfcircle{i3i3}{izg2}{-90}
        \interhalfcircle{i3i3}{i1t13}{-90}
            \interhalfcircle{i3g3}{i4t24}{-90}
        \interhalfcircle{i3g3}{i1t13}{-90}
        \interhalfcircle{izg2}{i5t35}{-90}
        \interhalfcircle{izg2}{i4t24}{-90}
        \interhalfcircle{izg2}{i3g3}{-90}
        \interhalfcircle{izg2}{i1t13}{-90}
        \interhalfcircle{i1t13}{i2g2}{-90}
        \interhalfcircle{i1t13}{i3t23}{-90}
        \interhalfcircle{i1t13}{i4t24}{-90}

        \begin{scope}[yshift=4ex,xshift=-30ex]
            \node[font=\Huge] at (15,0) {$\Leftrightarrow$};

            \node[circle, inner sep=2pt, color=white, fill=black] (a) at (0,0) {2};
            \node[circle, inner sep=2pt, color=white, fill=black] (b) at (7.5,0) {3};
            \node[draw, circle, inner sep=2pt] (c) at (3.75,6.45) {1};
            \node[draw, circle, inner sep=2pt] (d) at (0,-6.45) {4};
            \node[draw, circle, inner sep=2pt] (e) at (7.5,-6.45) {5};
            \draw (a) -- (c) -- (b) -- (a) -- (d);
            \draw (e) -- (b);

            \node[font=\large] at (3.75,-12) {$V' = \{ 2,3 \}$};
        \end{scope}
    \end{tikzpicture}
}
    \caption{Example of conversion between solutions, c.f. Fig.~\ref{fig:conversion_instances_cmm}.}
    \label{fig:cmm_solution}
\end{figure}

\subsection{Soundness}

The soundness proof mainly relies on a consequence of the evaluation of an SLP in \cref{def:slp_eval}: 
\begin{equation} \label{eq:gate}
    \forall \ t \in \llbracket N+1, N+K \rrbracket,  \ 2^r v_t = \alpha \cdot v_{x_t} + \beta \cdot v_{y_t} \quad \text{for some } r \in \mathbb{N} \text{ and } \alpha, \beta \in \mathbb {Z}^*.
\end{equation}

Let $P$ be a SLP generating $\mathcal C$. We will assume that all values are different, as redundant values are useless in CMM. 
Let $\mathcal{X}$ be the set of \textit{extra nodes}, \textit{i.e.} with value outside $\mathcal{C}$ and different from the unit vectors.
The number of extra nodes is bounded by
\begin{equation} \label{eq:extras}
    \#\mathcal{X} = \#P - \#\mathcal C \leq K - \#\mathcal C = \#E + \kappa - \#E = \kappa .
\end{equation}

\begin{lemma}[Targets need an extra operand] \label{lem:no_known}
    $v_t \in \mathcal{C} \implies v_{x_t} \in \mathcal{X} \ \text{or} \ v_{y_t} \in \mathcal{X}$.
\end{lemma}

\begin{proof}
    Suppose for the sake of a contradiction that both operands of some target node $v_t = \tau_e \in \mathcal{C}$ are inputs or target nodes.
    By \eqref{eq:gate}, $2^r \cdot \tau_e = \alpha \cdot v_{x_t} + \beta \cdot v_{y_t}$ with $r \in \mathbb{N}$ and $\alpha, \beta \in \mathbb{Z}^*$.
    
    \begin{enumerate}
        \item If $v_{x_t} = \charvec{\{i\}}$ and $v_{y_t} = \charvec{\{j\}}$, then $\#\supp(\alpha \cdot \charvec{\{i\}} +\beta \cdot \charvec{\{j\}}) \le 2 < 3 = \#\supp(2^r \cdot \tau_e)$. This is impossible.
        
        \item Without loss of generality, if $v_{x_t} = \charvec{\{i\}}$ and $v_{y_t} = \tau_f$ with $e \neq f$ then $\alpha \cdot \charvec{\{i\}} = 2^r \cdot \tau_e - \beta \cdot \tau_f$.
        Take $u' \in e \setminus f$ and $v' \in f \setminus e$ (they exist as $e \neq f$ are 2-sets).
        The right-hand side has entry $2^r$ at $u'$ and $-\beta \neq 0$ at $v'$, so it is not a multiple of a unit vector. Impossible.
        
        \item If $v_{x_t} = \tau_f$ and $v_{y_t} = \tau_g$ with $e \notin \{f,g\}$:
        if $f = g$ then $2^r \cdot \tau_e = (\alpha + \beta) \cdot \tau_f$ forces equal supports, hence $e = f$. This is impossible. 
        So $f \neq g$. 
        Write $e := \{u, v\}$.
        We have $e \subseteq \supp(\tau_e) \subseteq f \cup g$, $e \neq f$ and $e \neq g$, so, up to renaming, $u \in f \setminus g$ and $v \in g \setminus f$.
        Comparing entries gives $2^r = \alpha$ at $u$, $2^r = \beta$ at $v$ and $2^r = \alpha + \beta = 2^{r+1}$ at $z$. This is also impossible.
    \end{enumerate}
\end{proof}

\paragraph{Idea of the remaining soundness proof.}
Pretend that all extra nodes have value $0$. Each extra node then gives one linear equation between coordinates, which we use to substitute one coordinate by a multiple of another one (as in Gaussian elimination). We do this in program order, one substitution per extra node. As long as all earlier nodes have a support of size at most~$1$ after the substitutions, an extra node yields an equation in at most two coordinates, so a substitution never increases supports. By \cref{lem:no_known}, a target has an extra operand, which is now $0$, so the target is a multiple of its other operand and has support of size at most $1$ too. Since $\tau_e = \charvec{\{u,v,z\}}$ has support of size $3$, this is only possible if $u$ or $v$ was substituted away, or if $z$ was rewritten as a multiple of $\charvec{\{u\}}$ or $\charvec{\{v\}}$. This yields the cover. Note that the program $P$ is \emph{not} modified; the sequence of sets and maps below is only used to extract the cover.

\paragraph{Construction.}
We define sets $A_t \subseteq \mathcal{I}$ of \emph{eliminated} coordinates and linear maps $\pi_t : \mathbb{Z}^\mathcal{I} \to \mathbb{Z}^\mathcal{I}$ for $t \in \llbracket N, N+\#P \rrbracket$, by recursion on $t$. We start with $A_N := \emptyset$ and $\pi_N :=$ id. Let $t > N$ and let $w := \pi_{t-1}(v_t)$, \textit{i.e.} $v_t$ rewritten with the substitutions made $\textit{before}$ step $t$.
We set:
\begin{itemize}
    \item if $v_t \in \mathcal{X}$ and $w \neq 0$: choose any $p \in \supp(w)$ (we show below that $\#\supp(w) \leq 2$) and let $q$ be the other element of $\supp(w)$, if it exists. Let $A_t := A_{t-1} \cup \{ p \}$ and $\sigma_t$ be the linear map defined on the basis by:
    \begin{equation*}
        \sigma_t(\charvec{\{p\}}) := - w[q] \cdot \charvec{\{q\}} \ \ \text{(or $0$ if there is no $q$)}, \quad \sigma_t(\charvec{\{i\}}) := w[p] \cdot \charvec{\{i\}} \ \ (i \neq p), 
    \end{equation*}
    \item otherwise: $A_t := A_{t-1}$ and $\sigma_t := $ id.
\end{itemize}
Finally $\pi_t := \sigma_t \circ \pi_{t-1}$. Two immediate facts:
\begin{enumerate}[label=(F\arabic*),nosep]
    \item\label{fact:zero} In the first case, $\sigma_t(w) = w[p] \cdot \sigma_t(\charvec{\{p\}}) + w[q] \cdot \sigma_t(\charvec{\{q\}}) = -w[p]w[q] \cdot \charvec{\{q\}} + w[q]w[p] \cdot \charvec{\{q\}} = 0$. If there is no $q$, then $\sigma_t(w) = w[p] \cdot 0 = 0$.
    \item\label{fact:small} $\sigma_t$ maps vectors of support size $\leq 1$ to vectors of support size $\leq 1$.
\end{enumerate}

\begin{lemma}[Invariants of the elimination] \label{lem:elimination}
    For every $t \in \llbracket N, N+\#P \rrbracket$:
    \begin{enumerate}[label=(I\arabic*),nosep]
        \item\label{inv:size} $\#A_t \le \#\mathcal{X}$;
        \item\label{inv:input} $\forall \ i \in \mathcal{I}, \ \#\supp(\pi_t(\charvec{\{i\}})) \leq 1$ and $\supp(\pi_t(\charvec{\{i\}})) \cap A_t = \emptyset$;
        
        $\forall \ i \notin A_t, \ \supp(\pi_t(\charvec{\{i\}})) = \{i\}$;
        \item\label{inv:node} $\forall \ j \le t$, if $v_j \in \mathcal{X}$, then $\pi_t(v_j) = 0$, otherwise $\#\supp(\pi_t(v_j)) \le 1$.
    \end{enumerate}
\end{lemma}

\begin{proof}
    By induction on $t$. For $t = N$, $\pi_N = \mathrm{id}$ and $A_N = \emptyset$; nodes $j \le N$ are inputs, with support of size $1$. Let $t > N$, assume invariants for $t-1$ and let $w := \pi_{t-1}(v_t)$.

    \smallskip
    $x_t, y_t < t$ so by \ref{inv:node} for $t-1$, $\#\supp(\pi_{t-1}(v_{x_t})), \#\supp(\pi_{t-1}(v_{y_t})) \leq 1$. By \eqref{eq:gate} and linearity
    \begin{equation}
        2^r w = \alpha \cdot \pi_{t-1}(v_{x_t}) + \beta \cdot \pi_{t-1}(v_{y_t})
        \tag{$\dagger$}
    \end{equation}
    so $\#\supp(w) \leq 2$.

    \smallskip
    \emph{Case $v_t \in \mathcal{X}$ and $w \ne 0$.}
    \begin{itemize}[nosep]
        \item \ref{inv:size}: one element is added to $A_t$ and one more extra node is processed.
        \item \ref{inv:input}: Let $\supp(w) = \{ p, q \}$ as denoted in the construction. $p, q \notin A_{t-1}$ because:
        \begin{equation*}
           \supp(w) \cap A_{t-1} \underset{(\dagger)}{\subseteq} (\supp(\pi_{t-1}(v_{x_t})) \cup \supp(\pi_{t-1}(v_{y_t}))) \cap A_{t-1} \underset{\ref{inv:input} \text{ for } t-1}{=} \emptyset \cup \emptyset = \emptyset
        \end{equation*}
        Now let $\supp(\pi_{t-1}(\charvec{\{i\}})) = \{j\}$ with $j \notin A_{t-1}$. If $j \ne p$, then $\supp(\sigma_t(\pi_{t-1} ( \charvec{\{j\}}))) = \{j\}$ with $j \notin A_{t-1} \cup \{p\} = A_t$. If $j = p$, then $\supp(\sigma_t(\pi_{t-1}(\charvec{\{p\}}))) = \{q\}$ (or $\emptyset$) with $q \notin A_{t-1} \cup \{p\}$. Finally, if $i \notin A_t$, then $\supp(\pi_{t-1}(\charvec{\{i\}})) = \{i\}$ with $i \ne p$, so $\supp(\sigma_t(\pi_{t-1}(\charvec{\{i\}}))) = \{i\}$.
        \item \ref{inv:node}: $\pi_t(v_t) = \sigma_t(w) = 0$ by \ref{fact:zero}. For $j < t$, we have $\pi_t(v_j) = \sigma_t(\pi_{t-1}(v_j))$: vectors with support of size $\leq 1$ are preserved by \ref{fact:small}.
    \end{itemize}
            
    \smallskip
    \emph{Otherwise.} Then \ref{inv:size} and \ref{inv:input} are unchanged, and for \ref{inv:node} only $v_t$ is new.
    \begin{itemize}[nosep]
        \item If $v_t \in \mathcal{X}$, then $w = 0$ (otherwise we are in the first case) so $\pi_t(v_t) = \sigma_t(w) = w = 0$.
        \item If $v_t \in \mathcal{C}$, then by \cref{lem:no_known} one operand is extra, say $v_{x_t} \in \mathcal{X}$, so $\pi_{t-1}(v_{x_t}) = 0$ by \ref{inv:node} for $t-1$. 
        Hence by $(\dagger)$, $2^r \cdot \pi_t(v_t) = 2^r \cdot w = \beta \cdot \pi_{t-1}(v_{y_t})$, so $\#\supp(\pi_t(v_t)) = \#\supp(\pi_{t-1}(v_{y_t})) \leq 1$, by \ref{inv:node} for $t-1$.
    \end{itemize}
    \qedhere
\end{proof}

\begin{lemma} \label{lem:cmm_soundness}
    If $(N, K, \mathcal C)$ has a solution for CMM, then $(V, E, \kappa)$ has a solution for VC.
\end{lemma}

\begin{proof}
    Let $P$ be a solution. Let $A := A_{N+K}$, $\pi := \pi_{N+K}$ and $h := \pi(\charvec{\{z\}})$.
    Define:
    \[
        V' := (A \cap V) \cup (\supp(h) \cap V).
    \]

    \emph{Size.} If $z \notin A$, then $\supp(h) = \{z\}$ by \ref{inv:input}, so $\supp(h) \cap V = \emptyset$ and $\#V' \le \#A$. If $z \in A$, then $z \notin V$ gives $\#(A \cap V) \le \#A - 1$, and $\#(\supp(h) \cap V) \le 1$, so $\#V' \le \#A$. In both cases $\#V' \le \#A \le \#\mathcal{X} = \kappa$ by \eqref{eq:extras} and \ref{inv:size}.

    \emph{Cover.} Let $e = \{u, v\} \in E$. If $u \in A$ or $v \in A$, $e$ is covered by $A \cap V \subseteq V'$. Otherwise, \ref{inv:input} gives $\pi(\charvec{\{u\}}) = c_u \cdot \charvec{\{u\}}$ and $\pi(\charvec{\{v\}}) = c_v \cdot \charvec{\{v\}}$ with $c_u, c_v \ne 0$, so
    \[
        \pi(\tau_e) = h + c_u \cdot \charvec{\{u\}} + c_v \cdot \charvec{\{v\}}.
    \]
    Since $\#\supp(\pi(\tau_e)) \le 1$ by \ref{inv:node}, $\pi(\tau_e)[u] = 0$ or $\pi(\tau_e)[v] = 0$. If $\pi(\tau_e)[u] = 0$, then $h[u] = -c_u \ne 0$, and symmetrically for $v$. Hence $u$ or $v$ lies $\supp(h)$ so $e$ is covered by $\supp(h) \cap V \subseteq V'$.

    Therefore $V'$ is a vertex cover with $\#V' \le \kappa$.
\end{proof}

An immediate consequence of the \NP-hardness of VC \cite{garey_computers_2005} and Lem.~\ref{lem:cmm-reduction-poly}, \ref{lem:cmm_completeness} and \ref{lem:cmm_soundness} is the following:

\begin{theorem} \label{thm:cmm_NPhard}
    CMM is \NP-hard, and hence, together with \cref{thm:all_in_np}, \NP-complete.
\end{theorem}

\subsection{Restricted fragments} \label{sec:cmm_fragments}

A close inspection of the construction above shows us that CMM is already \NP-hard in the following restricted cases (or any combination thereof):
\begin{enumerate}[label=(\roman*),nosep]
    \item all target vectors are in $\{0, 1\}$;
    \item all target vectors have exactly three non-zero entries;
    \item when assuming any unsigned word size $\ge 1$ or signed word size $\ge 2$ (to represent $0$ and $1$);
    \item when only additions are allowed and all shifts are zero.
\end{enumerate}
\begin{remark}[Consequences for VAS and CoS]
    This combination gives a rigorous confirmation of the bound on the \NP-hardness of Collection of Sums (cf.~\cref{sec:related_gap}) and therefore also Vectorial Addition Sequences.
    VAS remains \NP-hard for vectors over $\{0,1\}$-entries where each vector has exactly three ones. 
    This consequently also applies for CoS, because it is just the restriction of VAS to vectors over $\{0,1\}$-entries.
    Hence, CoS remains \NP-hard for sums over three summands, each.
\end{remark}

\section{PCMM is \texorpdfstring{\NP}{NP}-complete}
\label{sec:pcmm}

Membership in \NP{} is established by \cref{thm:all_in_np}, so it remains to show that PCMM is \NP-hard.
We do so via a polynomial-time reduction from Vertex Cover (\cref{dp:vc}).
Using the $\text{VC} \to \text{CMM}$ reduction (with the exact same budget) also for PCMM preserves soundness, but the completeness direction fails due to the pipelining constraints.
However, increasing the budget until completeness holds unconditionally, breaks soundness in the general case, so we are forced to slightly modify the reduction.
It is still very similar to the previous one, with the exception that we do not use one \emph{global hub} $z$, but instead allocate one \emph{private hub} for each individual edge.

The whole proof rests on one elementary fact about supports.

\begin{lemma}[Supports]\label{lem:supp}
    Let $z$ be the result of an instruction with operands $x,y$ in a well-formed SLP. Then
    \begin{enumerate}[label=(\alph*),nosep]
        \item $\supp(z) \subseteq \supp(x) \cup \supp(y)$;
        \item if $i$ lies in exactly one of $\supp(x)$ and $\supp(y)$, then $i \in \supp(z)$.
    \end{enumerate}
\end{lemma}

\begin{proof}
    For every operation, we write $2^{s^r} z_t = \lambda z_{x_t}+ \mu z_{y_t}$ with $\lambda, \mu \in \{ \pm 1, \pm 2^{s^\ell} \}$,
    both non-zero. 
    Both claims directly follow from evaluating the expression coordinate-wise.
\end{proof}

\subsection{The reduction}

Let $(G,\kappa)$ be a VC instance with $G=(V,E)$. 
We build a PCMM instance $(N, K, X, \mathcal{C})$ as follows. The coordinate set is:
\begin{equation*}
    \mathcal{I} := V \cup W \quad \text{and} \quad N := \#V+\#E
\end{equation*}
where any $w_e \in W$ is a new symbol $\notin V$ for a given edge $e \in E$, and all $w_e$ are pairwise distinct. 
Hence, $\#W = \#E$.
The instance $(N, K, X, \mathcal{C})$ is
\begin{equation}\label{eq:pcmm_reduction}
    \mathcal{C} := \{ \tau_e := \charvec{\{u,v,w_e\}} \mid e = \{u,v\} \in E\}, \quad K := 2\#E + \kappa, \quad X:=2.
\end{equation}
It is computable in polynomial time and the vectors $\tau_e$ are pairwise distinct, because $w_e$ occurs only in $\tau_e$. 
So $\#\mathcal{C} = \#E$.
An example for a conversion of VC to PCMM is shown in \cref{fig:pcmm_reduction}.

\begin{figure}[t]
    \centering
    \scalebox{0.8}{
    \begin{tikzpicture}
        \node[font=\large] at (3.75,12) {$\kappa=2$};

        \node[circle, draw, inner sep=2pt] (a) at (0,0) {$2$};
        \node[circle, draw, inner sep=2pt] (b) at (7.5,0) {$3$};
        \node[circle, draw, inner sep=2pt] (c) at (3.75,6.45) {$1$};
        \node[circle, draw, inner sep=2pt] (d) at (0,-6.45) {$4$};
        \node[circle, draw, inner sep=2pt] (e) at (7.5,-6.45) {$5$};
        \draw (a) -- (c) -- (b) -- (a) -- (d);
        \draw (e) -- (b);

        \node[font=\huge] at (15,0) {$\Rightarrow$};

        \node[font=\large, align=left, anchor=west] at (20,0) {
            $\mathcal{C} = \{ \charvec{\{1,2,w_{12}\}}, \ \charvec{\{1,3,w_{13}\}}, \ \charvec{\{2,3,w_{23}\}}, \charvec{\{2,4,w_{24}\}}, \ \charvec{\{3,5,w_{35}\}} \}$ \\[1ex]
            $K = 2 \cdot 5 + 2 = 12 \qquad X = 2$
        };
    \end{tikzpicture}
}
    \caption{Example of the reduction from \VC{} to \textnormal{PCMM}.}
    \label{fig:pcmm_reduction}
\end{figure}

Note the similarity to the reduction used for CMM. 
The increase in budget is needed to respect the pipelining constraints, and the main difficulty in the soundness proof lies in showing that these excess instructions cannot be used to derive \emph{cheap} target constructions.

\begin{theorem}\label{thm:pcmm_main}
    PCMM$(N, K, X, \mathcal{C})$ holds if and only if $\VC(G, \kappa)$ holds. Consequently,
    PCMM is $\NP$-hard for $X = 2$ and for targets in $\{0,1\}^N$ with exactly three non-zero
    entries.
\end{theorem}

\subsection{Completeness}

Let $V'$ be a vertex cover with $\#V' \le \kappa$. For each edge $e$, choose an endpoint
$\rho(e) \in V'$ and let $\bar{\rho}(e) = e \setminus \rho(e)$ be the other endpoint. The SLP consists of:

\begin{center}
    \begin{tabular}{@{}lllr@{}}
        \toprule
        Stage & Node & Instruction & Count\\
        \midrule
        1 & $d_v = \charvec{\{v\}}$ for $v \in V'$ & $(\charvec{\{v\}} + \charvec{\{v\}}) \gg 1$ & $\#V'$ \\
        1 & $g_e = \charvec{\{\bar{\rho}(e), w_e\}}$ for $e \in E$ & $\charvec{\{\bar{\rho}(e)\}} + \charvec{\{w_e\}}$ & $\#E$ \\
        2 & $\tau_e$ for $e \in E$ & $d_{\rho(e)} + g_e$ & $\#E$ \\
        \bottomrule
    \end{tabular}
\end{center}

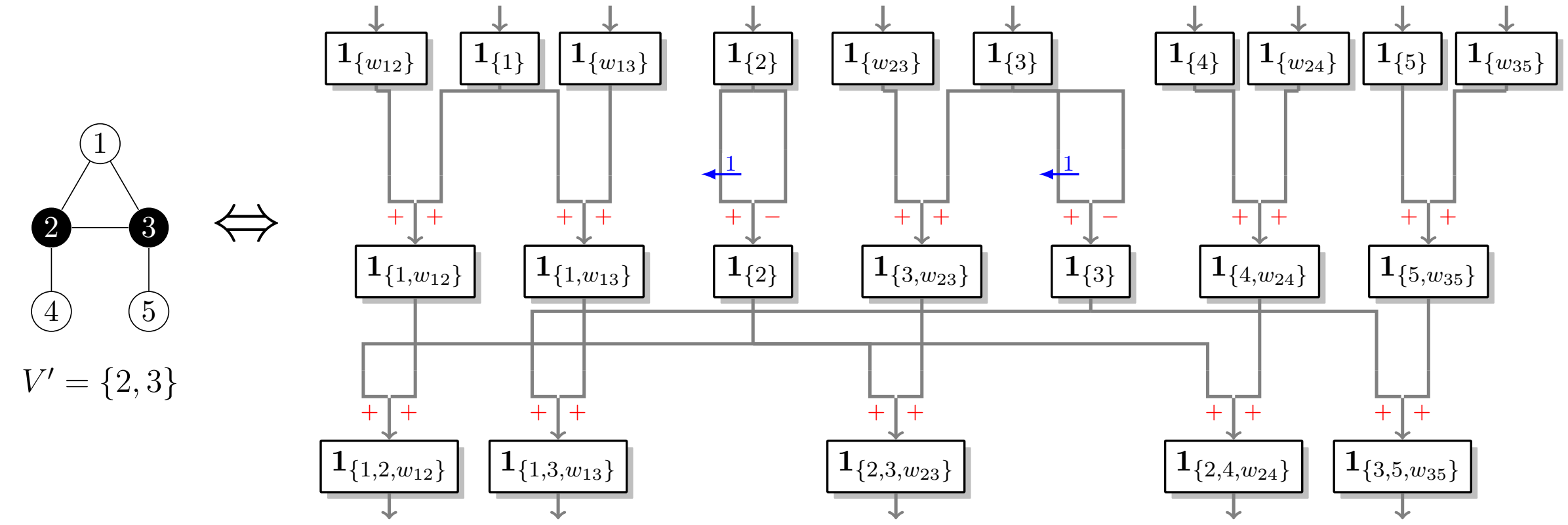
\begin{figure}[tbp]
    \centering
    \resizebox{\linewidth}{!}{
    \begin{tikzpicture}
        \addinput{-3,15}{iw12}{$\charvec{\{w_{12}\}}$}
        \addinput{6.5,15}{i1}{$\charvec{\{1\}}$}
        \addinput{15,15}{iw13}{$\charvec{\{w_{13}\}}$}
        \addinput{26,15}{i2}{$\charvec{\{2\}}$}
        \addinput{36,15}{iw23}{$\charvec{\{w_{23}\}}$}
        \addinput{46,15}{i3}{$\charvec{\{3\}}$}
        \addinput{60,15}{i4}{$\charvec{\{4\}}$}
        \addinput{68,15}{iw24}{$\charvec{\{w_{24}\}}$}
        \addinput{76,15}{i5}{$\charvec{\{5\}}$}
        \addinput{84,15}{iw35}{$\charvec{\{w_{35}\}}$}
        \addnode{0,4}{g12}{0}{0}{1}{1}{$\charvec{\{1,w_{12}\}}$}{0}
        \addnode{13,4}{g13}{0}{0}{1}{1}{$\charvec{\{1,w_{13}\}}$}{0}
        \addnode{39,4}{g23}{0}{0}{1}{1}{$\charvec{\{3,w_{23}\}}$}{0}
        \addnode{65,4}{g24}{0}{0}{1}{1}{$\charvec{\{4,w_{24}\}}$}{0}
        \addnode{78,4}{g35}{0}{0}{1}{1}{$\charvec{\{5,w_{35}\}}$}{0}
        \addnode{26,4}{d2}{$1$}{0}{1}{-1}{$\charvec{\{2\}}$}{1}
        \addnode{52,4}{d3}{$1$}{0}{1}{-1}{$\charvec{\{3\}}$}{1}
        \addnode{-2,-11}{t12}{0}{0}{1}{1}{$\charvec{\{1,2,w_{12}\}}$}{0}
        \addnode{11,-11}{t13}{0}{0}{1}{1}{$\charvec{\{1,3,w_{13}\}}$}{0}
        \addnode{37,-11}{t23}{0}{0}{1}{1}{$\charvec{\{2,3,w_{23}\}}$}{0}
        \addnode{63,-11}{t24}{0}{0}{1}{1}{$\charvec{\{2,4,w_{24}\}}$}{0}
        \addnode{76,-11}{t35}{0}{0}{1}{1}{$\charvec{\{3,5,w_{35}\}}$}{0}

        \foreach \t in {t12,t13,t23,t24,t35} {\draw[hwbus, ->] (\t.south) -- ++(0,-2);}
        \foreach \i in {iw12,i1,iw13,i2,iw23,i3,i4,iw24,i5,iw35}
            {\draw[hwbus] (\i) -- ++(0,-2.5) coordinate (\i);}

        \draw[hwbus] (iw12) -| (g12i0);
        \draw[hwbus] (i1) -| (g12i1);
        \draw[hwbus] (i1) -| (g13i0);
        \draw[hwbus] (iw13) -| (g13i1);
        \draw[hwbus] (i2) -| (d2i0);
        \draw[hwbus] (i2) -| (d2i1);
        \draw[hwbus] (iw23) -| (g23i0);
        \draw[hwbus] (i3) -| (g23i1);
        \draw[hwbus] (i3) -| (d3i0);
        \draw[hwbus] (i3) -| (d3i1);
        \draw[hwbus] (i4) -| (g24i0);
        \draw[hwbus] (iw24) -| (g24i1);
        \draw[hwbus] (i5) -| (g35i0);
        \draw[hwbus] (iw35) -| (g35i1);

        \draw[hwbus] (d2o) -- ++(0,-2.5) coordinate (d2o);
        \draw[hwbus] (d2o) -| (t12i0);
        \draw[hwbus] (d2o) -| (t23i0);
        \draw[hwbus] (d2o) -| (t24i0);
        \draw[hwbus] (d3o) -| (t13i0);
        \draw[hwbus] (d3o) -| (t35i0);
        \foreach \e in {12,13,23,24,35} {\draw[hwbus] (g\e.south) -- (t\e i1);}

        \begin{scope}[yshift=2ex,xshift=-28ex]
            \node[font=\Huge] at (15,0) {$\Leftrightarrow$};

            \node[circle, inner sep=2pt, color=white, fill=black] (a) at (0,0) {2};
            \node[circle, inner sep=2pt, color=white, fill=black] (b) at (7.5,0) {3};
            \node[draw, circle, inner sep=2pt] (c) at (3.75,6.45) {1};
            \node[draw, circle, inner sep=2pt] (d) at (0,-6.45) {4};
            \node[draw, circle, inner sep=2pt] (e) at (7.5,-6.45) {5};
            \draw (a) -- (c) -- (b) -- (a) -- (d);
            \draw (e) -- (b);

            \node[font=\large] at (3.75,-12) {$V' = \{ 2,3 \}$};
        \end{scope}
    \end{tikzpicture}
}
    \caption{Example of conversion between solutions (cf.\ \cref{fig:pcmm_reduction}) with 
    $\rho(\{1,2\}) = \rho(\{2,3\}) = \rho(\{2,4\}) = 2$
    and 
    $\rho(\{1,3\}) = \rho(\{3,5\}) = 3$.
    Stage~$1$ computes the copies $d_2,d_3$ of the cover vertices and the nodes $g_e = \charvec{\{\bar{\rho}(e), w_e\}}$, stage~$2$
    computes the targets $\tau_e = d_{\rho(e)} + g_e$. These are $2+5+5=12=K$ instructions.}
    \label{fig:pcmm_solution}
\end{figure}

Indeed,
\begin{align*}
    d_{\rho(e)} + g_e & = \charvec{\{\rho(e)\}} + \charvec{\{\bar{\rho}(e), w_e\}} \\
    & = \charvec{\{\rho(e), \bar{\rho}(e), w_e\}} \\
    & = \tau_e.
\end{align*}
The length is $\#V' + 2\#E \le K$. All divisions are trivial. The operands of stage-1 nodes are
in stage~0 and those of stage-2 nodes are in stage~1, so \eqref{eq:wf_pipe_operands} holds. 
The depth is at most~$2$, and all targets are in $\sigma_2(P)$, which gives $\stage(P) \leq X$ and
\eqref{eq:wf_pipe_targets}.
\Cref{fig:pcmm_solution} shows a construction for the example in \cref{fig:pcmm_reduction}.

\subsection{Soundness}

Let $P$ be a well-formed SLP with \eqref{eq:wf_pipe_operands}--\eqref{eq:wf_pipe_targets} and $\stage(P) \leq X$ as well as $\mathcal{C} \subseteq \eval(P)$. 
We may assume $E\neq\emptyset$, otherwise $V' = \emptyset$ would be a trivial cover. 
Throughout, we use the term \emph{node} to reference, depending on the context, either an instruction $I_t \in P$ or its associated value $z_t$.
Two nodes are considered different even if they have equal values, because they are associated to different instructions.

\begin{lemma}\label{lem:stage1}
    Every node in stage~$1$ has a support of size at most~$2$.
\end{lemma}
\begin{proof}
    By the definition of stages, both operands have stage~$0$, so they are unit vectors. 
    Apply \cref{lem:supp}(a).
\end{proof}

\begin{lemma}\label{lem:production}
    For each $e=\{u,v\}\in E$ there is a node of stage~$2$ with value $\tau_e$, and its two operands
    $a,b$ are different nodes of stage~$1$ with
    \[
        \supp(a), \supp(b) \subseteq \{u, v, w_e\}, \quad
        \supp(a) \cup \supp(b) = \{u, v, w_e\}.
    \]
\end{lemma}

\begin{proof}
    By \eqref{eq:wf_pipe_targets}, $\tau_e$ has a stage~$k \le 2$. Since $\#\supp(\tau_e) = 3$, the value is neither
    a unit vector nor, by \cref{lem:stage1}, a stage-$1$ value. So $k = 2$, and $\tau_e$ is the result of
    a node of stage~$2$. By \eqref{eq:wf_pipe_operands}, both its operands are in stage~$1$.
    
    \Cref{lem:supp}(a) gives $\{u,v,w_e\}\subseteq\supp(a)\cup\supp(b)$. By \cref{lem:stage1} each operand
    contains at most two of these three coordinates, so $a$ and $b$ are different.
    
    Now suppose $a$ contains a coordinate $i \notin \{ u, v, w_e \}$. Then $a$ contains at most one
    coordinate of $\{u,v,w_e\}$, because $\#\supp(a) \le 2$. Hence $b$ contains the other two. Thus
    $\supp(b)$ is exactly those two coordinates, and $i \notin \supp(b)$. By \cref{lem:supp}(b),
    $i \in \supp(\tau_e)$, which is a contradiction. The same argument applies to~$b$.
\end{proof}

\Cref{tab:productions} lists the resulting shapes up to swapping $a,b$ and $u,v$.

\begin{table}[t]
    \centering
    \caption{All support patterns of the operands of $\tau_e$, up to swapping $a,b$ and $u,v$;
    note that $b$ always contains at least one vertex in $e$ and no vertex that does not lie in $e$.}
    \label{tab:productions}
    \begin{tabular}{@{}lll@{}}
        \toprule
        $\supp(a)$ & $\supp(b)$ & Example, giving $a + b = \tau_e$ \\
        \midrule
        $\{ w_e \}$ & $\{u,v\}$ & $a=\charvec{\{w_e\}}$, $b=\charvec{\{u\}} + \charvec{\{v\}}$\\
        $\{ w_e, u \}$ & $\{v\}$ & $a=\charvec{\{w_e\}} + \charvec{\{u\}}$, $b=\charvec{\{v\}}$\\
        $\{ w_e, u \}$ & $\{u,v\}$ & $a=\charvec{\{w_e\}} + 2 \cdot \charvec{\{u\}}$, $b=\charvec{\{v\}} - \charvec{\{u\}}$\\
        $\{ w_e, u \}$ & $\{w_e,v\}$ & $a=2 \cdot \charvec{\{w_e\}} + \charvec{\{u\}}$, $b=\charvec{\{v\}}-\charvec{\{w_e\}}$ \\
        \bottomrule
    \end{tabular}
\end{table}

\begin{proof}[Proof of soundness in \cref{thm:pcmm_main}]
    For each edge $e = \{ u, v \}$, choose a producing node $t_e$ of stage~$2$ with operands as in
    \cref{lem:production}. 
    Since $w_e \in \supp(a) \cup \supp(b)$, we may name them so that
    $w_e \in \supp(a)$, and we write $a_e := a$ and $b_e := b$.
    
    We distinguish three families of nodes:
    \begin{itemize}[nosep]
        \item $T := \{ t_e \mid e \in E \}$. These are $\#E$ different nodes because their values are different.
        \item $A := \{ a_e \mid e \in E \}$. These are $\#E$ different nodes because $w_e \in \supp(a_e)$, while
        $\supp(a_f) \subseteq f \cup \{ w_f \}$ does not contain $w_e$ for any $f \neq e$.
        \item $B := \{ b_e \mid e \in E \}$.
    \end{itemize}
    
    Build the cover $V'$ by looping over each element $b_e \in B$ and choosing one vertex from its support.
    It directly follows that $\#V' \leq \#B$ by construction.
    Since the support of every $b \in B$ contains at least one endpoint of each edge it serves and each vertex appears in all served edges (cf.~\cref{tab:productions}), $V'$ is a vertex cover.
    It remains to show that $\#V' \leq \kappa$.
    
    We first show that $A \cap B = \emptyset$.
    Suppose for contradiction that $b_e = a_f$. 
    If $f = e$, then $b_e = a_e$, contradicting $a_e\neq b_e$ from \cref{lem:production}.
    If $f \neq e$, then $w_f \in \supp(b_e) \subseteq \{ u, v, w_e \}$, which is impossible.
    
    The nodes of $T$ are in stage~$2$ and the nodes of $A \cup B$ are in stage~$1$, so the families are
    disjoint. Since $\#T = \#A = \#E$, we get
    \begin{equation} \label{eq:count}
        \#T + \#A + \#B \le K = 2\#E + \kappa \quad \implies \quad \#V' \leq \#B \le \kappa,
    \end{equation}
    so $V'$ is of the requested size.
\end{proof}

\subsection{Restricted fragments}

A close inspection of the construction above shows that PCMM is already \NP-hard in the restricted case:
\begin{enumerate}[label=(\alph*),nosep]
  \item all targets are binary with three non-zero coordinates;
  \item only $\mathsf{add}$ instructions are permitted;
  \item the SLP must work over any unsigned $W \ge 1$ or signed $W \ge 2$;
  \item the SLP depth is bounded by 2.
\end{enumerate}
\begin{remark}[The shift is needed for PCMM] \label{rem:pcmm_needs_shifts}
    In contrast to CMM, the completeness direction needs \enquote{copy} instructions, that transfer an input value to stage 1.
    Hence, this reduction \emph{does not} establish \NP-hardness of (shift-free) pipelined addition sequences over $\{0,1\}$ vectors.
\end{remark}

\section{PMCM is \texorpdfstring{\NP}{NP}-complete} \label{sec:pmcm}

Membership in \NP \ is established by \cref{thm:all_in_np}, so it remains to show that PMCM (\cref{dp:pmcm}) is \NP-hard.
We do so via a polynomial-time reduction from Vertex Cover (\cref{dp:vc}).
In contrast to \cref{sec:pcmm}, the matrix now has a single column, so the reduction has to work entirely inside the binary representation of the targets.

Whereas the instances created by the previous reductions had three non-zero entries in the target vectors, we now create instances where each target has three non-zero digits in its binary- and/or CSD-representation: $\tau_e := 1 + 2^{p_u} + 2^{p_v}$, where $p_u, p_v \in \Nat$ are some suitable exponents assigned to each vertex of the VC instance.

Assuming that vertex $v$ is inside the vertex cover, the idea is to first allocate one instruction per covering vertex $v'$: $(1 \ll p_{v'}) + 1$, and then use these values to produce the targets. 
Assuming that $v$ is inside the cover for edge $e$, $\tau_e = (1 \ll p_u) + (2^{p_v} + 1)$.
This creation adds a stage-1 value to the input, which violates Condition \eqref{eq:wf_pipe_operands} of a pipeline.
We repair this by one additional instruction that delays the input to stage 1, increasing the length budget by one.
The difficulty then lies in the soundness direction: the additional instruction may just as well be used for something else, for example to represent one more vertex.
We show that it cannot be used to break the budget.

\subsection{The reduction} \label{sec:pmcm_reduction}
Let $(G, \kappa)$ be a VC instance with $G = (V, E)$.
One difficulty lies in prohibiting coincidences between the \emph{vertex exponents} $p_w, w \in V$.
For that, we adopt the concept of Sidon sets \cite{sidon_satz_1932, erdos_problem_1941}:
\begin{definition}[Sidon Set]
A set $S \subset \mathbb{N}$ is called a \emph{Sidon set} if all pairwise sums $s_i + s_j$ for $s_i, s_j \in S$ are distinct.
\end{definition}

We extend this definition for our purpose as follows:
\begin{definition}[Extended Sidon set]
    \label{def:extended_sidon}
    We call a finite set $S \subset \Nat$ an \emph{Extended Sidon set} if for all $a, b, c, d \in S$ (not necessarily distinct) all of the following hold:
    \begin{itemize}[nosep]
        \item[(S1)] $a + b = c + d \implies \{a, b\} = \{c, d\}$ \hfill (distinct pairwise sums);
        \item[(S2)] $a \neq b + c + 1$ \hfill (no difference $a - b$ equals $c + 1$);
        \item[(S3)] $a + 1 \neq b + c$ \hfill (no difference $a - b$ equals $c - 1$);
        \item[(S4)] $a \neq b + 2$ \hfill (no two elements differ by exactly $2$).
    \end{itemize}
\end{definition}

\begin{lemma}[Polynomial-size Extended Sidon sets for 3-CSD targets] \label{lem:poly_size_ext_sidon}
    For all $n \ge 1$, there is an Extended Sidon set of $n$ odd numbers in the sense of \cref{def:extended_sidon} contained in $\llbracket 3, C n^4 \rrbracket$ for an absolute constant $C$, and it can be computed in time polynomial in $n$.
\end{lemma}

\begin{proof}
    Start with $S := \{3\}$, which satisfies all conditions, and repeatedly add the smallest odd number $p > \max S$ such that $S \cup \{p\}$ is still such a set.
    Since all elements of $S$ are less than $p$ and at least $3$, a violation that involves $p$ must have one of the forms
    \begin{equation*}
        p + a = b + c, \qquad p = a + b + 1, \qquad p + 1 = a + b, \qquad p = a + 2
    \end{equation*}
    with $a, b, c \in S$. 
    The remaining forms cannot occur: the occurrences of $p$ cancel out (e.g., $p + a = p + b$ in (S1)), or they leave a value $\le \max S$ for $p$ (e.g., $2p = a + b$ in (S1), or $a = p + b + 1$ in (S2)), or they require $1 \in S$ ($p + 1 = p + a$ in (S3)).
    If $\#S = k$, at most $k^3 + 2k^2 + k \le 4k^3$ integers are thus excluded, so the next element is at most $\max S + 2 (4k^3 + 1)$.
    Therefore, the $n$-th element of $S$ is at most $3 + \sum_{k=1}^{n-1} 2 (4k^3 + 1) = \bigO(n^4)$.
\end{proof}

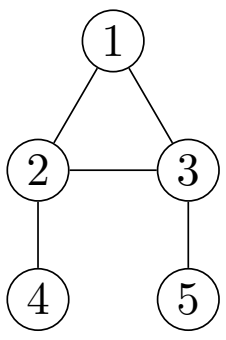
\begin{figure}[tbp]
    \centering
    \scalebox{0.8}{
    \begin{tikzpicture}
        \node[font=\large] at (3.75,12) {$\kappa=2$};

        \node[circle, draw, inner sep=2pt] (a) at (0,0) {$2$};
        \node[circle, draw, inner sep=2pt] (b) at (7.5,0) {$3$};
        \node[circle, draw, inner sep=2pt] (c) at (3.75,6.45) {$1$};
        \node[circle, draw, inner sep=2pt] (d) at (0,-6.45) {$4$};
        \node[circle, draw, inner sep=2pt] (e) at (7.5,-6.45) {$5$};
        \draw (a) -- (c) -- (b) -- (a) -- (d);
        \draw (e) -- (b);

        \node[font=\huge] at (15,0) {$\Rightarrow$};

        \node[font=\large, align=left, anchor=west] at (20,0) {
            $\mathcal{C} = \{ 1 + 2^{p_1} + 2^{p_2},\ 1 + 2^{p_1} + 2^{p_3},\ 1 + 2^{p_2} + 2^{p_3},$ \\
            $\phantom{\mathcal{C} = \{} 1 + 2^{p_2} + 2^{p_4},\ 1 + 2^{p_3} + 2^{p_5} \}$ \\[1ex]
            $K = 2 + 1 + 5 = 8 \qquad X = 2$
        };
    \end{tikzpicture}
}
    \caption{Example of conversion from VC to PMCM.}
    \label{fig:pmcm_reduction}
\end{figure}

Let us assume that $V = \llbracket 1, \#V \rrbracket$.
Let $S = \{p_1 < p_2 < \dots < p_{\#V}\}$ be the Extended Sidon set of odd numbers given by \cref{lem:poly_size_ext_sidon} for $n := \#V$.
We now assign the exponent $p_v$ to vertex $v \in V$.
For every edge $e = \{u, v\} \in E$ with $p := \min(p_u, p_v)$ and $q := \max(p_u, p_v)$, we write $d := q - p$.
Since $p$ and $q$ are distinct odd numbers of at least $3$ and because of (S4), we have
\begin{equation}
    p \ge 3, \qquad p \text{ and } q \text{ are odd}, \qquad d \text{ is even}, \qquad d \ge 4.
\end{equation}
Given a VC instance $(V, E, \kappa)$, we build a PMCM instance $(K, X, \mathcal{C})$ via:
\begin{equation*}
    \mathcal{C} := \{ \tau_e := 1 + 2^{p_u} + 2^{p_v} \mid \{u, v\} \in E \}, \qquad K := \kappa + 1 + \#E, \qquad X := 2.
\end{equation*}
An example is given in \cref{fig:pmcm_reduction}.

\begin{lemma}\label{lem:pmcm_reduction_poly-time}
    $(K, X, \mathcal{C})$ can be computed in time polynomial in the size of $(V, E, \kappa)$.
\end{lemma}

\begin{proof}
    Because $p_v = \bigO(\#V^4)$ by \cref{lem:poly_size_ext_sidon}, each target $\tau_e < 2^{p_{\#V} + 1}$ has $\bigO(\#V^4)$ bits, so $\mathcal{C}$, $K = \kappa + 1 + \#E$ and $X = 2$ are all written down in time polynomial in the size of the VC instance.
\end{proof}

Using regular expressions, let $0^*$ denote the set of binary numbers only composed of zeros and $0^+ := 0 0^*$ the same set without the empty word. 
\begin{lemma}\label{lem:pmcm_targets_csd}
    $\mathcal{C} \subset 1000^+10^+1$, every $\tau_e \in \mathcal{C}$ has exactly three non-zero digits in binary and in CSD form, and $\#\mathcal{C} = \#E$.
\end{lemma}

\begin{proof}
    Since all $p_w, w \in V$ are odd and $\geq 3$, the LSB and the next non-zero digit are separated by at least one zero.
    For any $\tau_e = 1 + 2^{p_u} + 2^{p_v}, e = (u,v) \in E$, the two exponents $p_u, p_v$ are both odd with $|p_u-p_v| \geq 4$ due to (S4), so the MSB and the middle one are separated by at least three zeros. 
    Hence, $\mathcal{C} \subset 1000^+10^+1$.
    A binary representation without adjacent 1-bits is the CSD representation.
    If $\tau_e = \tau_{e'}$, then $e = e'$ by the uniqueness of the binary representation and the injectivity of $v \mapsto p_v$.
    Therefore, edges are distinct, which gives $\#\mathcal C = \#E$.
\end{proof}

\subsection{Completeness}
\label{sec:pmcm_completeness}
\begin{figure}[tbp]
    \centering
    \scalebox{0.72}{
    \begin{tikzpicture}
        \addnode{-30,4}{hubb}{0}{$p_2$}{1}{1}{$1 + 2^{p_2}$}{1}
        \addnode{-6,4}{copy}{0}{$1$}{-1}{1}{$1$}{1}
        \addnode{13,4}{hubc}{0}{$p_3$}{1}{1}{$1 + 2^{p_3}$}{1}
        \addnode{-46,-10}{t12}{0}{$p_1$}{1}{1}{$1 + 2^{p_1} + 2^{p_2}$}{0}
        \addnode{-28,-10}{t23}{0}{$p_3$}{1}{1}{$1 + 2^{p_2} + 2^{p_3}$}{0}
        \addnode{-10,-10}{t24}{0}{$p_4$}{1}{1}{$1 + 2^{p_2} + 2^{p_4}$}{0}
        \addnode{8,-10}{t13}{0}{$p_1$}{1}{1}{$1 + 2^{p_1} + 2^{p_3}$}{0}
        \addnode{26,-10}{t35}{0}{$p_5$}{1}{1}{$1 + 2^{p_3} + 2^{p_5}$}{0}
        \draw (-6,12) node(x)[hwblock, minimum width=6ex, minimum height=3ex] {1};

        \draw[hwbus, ->] (x.north)++(0,2) -- (x.north);
        \draw[hwbus, ->] (t12.south) -- ++(0,-2);
        \draw[hwbus, ->] (t23.south) -- ++(0,-2);
        \draw[hwbus, ->] (t24.south) -- ++(0,-2);
        \draw[hwbus, ->] (t13.south) -- ++(0,-2);
        \draw[hwbus, ->] (t35.south) -- ++(0,-2);
        \draw[hwbus] (x) -- ++(0,-2.5) coordinate (x);
        \draw[hwbus] (copyo) -- ++(0,-2.5) coordinate (copyo);

        \draw[hwbus] (x) -| (hubbi0);
        \draw[hwbus] (x) -| (hubbi1);
        \draw[hwbus] (x) -| (copyi0);
        \draw[hwbus] (x) -| (copyi1);
        \draw[hwbus] (x) -| (hubci0);
        \draw[hwbus] (x) -| (hubci1);

        \draw[hwbus] (hubbo) -| (t12i0);
        \draw[hwbus] (hubbo) -| (t23i0);
        \draw[hwbus] (hubbo) -| (t24i0);
        \draw[hwbus] (hubco) -| (t13i0);
        \draw[hwbus] (hubco) -| (t35i0);
        \draw[hwbus] (copyo) -| (t12i1);
        \draw[hwbus] (copyo) -| (t23i1);
        \draw[hwbus] (copyo) -| (t24i1);
        \draw[hwbus] (copyo) -| (t13i1);
        \draw[hwbus] (copyo) -| (t35i1);

        \begin{scope}[yshift=-7,xshift=-330]
            \node[font=\Huge] at (15,0) {$\Leftrightarrow$};

            \node[circle, inner sep=2pt, color=white, fill=black] (a) at (0,0) {2};
            \node[circle, inner sep=2pt, color=white, fill=black] (b) at (7.5,0) {3};
            \node[draw, circle, inner sep=2pt] (c) at (3.75,6.45) {1};
            \node[draw, circle, inner sep=2pt] (d) at (0,-6.45) {4};
            \node[draw, circle, inner sep=2pt] (e) at (7.5,-6.45) {5};
            \draw (a) -- (c) -- (b) -- (a) -- (d);
            \draw (e) -- (b);

            \node[font=\large] at (3.75,-12) {$V' = \{ 2,3 \}$};
        \end{scope}
    \end{tikzpicture}
}
    \caption{Example of conversion between solutions (cf.\ \cref{fig:pmcm_reduction}). Note that the stage-2 instructions read the delayed input.}
    \label{fig:pmcm_solution}
\end{figure}
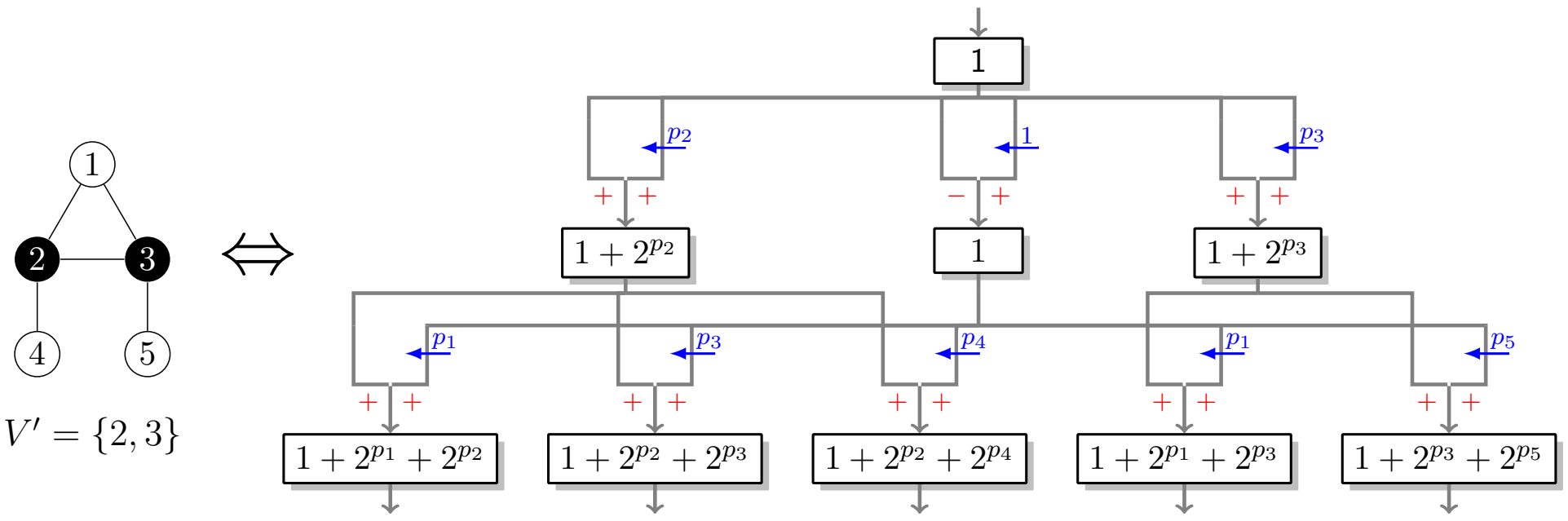

Let $V'$ be a vertex cover with $\#V' \le \kappa$.
For every $e = \{u, v\} \in E$ choose $\varphi(e) \in V' \cap e$ ($\neq \emptyset$ since $V'$ is a cover) and let $\bar\varphi(e) = e \setminus \{\varphi(e)\}$.
Let us consider the following sequence of shift-and-add operations:
\begin{align*}
    & v_1 = 1 & \quad \text{(Basis)} \\
    & v_2 = (v_1 + v_1) \gg 1 = 1 & \quad \text{(Stage 1)} \\
    \forall \ v' \in V', \quad & g_{v'} = 2^{p_{v'}} v_1 + v_1 = 2^{p_{v'}} + 1 & \quad \text{(Stage 1)} \\
    \forall \ e \in E, \quad & t_e = 2^{p_{\bar\varphi(e)}} v_2 + g_{\varphi(e)} = 2^{p_{\bar\varphi(e)}} + 2^{p_{\varphi(e)}} + 1 = \tau_e & \quad \text{(Stage 2)}
\end{align*}
\begin{itemize}
    \item Its length is $1 + \#V' + \#E \le \kappa + 1 + \#E = K$.
    \item Both operands of each stage-2 instruction are in stage 1, which is Condition (2). All $t_e$ are in stage 2, which is Condition (3). So $P$ is pipelined and $\stage(P) \le 2 = X$.
    \item $t_e = \tau_e$, so $P$ correctly produces all target constants in the last stage.
\end{itemize}
$P$ therefore witnesses that $(K, X, \mathcal{C})$ is a yes-instance of PMCM.
The construction is illustrated in \cref{fig:pmcm_solution} for the example given in \cref{fig:pmcm_reduction}.

\subsection{Soundness}
We first discuss some preliminaries on the SLP structure and the CSD weight (cf.~\cref{sec:pmcm:prelim}), then present the arithmetic core (cf.~\cref{sec:pmcn_arithmetic}) which identifies how targets can be produced, define the cover readout (cf.~\cref{sec:pmcm_cover_readout}), and finally put all the pieces together (cf.~\cref{sec:pmcm_putting_together}).

\subsubsection{Preliminaries on the SLP and the CSD weight}
\label{sec:pmcm:prelim}
As in the work of Dempster and Macleod \cite{dempster_constant_1994}, it suffices to consider SLPs of only odd values.
We adapt the original proof \cite{dempster_constant_1994} to our SLP model and show that it also works for pipelined SLPs.
Note that we cannot just simply re-use their result because (i) they allow shifts on both inputs whereas we only allow one operand to be shifted; (ii) they also allow to subtract both operands, whereas our SLP model only permits the subtraction of either the left or the right input; (iii) we optionally consider pipelining.

\begin{lemma}[Odd values]\label{lem:pmcm_slp_odd}
    Let $P$ be a well-formed SLP over $\Int$. 
    Then there is a well-formed SLP $P'$ over $\Int$ with $\#P' = \#P$ whose values are all odd, such that every odd value of $P$ is a value of $P'$ at the same index, and $\stage(P') \le \stage(P)$.
    If $P$ is pipelined with respect to a set of odd targets, then so is $P'$.
\end{lemma}

\begin{proof}
    We process $P$ in program order.
    Let $t$ be the index of the currently processed instruction.
    We denote values in $P$ by $v_t$ and values in $P'$ by $v'_t$.
    $P'$ is built from $P$ such that $v'_t = o(v_t)$ where $o(x)$ denotes the \emph{odd part} of $x$.
    We can obtain $o(x)$ by deleting all trailing zeros from $x$'s binary representation: $o(x) = x \cdot 2^{-\nu_2(x)}$, where $\nu_2(x)$ denotes $x$'s 2-adic valuation.
    
    We case split depending on the value of $v_t$.
    \begin{itemize}
        \item \emph{Case 1, $v_t = 0$.} We replace any such instruction by $I'_t = (1, 1, \mathsf{add}, 0, 1)$. Then, $v'_t = (v_1 + v_1) \gg 1 = v_1$.
        All instructions in $P$ that read $v_t$ are handled in Case 2 such that they do not read the 0-value anymore.
        
        \item \emph{Case 2, $v_t \neq 0$ and one operand is 0.}
        Let $v_a$ be the non-zero operand of $v_t$. Then, $v_t = \sigma  2^{\lsh{t}} \cdot v_a$ where $\sigma \in \{-1,1\}$ since the other operand is zero.
        If $\sigma = -1$, we use $I'_t = (a, a, \mathsf{sub}_r, 1, 0)$ such that $v'_t = v_a - (v_a \ll 1) = -v_a$.
        For $\sigma = 1$, we use $I'_t = (a, a, \mathsf{add}, 0, 1)$ similar to Case 1 and obtain $v'_t = v_a$.
        
        \item \emph{Case 3, $v_t \neq 0$, both operands are $\neq 0$.} 
        Note that $I_t$ cannot be kept as it is, even if $v_t$ is odd because its operands may be even, and then $P'$ holds their odd parts at these indices.
        For example, $v_1 = 1 + 1 = 2$ and $v_2 = v_1 + 1 = 3$ give $v'_1 = 1$, so $I'_2$ must compute $2 v'_1 + 1$.

        We write $A = 2^{\nu_2(A)} A'$ and $B = 2^{\nu_2(B)} B'$, so that $(A', B')$ gets computed from $(v'_{x_t}, v'_{y_t})$ in the same way as $(A, B)$ is computed from $(v_{x_t}, v_{y_t})$.
        Substituting this and $v_t = 2^{\nu(v_t)} o(v_t)$, and dividing by $2^m$ for $m := \min(\lsh + \nu_2(A), \nu_2(B))$, gives
        \begin{equation*}
            2^{k} o(v_t) = 2^{p} A' + 2^{q} B'
            \quad \text{with} \quad
            p := \lsh{} + \nu_2(A) - m,\ q := \nu_2(B) - m,\ k := \rsh{} + \nu_2(v_t) - m.
        \end{equation*}
        Here $p, q \ge 0$ and $\min(p, q) = 0$.
        Such an expression can be represented by an instruction only if $k \geq 0$, which we show next.

        Two sub-cases can occur:
        \begin{enumerate}
            \item \emph{Exactly one of $p, q$ is $0$.} Then, the right-hand side is odd, so $k = 0$: for $k > 0$, the left-hand side would be even, and for $k < 0$, $o(v_t) = 2^{-k}(2^{p} A' + 2^{q} B')$ would be even.
            \item \emph{$p = q = 0$.} Then, the right-hand side $A' + B'$ is even and non-zero, so $k = \nu_2(A' + B') \ge 1$.
        \end{enumerate}
        Thus $o(v_t) = (2^{p} A' + 2^{q} B') / 2^{k}$ with $p, q, k \in \Nat$, $\min(p, q) = 0$ and an exact division.
        
        This results in the instruction $I'_t$ on the operand indices $x_t$ and $y_t$ with $\rsh{t} = k$.
        If $q = 0$, it has the operation of $I_t$ and left shift $p$.
        If $q > 0$, then $p = 0$, and the shift moves to the other operand:
        $v'_{x_t} + 2^{q} v'_{y_t}$ is an addition with swapped operands, $v'_{x_t} - 2^{q} v'_{y_t}$ is a subtraction with shift on the right, and $-v'_{y_t} + 2^{q} v'_{x_t}$ is a subtraction with shift on the left.
        If $v_t$, $v_{x_t}$ and $v_{y_t}$ are all odd, then $\nu_2(A) = \nu_2(B) = \nu_2(v_t) = 0$ and $I'_t = I_t$.
    \end{itemize}
    
    In all cases, $v'_t = o(v_t)$, and all divisions in $I'_t$ are exact, so $P'$ is well-formed, $\#P' = \#P$, and all values of $P'$ are odd. 
    As all targets are odd, their values do not change by this rewrite, so $\mathcal C \subseteq \eval(P')$.

    In the first and second case, the new instruction reads two times the same value, so \eqref{eq:wf_pipe_operands} is given.
    In the third case, the operands remain the same, so if \eqref{eq:wf_pipe_operands} is given for $P$, it is also given for $P'$.
    Furthermore, the stage of an instruction remains the same for all non-zero values, so targets are still produced in identical stages. 
    This gives \eqref{eq:wf_pipe_targets}.
\end{proof}

Throughout the rest of this subsection, let $P$ be a well-formed SLP over $\Int$ with odd values only, $\stage(P) \le 2$ and $\mathcal{C} \subseteq \eval(P)$.

The soundness proof often counts the non-zero CSD digits, which needs some facts about the representation.
We call a term $\pm 2^k$ a \emph{signed power}, and a sum of signed powers \emph{separated} if any two of its exponents differ by at least $2$.
This section often uses the CSD weight of a given number $n$ (cf.~\cref{sec:background_csd}), which is the smallest number of signed powers of two that sum up to $n$.
We also write
\begin{equation}
\label{eq:pmcm_z}
    \mathcal{Z} := \{ \alpha 2^a + \beta \mid a \ge 1,\ \alpha, \beta \in \{\pm 1\} \} = \{ \pm(2^a + 1),\ \pm(2^a - 1) \mid a \ge 1 \}.
\end{equation}
All elements of $\mathcal{Z}$ are odd.
The set $\mathcal{Z}$ contains all odd reachable stage-1 shapes, including the input value $1 = 2^1 - 1$.
It also contains $-(2^a + 1)$, which is not a reachable stage-1 shape, but is the negation of one.
We cannot omit it, because a subtraction negates one of its operands in \eqref{eq:pmcm_z} below, so the set has to be closed under negation, which will come in handy later.
Including the forbidden $-(2^a + 1)$ is no problem, because we do not use $\mathcal{Z}$ to construct any SLP; instead, we use it to argue about a potential SLP.

\begin{lemma}[Weight rules] For all $n \in \Int$ and $k \in \Nat$:
    \begin{itemize}[nosep]
        \item[(W1)] $\wt(\pm 2^k n) = \wt(n)$;
        \item[(W2)] a separated sum of $m$ signed powers has weight $m$;
        \item[(W3)] a sum of $m$ signed powers has weight at most $m$, hence $\wt(2^k z) \le 2$ for all $z \in \mathcal{Z}$;
        \item[(W4)] if $n = \sum_{i=1}^m 2^{e_i}$ is separated with $e_1 < \dots < e_m$, then the only way of writing $n$ as a sum of $m$ signed powers is $2^{e_1} + \dots + 2^{e_m}$;
        \item[(W5)] if $p \ge 1$ and $q \ge p + 4$, then the only ways of writing $2^p + 2^q$ as a sum of three signed powers are
        \begin{equation*}
            2^p + 2^{q-1} + 2^{q-1}, \qquad 2^p + 2^{q+1} - 2^q, \qquad -2^p + 2^{p+1} + 2^q, \qquad 2^{p-1} + 2^{p-1} + 2^q.
        \end{equation*}
    \end{itemize}
\end{lemma}

\begin{proof}
    (W1) Shifting or the bitwise negation of a CSD representation gives a CSD representation of $\pm 2^k n$.
    
    (W2) A separated sum is a CSD representation, which is unique.
    
    (W3) The CSD representation has the minimal number of non-zero digits (cf.\ \cref{sec:background_csd}). For $z \in \mathcal{Z}$, the claim then follows from (W1).
    
    (W4) This follows from uniqueness of the binary representation of $n$ and from the fact that the binary representation of a separated sum is its CSD representation.

    For (W5), consider a sum of signed powers and its smallest exponent $f$. If $f$ occurs an even number of times, the terms with exponent $f$ sum to a multiple of $2^{f+1}$, so the valuation of the sum is larger than $f$. 
    If $f$ occurs at least twice, then two of these terms can be replaced by at most one signed power.

    The 2-adic valuation of $n := 2^p + 2^q$ is $\nu_2(n) = p$, so $f \le p$. 
    Two cases can occur: $f < p$ or $f = p$.
    
    If $f < p$, then $f$ occurs an even number of times, hence exactly twice. 
    These two terms do not cancel, since $n$ is not a signed power of two. 
    So they sum up to $\pm 2^{f+1}$, and (W4) for $m = 2$ gives $f + 1 = p$ and we have the fourth form. 
    
    If $f = p$, then $f$ occurs an odd number of times. 
    It does not occur three times, as $n \notin \{\pm 2^p, \pm 3 \cdot 2^p\}$. 
    So there is exactly one term $\pm 2^p$. 
    If this term is $2^p$, the two others sum to $2^q$, which gives the first or the second form. If it is $-2^p$, they sum up to the separated $2^{p+1} + 2^q$, which gives the third form by (W4).
\end{proof}

\begin{lemma}[Targets at stage 2]
\label{lem:pmcm_targets_stage_2}
    Let $v_t = \tau_e$ for an index $t$ and an edge $e \in E$. Then $\stage(t) = 2$, and there are $\lsh, \rsh \in \Nat$ with
    \begin{equation}
        2^{\rsh} \tau_e = 2^{\lsh} A + B \quad \text{with} \quad (A, B) \in \{ (v_{x_t}, v_{y_t}),\ (v_{x_t}, -v_{y_t}),\ (-v_{y_t}, v_{x_t}) \}.
    \end{equation}
    The operands $v_{x_t}$ and $v_{y_t}$ are stage-1 values. 
    In particular, $A, B \in \mathcal{Z}$.
\end{lemma}

\begin{proof}
    By \cref{lem:pmcm_targets_csd}, $\tau_e$ has exactly three non-zero digits in CSD form, whereas the input $1$ has one and by (W3), a stage-1 value has at most two.
    So $\tau_e$ cannot be produced in stages $0$ or $1$, and by $\stage(P) \le 2$, we have $\stage(t) = 2$.
    By \eqref{eq:wf_pipe_operands}, both operands come from stage $1$, all of which are in $\mathcal{Z}$.
\end{proof}

\begin{lemma}[Stage-1 budget]\label{lem:pmcm_budget}
    If $\#P \le K' + \#E$ for some $K' \in \Nat$, then $\#\sigma_1(P) \le K'$.
\end{lemma}

\begin{proof}
    By \cref{lem:pmcm_targets_stage_2}, each of the $\#E$ pairwise distinct targets (cf.~\cref{lem:pmcm_targets_csd}) is only produced at stage 2, so $P$ has at least $\#E$ instructions of stage 2.
    We get
    \begin{equation}
        \#\sigma_1(P) + \#E \le \#\sigma_1(P) + \#\{\text{stage-2 instructions}\} \le \#P \le K' + \#E,
    \end{equation}
    so $\#\sigma_1(P) \le K'$.
\end{proof}

\subsubsection{The arithmetic core}
\label{sec:pmcn_arithmetic}
In this subsection, $p, q \in \Nat$ denote arbitrary numbers with $p \ge 3$ odd and $q \ge p + 4$, and we write $\tau := 1 + 2^p + 2^q$ and $d := q - p$.
By (W1), (W2) and \cref{lem:pmcm_targets_csd}, $\wt(2^{\rsh{}} \tau) = 3$ for all $\rsh{} \in \Nat$.
We determine all solutions of \eqref{eq:pmcm_z}, i.e.\ all $\lsh{}, \rsh{} \in \Nat$ and $A, B \in \mathcal{Z}$ with $2^{\rsh{}} \tau = 2^{\lsh{}} A + B$.
Operands are written as signed powers of two and compared with the CSD form of $\tau$. 

\begin{lemma}[All productions of a target]
    \label{lem:pmcm_targets_production}
    The solutions of $2^{\rsh} \tau = 2^{\lsh} A + B$ with $\lsh{}, \rsh{} \in \Nat$ and $A, B \in \mathcal{Z}$ are exactly those of \cref{tab:pmcm_all_target_productions}.
\end{lemma}

\begin{table}[t]
    \centering
    \caption{All productions of $\tau = 1 + 2^p + 2^q$ from $A, B \in \mathcal{Z}$, with $d = q - p$. The last column names the values $A$ and $B$ according to \cref{def:pmcm_names}, where the endpoints of the edge are $u$ and $v$ with $p_u = p$ and $p_v = q$.}
    \label{tab:pmcm_all_target_productions}
    \footnotesize
    \begin{tabular}{@{}lccccl@{}}
        \toprule
        Row & $\rsh{}$ & $\lsh{}$ & $A$ & $B$ & Values \\
        \midrule
        (P1) & $0$ & $p$ & $2^d + 1$ & $1$ & $A \in \mathcal{D}(e)$ \\
        (P2) & $0$ & $q$ & $1$ & $2^p + 1$ & $B \in \mathcal{V}(u)$ \\
        (P3) & $0$ & $p$ & $1$ & $2^q + 1$ & $B \in \mathcal{V}(v)$ \\
        (P4) & $0$ & $p - 1$ & $2^{d+1} + 1$ & $2^{p-1} + 1$ & $A \in \mathcal{D}'(e)$, $B \in \mathcal{V}(u)$ \\
        (P5) & $0$ & $p$ & $2^d - 1$ & $2^{p+1} + 1$ & $A \in \mathcal{D}'(e)$, $B \in \mathcal{V}(u)$ \\
        (P6) & $0$ & $p$ & $2^{d-1} + 1$ & $2^{q-1} + 1$ & $A \in \mathcal{D}'(e)$, $B \in \mathcal{V}(v)$ \\
        (P7) & $0$ & $p$ & $1 - 2^d$ & $2^{q+1} + 1$ & $A \in \mathcal{D}'(e)$, $B \in \mathcal{V}(v)$ \\
        (P8) & $0$ & $1$ & $2^{q-1} + 1$ & $2^p - 1$ & $A \in \mathcal{V}(v)$, $B \in \mathcal{V}(u)$ \\
        (P9) & $0$ & $1$ & $2^{p-1} + 1$ & $2^q - 1$ & $A \in \mathcal{V}(u)$, $B \in \mathcal{V}(v)$ \\
        (P10) & $0$ & $p + 1$ & $2^{d-1} + 1$ & $1 - 2^p$ & $A \in \mathcal{D}'(e)$, $B \in \mathcal{V}(u)$ \\
        (P11) & $0$ & $p$ & $2^{d+1} + 1$ & $1 - 2^q$ & $A \in \mathcal{D}'(e)$, $B \in \mathcal{V}(v)$ \\
        (P12) & $1$ & $0$ & \multicolumn{2}{c}{$\{A, B\} = \{2^{p+1} + 1,\ 2^{q+1} + 1\}$} & one in $\mathcal{V}(u)$, one in $\mathcal{V}(v)$ \\
        \bottomrule
    \end{tabular}
\end{table}

\begin{proof}
    All rows are verified by direct computation, for example $2 (2^{q-1} + 1) + 2^p - 1 = \tau$ for (P8).
    It remains to show that there are no other solutions.
    We write $A = \alpha 2^a + \beta$ and $B = \gamma 2^b + \delta$ with $a, b \ge 1$ and $\alpha, \beta, \gamma, \delta \in \{\pm 1\}$.
    Since $A$ and $B$ are odd, $2^{\lsh} A + B$ is odd if and only if $\lsh \ge 1$, so either $\rsh = 0$ and $\lsh \ge 1$, or $\rsh \ge 1$ and $\lsh = 0$.

    We distinguish two cases:
    \begin{enumerate}
        \item \emph{Case $\rsh = 0$.}
        Then $\lsh \ge 1$, and
        \begin{equation*}
            1 + 2^p + 2^q - \delta = \alpha 2^{a + \lsh} + \beta 2^{\lsh} + \gamma 2^b,
        \end{equation*}
        where $a + \lsh > \lsh \ge 1$ and $b \ge 1$.
        We distinguish two more cases: $\delta = -1$ vs. $\delta = 1$.
        
        If $\delta = -1$, the left-hand side is the separated sum $2 + 2^p + 2^q$ because of $p \ge 3$, so $\alpha = \beta = \gamma = 1$ and $\{a + \lsh, \lsh, b\} = \{1, p, q\}$ by (W4).
        For $\lsh = 1$, we get (P8) and (P9); otherwise $b = 1$, $\lsh = p$ and $a + \lsh = q$, which is (P1) with $B = 2^1 - 1 = 1$.
    
        If $\delta = 1$, the left-hand side is $2^p + 2^q$, so the three terms are of one of the forms of (W5).
        Of the two terms $\alpha 2^{a + \lsh}$ and $\beta 2^{\lsh}$, the first one has the larger exponent, so the form and the choice of the term $\gamma 2^b$ determine the parameters:
        \begin{itemize}[nosep]
            \item $2^p + 2^{q-1} + 2^{q-1}$: as the exponents of $A$ differ, $\gamma 2^b = 2^{q-1}$, which is (P6);
            \item $2^p + 2^{q+1} - 2^q$: $\gamma 2^b$ is $2^p$ for (P2), $2^{q+1}$ for (P7) or $-2^q$ for (P11);
            \item $-2^p + 2^{p+1} + 2^q$: $\gamma 2^b$ is $-2^p$ for (P10), $2^{p+1}$ for (P5) or $2^q$ for (P3);
            \item $2^{p-1} + 2^{p-1} + 2^q$: as the exponents of $A$ differ, $\gamma 2^b = 2^{p-1}$, which is (P4).
        \end{itemize}

        \item \emph{Case $\rsh > 0$.}
        Then $\lsh = 0$ and $2^{\rsh} \tau = \alpha 2^a + \gamma 2^b + \beta + \delta$.
        If $\beta + \delta = 0$, the right-hand side has weight at most $2$ by (W3), which contradicts $\wt(2^{\rsh} \tau) = 3$.
        Hence $\beta = \delta$, and dividing by $2$ gives
        \begin{equation*}
            2^{\rsh - 1} + 2^{\rsh - 1 + p} + 2^{\rsh - 1 + q} = \alpha 2^{a-1} + \gamma 2^{b-1} + \beta.
        \end{equation*}
        The left-hand side is a separated sum, so by (W4) we have $\alpha = \gamma = \beta = 1$ and the exponents on both are equal.
        The exponent $0$ of $\beta$ gives $\rsh = 1$, and then $\{a - 1, b - 1\} = \{p, q\}$, which is (P12).
    \end{enumerate}
\end{proof}

We now name the operands of \cref{tab:pmcm_all_target_productions}. 

\begin{definition}[Values of vertices and edges]\label{def:pmcm_names}
    For a vertex $w \in V$ and an edge $e = \{u, v\} \in E$ with $p := p_u < q := p_v$ and $d := q - p$, we define
    \begin{align*}
        \mathcal{V}(w) &:= \{ \pm(2^{p_w - 1} + 1),\ \pm(2^{p_w} + 1),\ \pm(2^{p_w + 1} + 1),\ \pm(2^{p_w} - 1) \} \\
        \mathcal{D}(e) &:= \{ \pm(2^d + 1) \} \\
        \mathcal{D}'(e) &:= \{ \pm(2^{d-1} + 1),\ \pm(2^{d+1} + 1),\ \pm(2^d - 1) \}
    \end{align*}
    and write 
    $$\mathcal{A}(e) := \mathcal{V}(u) \cup \mathcal{V}(v) \cup \mathcal{D}(e)$$ 
    for the \emph{anchored values of $e$}. 
    Clearly, $\mathcal{V}(w), \mathcal{D}(e), \mathcal{D}'(e)$ are all closed under negation.
\end{definition}

Using \cref{tab:pmcm_all_target_productions}, we now analyse how targets may be produced.

\begin{lemma}[Anchored operand]\label{lem:pmcm_achored_operand}
    Let $z_t$ be an instruction that produces some $\tau_e$. 
    At least one of $z_{x_t}, z_{y_t}$ is in $\mathcal{A}(e) \cap \sigma_1(P)$.
\end{lemma}

\begin{proof}
    In every row of \cref{tab:pmcm_all_target_productions}, $A \in \mathcal{A}(e)$ or $B \in \mathcal{A}(e)$, so $z_{x_t} \in \mathcal{A}(e)$ or $z_{y_t} \in \mathcal{A}(e)$, because $\mathcal{A}(e)$ is closed under negation.
    The elements of $\mathcal{A}(e)$ are different from $1$, as their absolute value is at least $5$.
\end{proof}

\begin{lemma}[Classification]\label{lem:pmcm_classification}
    Let $z_t$ be an instruction that produces some $\tau_e$.
    If $z_{x_t}, z_{y_t} \notin \{\pm 1\}$, then one of the following holds for $e = \{u, v\}$:
    \begin{enumerate}
        \item\label{lem:pmcm_classification_a} one of $z_{x_t}, z_{y_t}$ is in $\mathcal{V}(u)$ and the other one is in $\mathcal{V}(v)$;
        \item\label{lem:pmcm_classification_b} one of $z_{x_t}, z_{y_t}$ is in $\mathcal{V}(u) \cup \mathcal{V}(v)$ and the other one is in $\mathcal{D}'(e)$.
    \end{enumerate}
\end{lemma}

\begin{proof}
    We have $A, B \notin \{\pm 1\}$, which rules out the rows (P1), (P2) and (P3) of \cref{tab:pmcm_all_target_productions}.
    The rows (P8), (P9) and (P12) give (a), the remaining ones give (b).
\end{proof}

\subsubsection{Reading out the cover}
\label{sec:pmcm_cover_readout}
\begin{lemma}[Separation of values]\label{lem:pmcm_separation}
    Let $w, w' \in V$ and $e, e' \in E$. Then:
    \begin{itemize}[nosep]
        \item[(i)] if $\mathcal{V}(w) \cap \mathcal{V}(w') \neq \emptyset$, then $w = w'$;
        \item[(ii)] $\mathcal{V}(w) \cap \mathcal{D}(e) = \emptyset$;
        \item[(iii)] if $\mathcal{D}(e) \cap \mathcal{D}(e') \neq \emptyset$, then $e = e'$;
        \item[(iv)] $\mathcal{V}(w) \cap \mathcal{D}'(e) = \emptyset$.
    \end{itemize}
\end{lemma}

\begin{proof}
    All sets are closed under negation, so it suffices to compare absolute values.
    For $a,b \ge 2$, we have $2^a + 1 \neq 2^b - 1$, because the former is $1$ and the latter is $3$ modulo $4$.
    This excludes every comparison of a value $2^a + 1$ to a value $2^b - 1$ below, so we only need to compare values of the same kind, since all $p_w \geq 3$ for $w \in V$.

    Consider some edge $e = \{u,v\}$ with $p_u = p < q = p_v$ and $d = q - p$.
    Note that that $d$ is even and each $p_w$ is odd.
    \begin{itemize}
        \item[(i)] Comparing the exponents for expressions of the from $2^a+1$ gives $|p_w - p_{w'}| \le 2$. 
        As both are odd, (S4) gives $p_w = p_{w'}$. 
        From $2^{p_w} - 1 = 2^{p_{w'}} - 1$, we get the same. 
        In both cases, $w = w'$.
        \item[(ii)] We have to exclude $|d - p_w| \le 1$. 
        As $d$ is even, we have $d \neq p_w$. 
        If $d = p_w + 1$, then $q = p + p_w + 1$, contradicting (S2). 
        If $d = p_w - 1$, then $q + 1 = p + p_w$, contradicting (S3).
        \item[(iii)] We have $d = d'$, so $q - p = q' - p'$. 
        Then $q + p' = q' + p$, so $\{q, p'\} = \{q', p\}$ by (S1), so $e = e'$ by $q > p$ and $q' > p'$.
        \item[(iv)] We have to exclude $|d \pm 1 - p_w| \le 1$ and $d = p_w$. 
        The latter is impossible because one is even and one is odd. 
        For the former, $d \pm 1$ is odd, so $d \pm 1 = p_w$. 
        If $d + 1 = p_w$, then $q + 1 = p + p_w$, contradicting (S3). 
        If $d - 1 = p_w$, then $q = p + p_w + 1$, contradicting (S2). \qedhere
    \end{itemize}
\end{proof}

\begin{definition}[Read-out]\label{def:pmcm_read-out}
    We define the \emph{read-out function} $\rho : \Int \to V$ as follows. For $x \in \Int$,
    \begin{equation}
    \label{eq:pmcm_readout}
        \rho (x) := 
        \begin{cases}
            w, & \text{if $x \in \mathcal{V}(w)$ for some $w \in V$} \\
            u, & \text{else if $x \in \mathcal{D}(e)$ for some $e = \{u,v\} \in E$} \\
            \text{any $v \in V$,} & \text{else.}
        \end{cases}
    \end{equation}
\end{definition}
We observe some facts about the read-out:
\begin{itemize}
    \item If $x \in \mathcal{A}(e)$, then $\rho(x) \in e$: for $x \in \mathcal{V}(w)$, we have $x \notin \mathcal{D}(e)$ by \cref{lem:pmcm_separation}(ii), so $x \in \mathcal{V}(u) \cup \mathcal{V}(v)$ for $e = \{u, v\}$, and hence $w \in e$ by \cref{lem:pmcm_separation}(i). 
    \item Otherwise, $x \in \mathcal{D}(e)$, and $\rho(x)$ is an endpoint of $e$ by definition.
\end{itemize}

\subsubsection{Putting everything together}
\label{sec:pmcm_putting_together}
The idea to prove soundness is to first define the cover by $V'$ via the stage-1 values, and then drop one vertex from $V'$ to reach the budget $\#V' \leq \kappa$.
If $E = \emptyset$ then $\emptyset$ is a vertex cover, so let $E \neq \emptyset$ in the following.
    
\begin{lemma} \label{lem:pmcm_soundness}
    If $(K, X, \mathcal{C})$ has a solution for PMCM, then $(V, E, \kappa)$ has a solution for VC.
\end{lemma}

\begin{proof}
    Let $P$ be a solution.
    By \cref{lem:pmcm_slp_odd}, we can assume that all values of $P$ are odd.

    We show that one stage-1 value $s_0 \in \sigma_1(P)$ is not needed for the cover. 
    We choose it as follows:
    \begin{itemize}[nosep]
        \item \emph{Case 1}: if $\sigma_1(P)$ contains a value $s_0 \in \{\pm 1\}$, then $s_0$ is such a value;
        \item \emph{Case 2}: otherwise, if $\sigma_1(P)$ contains a value $s_0$ that is in no $\mathcal{V}(w)$, $w \in V$, then $s_0$ is such a value;
        \item \emph{Case 3}: otherwise, $s_0$ is any value of $\sigma_1(P)$.
    \end{itemize}
    In all cases, let
    \begin{equation*}
        V' := \{ \rho(s) \mid s \in \sigma_1(P) \setminus \{s_0\} \} .
    \end{equation*}
    We therefore loop over all stage-1 values of $P$ (except for $s_0$), and for each one of those, we choose one vertex as specified by $\rho$.
    By \cref{lem:pmcm_budget}, we have $\#\sigma_1(P) \leq \kappa + 1$, so skipping $s_0$ directly gives $\#V' \leq \kappa$. 
    It remains to show that $V'$ contains an endpoint of each edge.

    Let $e \in \{u,v\} \in E$ be any edge and let $z_1, z_2$ be the two operands of the instruction producing $\tau_e$. 
    We now distinguish the three cases above.
    
    \emph{Case 1:} Here, we choose any instruction $z_t \in \{z_1, z_2\}$. \cref{lem:pmcm_achored_operand} gives $z_t \in \mathcal A(e)$. 
        Since all elements of $\mathcal A(e)$ have an absolute value $\geq 5$, we get $z_t \neq s_0$, so $\rho(z_t) \in V' \cap e$.

    For the remaining two cases, $\sigma_1(P)$ does not contain $\pm 1$, so \cref{lem:pmcm_classification} applies.
    Then, there are two possibilities:
    \begin{itemize}
        \item \Cref{lem:pmcm_classification}--\ref{lem:pmcm_classification_a}. We have $z_1 \in \mathcal{V}(u)$ and $z_2 \in \mathcal{V}(v)$ (or vice versa) as well as $\rho(z_1) = u$ and $\rho(z_2) = v$, hence $z_1 \neq z_2$. 
        Thus, at least one of them differs from $s_0$, and its read-out is in $V' \cap e$.
        \item \Cref{lem:pmcm_classification}--\ref{lem:pmcm_classification_b}. We get $z_1 \in \mathcal{V}(u) \cup \mathcal{V}(v)$ and $z_2 \in \mathcal D' (e)$.
        By \cref{lem:pmcm_separation}(iv), $z_2$ is in no $\mathcal V (w)$, so we are in Case 2, which means that $z_2$ may have been dropped as $s_0$.
        Since $z_1 \neq z_2$, $z_1$ was not dropped and we get $\rho(z_1) \in V' \cap e$.
    \end{itemize}

    In all cases, at least one endpoint of $e$ is in $V'$ so $V'$ covers all edges.
\end{proof}

An immediate consequence of the \NP-hardness of VC \cite{garey_computers_2005}, poly-time computability of the reduction via \cref{lem:pmcm_reduction_poly-time}, the completeness direction outlined in \cref{sec:pmcm_completeness}, and soundness via \cref{lem:pmcm_soundness} is the following:

\begin{theorem} \label{thm:pmcm_NPhard}
    PMCM is \NP-hard, and hence, together with \cref{thm:all_in_np}, \NP-complete.
\end{theorem}

\subsection{Restricted fragments}

A close inspection of the construction above shows that PMCM is already \NP-hard in the restricted case:
\begin{enumerate}[label=(\roman*),nosep]
    \item where the SLP depth is bounded by $2$; and
    \item when every target constant has exactly three non-zero digits in CSD form.
\end{enumerate}
\begin{remark}[The shift is needed for PMCM]
    Similar to PCMM (cf.~\cref{rem:pcmm_needs_shifts}), PMCM also needs shifts for the copy instruction in the completeness direction.
    \NP-hardness of pipelined addition sequences is therefore still open.
\end{remark}

\section{MCM with fixed topology is \texorpdfstring{\NP}{NP}-complete} \label{sec:mcm-ft}

We will prove the \NP-hardness of MCM-FT by reducing Vertex Cover to it.
In contrast to PMCM we do not need to account for the additional instruction that is needed for pipeline balancing in the completeness direction.
The difficulty here lies in the fact that we do not know beforehand, how edges are covered by their vertices, so we must account for every one of the $\mathcal O (\#V^2)$ possibilities.

\subsection{The reduction}

In this section, we will use again the Sidon set $S$ constructed in \cref{def:extended_sidon} and reference $p_i$ as the $i$-th odd number of $S$. 
Note that we will only use (S1) and (S4) in this section.
However, we still use the same rules so some lemmas from \cref{sec:pmcm} also apply here.

We convert VC instances $(V,E,\kappa)$ into MCM-FT instances $(U,A,\mathcal{C})$ as follows:
we define the target set $\mathcal{C}$ and the adder graph described by the set of vertices $U$ and the set of arcs $A$:
\begin{gather*}
    \mathcal{C} := \{ \tau_e := 1 + 2^{p_u} + 2^{p_v} \mid \ (u,v) \in E\} \\
    U := \{1\} \cup \llbracket 2, \kappa+1 \rrbracket \cup (\llbracket 2, \kappa+1 \rrbracket \times E) \\
    A := \{(1,i), (1,i) \mid i \in \llbracket 2, \kappa+1 \rrbracket \} \cup \{(1, (i,e)), (i, (i,e)) \mid i \in \llbracket 2, \kappa+1 \rrbracket, e \in E \}
\end{gather*}
A slight abuse of notation is used here, as both singletons and tuples are allowed to represent vertices. This is done solely for brevity, since the tuples can easily be mapped to singletons that are distinct from all singletons in $U$.

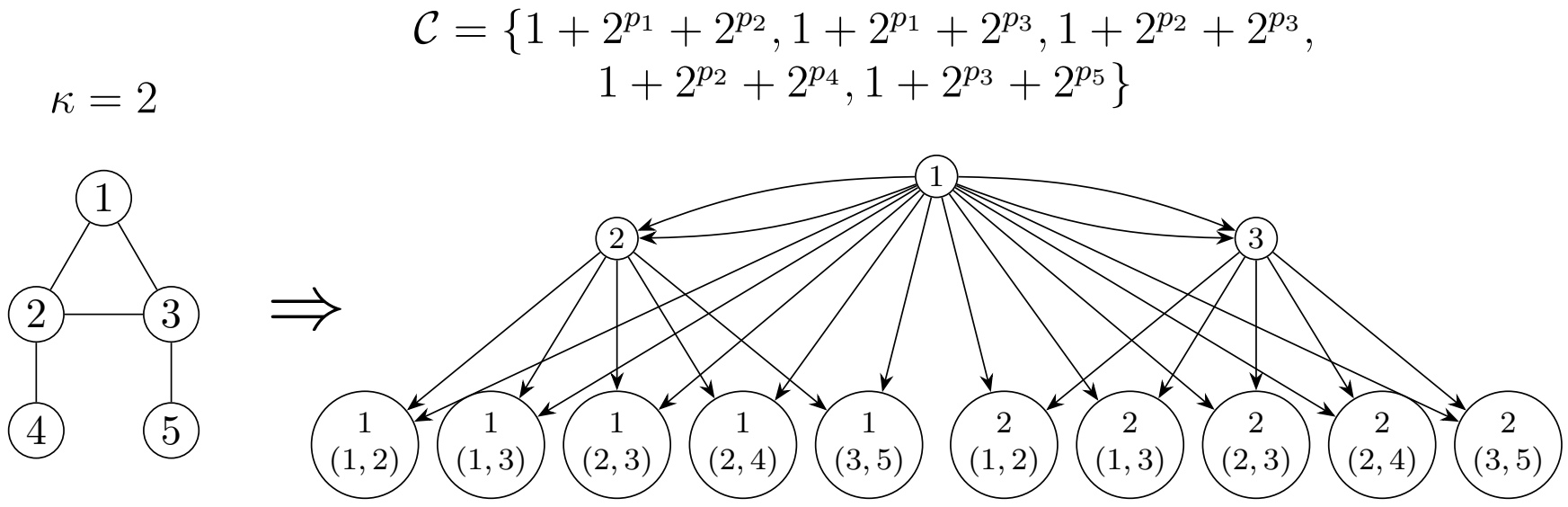
\begin{figure}[tbp]
    \centering
    \scalebox{0.8}{
    \begin{tikzpicture}
        \node[font=\large] at (3.75,12) {$\kappa=2$};
    
        \node[circle, draw, inner sep=2pt] (a) at (0,0) {$2$};
        \node[circle, draw, inner sep=2pt] (b) at (7.5,0) {$3$};
        \node[circle, draw, inner sep=2pt] (c) at (3.75,6.45) {$1$};
        \node[circle, draw, inner sep=2pt] (d) at (0,-6.45) {$4$};
        \node[circle, draw, inner sep=2pt] (e) at (7.5,-6.45) {$5$};
        \draw (a) -- (c) -- (b) -- (a) -- (d);
        \draw (e) -- (b);
    
        \node[font=\huge] (d) at (15,0) {$\Rightarrow$};
    
        \begin{scope}[xshift=7cm, yshift=0.2cm]
            \node[font=\large, align=center] at (3.75,13) {$\mathcal{C} = \{ 1 + 2^{p_1} + 2^{p_2}, 1 + 2^{p_1} + 2^{p_3}, 1 + 2^{p_2} + 2^{p_3},$  \\ $1 + 2^{p_2} + 2^{p_4}, 1 + 2^{p_3} + 2^{p_5} \}$};
    
            \node[node] (c) at (7.75,6.45) {$1$};
            \node[node] (a) at (-10,3) {$2$};
            \node[node] (b) at (25.5,3) {$3$};
            \draw[->] (c) to[bend left=10] (a);
            \draw[->] (c) to[bend right=10] (a);
            \draw[->] (c) to[bend left=10] (b);
            \draw[->] (c) to[bend right=10] (b);
    
            \node[node, align=center] (d) at (-24,-8.45) {$1$\\$(1,2)$};
            \node[node, align=center] (e) at (-17,-8.45) {$1$\\$(1,3)$};
            \node[node, align=center] (f) at (-10,-8.45) {$1$\\$(2,3)$};
            \node[node, align=center] (g) at (-3,-8.45) {$1$\\$(2,4)$};
            \node[node, align=center] (h) at (4,-8.45) {$1$\\$(3,5)$};
            \draw[->] (a) -- (d);
            \draw[->] (a) -- (e);
            \draw[->] (a) -- (f);
            \draw[->] (a) -- (g);
            \draw[->] (a) -- (h);
            \draw[->] (c) -- (d);
            \draw[->] (c) -- (e);
            \draw[->] (c) -- (f);
            \draw[->] (c) -- (g);
            \draw[->] (c) -- (h);
    
            \node[node, align=center] (d) at (11.5,-8.45) {$2$\\$(1,2)$};
            \node[node, align=center] (e) at (18.5,-8.45) {$2$\\$(1,3)$};
            \node[node, align=center] (f) at (25.5,-8.45) {$2$\\$(2,3)$};
            \node[node, align=center] (g) at (32.5,-8.45) {$2$\\$(2,4)$};
            \node[node, align=center] (h) at (39.5,-8.45) {$2$\\$(3,5)$};
            \draw[->] (b) -- (d);
            \draw[->] (b) -- (e);
            \draw[->] (b) -- (f);
            \draw[->] (b) -- (g);
            \draw[->] (b) -- (h);
            \draw[->] (c) -- (d);
            \draw[->] (c) -- (e);
            \draw[->] (c) -- (f);
            \draw[->] (c) -- (g);
            \draw[->] (c) -- (h);
        \end{scope}
    \end{tikzpicture}
}
    \caption{Example of conversion from VC to MCM-FT.}
    \label{fig:mcmft_reduction}
\end{figure}

Remember that MCM-FT omits the SLP budget $K$ as an explicit input parameter. 
Instead, this follows from the number of vertices in the given topology via $\#U-1$.
An example conversion is given in \cref{fig:mcmft_reduction}.

\begin{lemma} \label{lem:mcmft-reduction-poly}
    $(U,A,\mathcal{C})$ can be computed in time polynomial in the size of $(V, E, \kappa)$.
\end{lemma}

\begin{proof}
    Because $p_v = \bigO(\#V^4)$ by \cref{lem:poly_size_ext_sidon}, each target $\tau_e < 2^{p_{\#V}+1}$ has $\bigO(\#V^4)$ bits, so $\mathcal{C}$, $U$ ($\#U = 1 + \kappa(1+\#E)$) and $V$ ($\#A = \kappa + 2 \kappa \#E = \kappa (1 + 2\#E)$) are all written down in time polynomial in the size of the VC instance.
\end{proof}

\subsection{Completeness}

\begin{lemma} \label{lem:mcmft_completeness}
    If $(V, E, \kappa)$ has a solution for VC, then $(U,A,\mathcal{C})$ has a solution for MCM-FT.
\end{lemma}

\begin{proof}
    Let $V' \subseteq V$ be a vertex cover with $\#V' \le \kappa$.
    For every $e = \{u,v\} \in E$ choose $\rho(e) \in V' \cap e$ ($\neq \emptyset$ since $V'$ is a cover) and let $\bar\rho(e) = e \setminus \{\rho(e)\}$.
    
    Let us consider the following sequence of shift-and-add operations:
    \begin{align*}
        & v_1 = 1 & \quad \text{(Basis)} \\
        \forall \ v' \in V', \quad & h_{v'} = 2^{p_{v'}} v_1 + v_1 = 2^{p_{v'}} + 1 & \quad \text{(Stage 1)} \\
        \forall \ e \in E, \quad & t_e = 2^{p_{\bar\rho(e)}} v_1 + h_{\rho(e)} = 2^{p_{\bar\rho(e)}} + 2^{p_{\rho(e)}} + 1 = \tau_e  & \quad \text{(Stage 2)}
    \end{align*}

    We write $\mathcal{T} := \{t_e \mid e \in E\}$. We have the following.
    \begin{itemize}
        \item $t_e = \tau_e$ so $\mathcal{T} = \mathcal{C}$. Then $P$ correctly produces all target constants.
        
        \item The obtained topology is a subgraph of the fixed topology of the input. We can add additional unused vertices with dummy values to fit all requirements.
    \end{itemize}
    $P$ therefore witnesses that $(U, A,\mathcal{C})$ is a yes-instance of MCM-FT.
\end{proof}

\begin{figure}[tbp]
    \centering
    \scalebox{0.85}{
    \begin{tikzpicture}
        \addnode{-30,4}{add0}{0}{$p_2$}{1}{1}{$1 + 2^{p_2}$}{1}
        \addnode{-40,-8}{add1}{0}{$p_1$}{1}{1}{$1 + 2^{p_1} + 2^{p_2}$}{0}
        \addnode{-25,-8}{add2}{0}{$p_3$}{1}{1}{$1 + 2^{p_2} + 2^{p_3}$}{0}
        \addnode{-10,-8}{add3}{0}{$p_4$}{1}{1}{$1 + 2^{p_2} + 2^{p_4}$}{0}
        \addnode{13,4}{add4}{0}{$p_3$}{1}{1}{$1 + 2^{p_3}$}{1}
        \addnode{5,-8}{add5}{0}{$p_1$}{1}{1}{$1 + 2^{p_1} + 2^{p_3}$}{0}
        \addnode{20,-8}{add6}{0}{$p_5$}{1}{1}{$1 + 2^{p_3} + 2^{p_5}$}{0}
        \draw (-10,12) node(x)[hwblock, minimum width=6ex, minimum height=3ex] {1};
    
        \draw[hwbus, ->] (x.north)++(0,2) -- (x.north);
        \draw[hwbus, ->] (add1.south) -- ++(0,-2);
        \draw[hwbus, ->] (add2.south) -- ++(0,-2);
        \draw[hwbus, ->] (add3.south) -- ++(0,-2);
        \draw[hwbus, ->] (add5.south) -- ++(0,-2);
        \draw[hwbus, ->] (add6.south) -- ++(0,-2);
        \draw[hwbus] (x) -- ++(0,-3) coordinate (x);
      
        \draw[hwbus] (x.south) -| (add0i1);
        \draw[hwbus] (x.south) -| (add0i0);
        \draw[hwbus] (add0o) -| (add1i1);
        \draw[hwbus] (x.south) -| (add1i0);
        \draw[hwbus] (add0o) -| (add2i0);
        \draw[hwbus] (x.south) -| (add2i1);
        \draw[hwbus] (add0o) -| (add3i0);
        \draw[hwbus] (x.south) -| (add3i1);
        \draw[hwbus] (x.south) -| (add4i0);
        \draw[hwbus] (x.south) -| (add4i1);
        \draw[hwbus] (add4o) -| (add5i1);
        \draw[hwbus] (x.south) -| (add5i0);
        \draw[hwbus] (add4o) -| (add6i0);
        \draw[hwbus] (x.south) -| (add6i1);
    
        \begin{scope}[yshift=-7,xshift=-300]
            \node[font=\Huge] (d) at (15,0) {$\Leftrightarrow$};
        
            \node[circle, inner sep=2pt, color=white, fill=black] (a) at (0,0) {2};
            \node[circle, inner sep=2pt, color=white, fill=black] (b) at (7.5,0) {3};
            \node[draw, circle, inner sep=2pt] (c) at (3.75,6.45) {1};
            \node[draw, circle, inner sep=2pt] (d) at (0,-6.45) {4};
            \node[draw, circle, inner sep=2pt] (e) at (7.5,-6.45) {5};
            \draw (a) -- (c) -- (b) -- (a) -- (d);
            \draw (e) -- (b);

            \node[font=\large] (d) at (3.75,-12) {$V' = \{ 2,3 \}$};
        \end{scope}
    \end{tikzpicture}
}
    \caption{Example of conversion between solutions (c.f. \cref{fig:mcmft_reduction}). The remaining five stage-2 values can be chosen arbitrarily and are not shown for brevity.}
    \label{fig:mcmft_solution}
\end{figure}
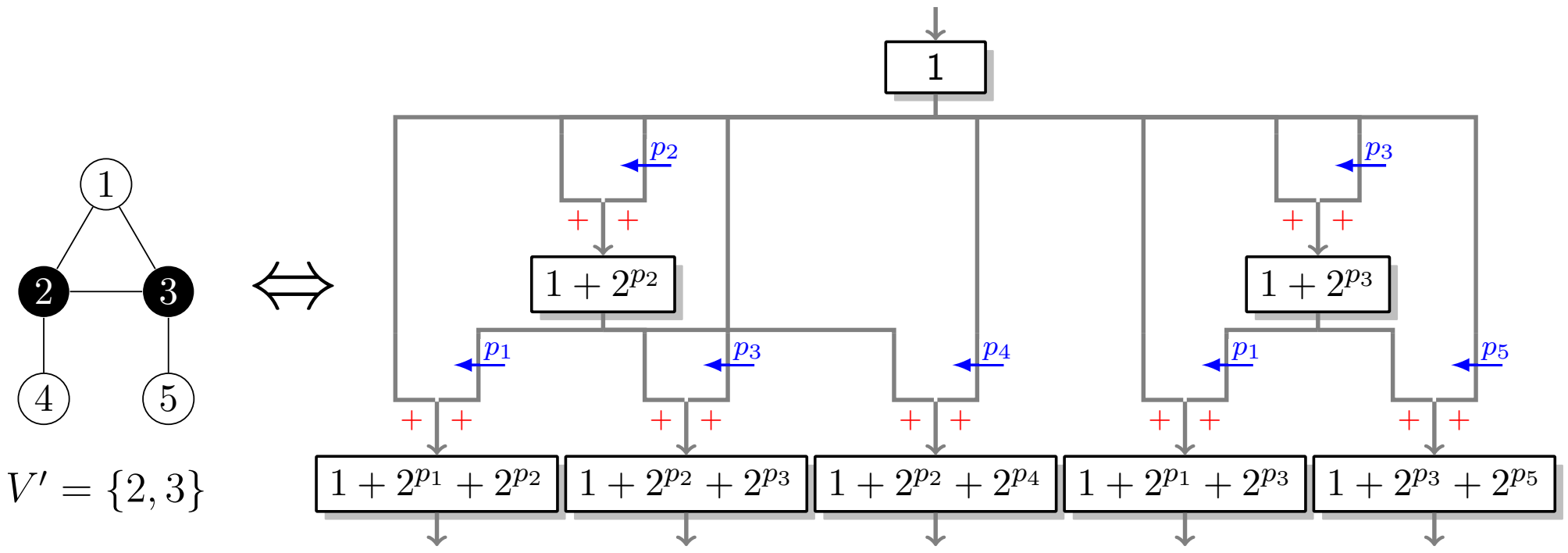

\subsection{Soundness}
Suppose a convenient shift-and-add sequence for MCM-FT exists.
Since the targets in this reduction are the same as for PMCM, we know from \cref{lem:pmcm_targets_stage_2} that they can only be produced in the second stage.
The input value $1$ as well as the only two even values $0$ and $2$ are also reachable stage-1 values.
Combining 0 and 2 with the input value 1 yields a value $z$ with $\wt(z) \le 2$, so they cannot be used to produce any target.
This means that we can rule them out directly.
All remaining stage-1 values are odd, so \cref{tab:pmcm_all_target_productions} also applies here, and we can ignore all rows that have $A, B \notin \{-1,1\}$ due to the given topology.
Following from $p_w \geq 3$ and $|p_u - p_v| \geq 4$, only the cases (P1), (P2) and (P3) remain.

\begin{lemma} \label{lem:mcmft_soundness}
    If $(U,A,\mathcal{C})$ has a solution for MCM-FT, then $(V, E, \kappa)$ has a solution for VC.
\end{lemma}

\begin{proof}
    We read out the cover as follows:
    \begin{align*}
        V' \;&:=\; \{\rho (v_t) \mid v_t \in \sigma_1(P)\} \quad \text{with} \\
        \rho(v_t) \;&:=\; 
        \begin{cases}
            u, & \pm(2^{|p_v - p_u|} + 1) = v_t \text{ for some edge $e = \{u,v\} \in E$} \\
            w, & \pm(2^{p_w} + 1) = v_t \text{ for some vertex $w \in V$} \\
            \text{any $v \in V$}, & \text{else}.
        \end{cases}
    \end{align*}
    Note that the first two cases in $\rho$ are distinct because $p_w$ is odd while $p_u - p_v$ is even.
    Also note that the first case is well-defined because the differences $p_v - p_u$ are unique per edge (cf.~\cref{lem:pmcm_separation}(iii)).
    The cover is of the requested size, since there are only $\kappa$ stage-1 values available by the given topology.
    So it remains to show that $V'$ covers all edges.

    Let $e = \{u,v\} \in E$ be some edge of the VC graph, and call $v_t$ the stage-1 operand used in the production of $\tau_e$.
    Based on \cref{tab:pmcm_all_target_productions}, three cases can occur:
    \begin{itemize}
        \item (P1): $v_t$ has the form $\pm(2^{p_{v} - p_{u}}+1)$ so $\rho(v_t) = u$.
        \item (P2) or (P3): $v_t$ is either $\pm(2^{p_u}+1)$ or $\pm(2^{p_v}+1)$, so $\rho(v_t) = u$ or $\rho(v_t) = v$.
    \end{itemize}
    Hence, $V'$ covers all edges.
\end{proof}

An immediate consequence of the \NP-hardness of VC \cite{garey_computers_2005} and \cref{lem:mcmft-reduction-poly}, \cref{lem:mcmft_completeness} and \cref{lem:mcmft_soundness} is the following:

\begin{theorem}
    MCM-FT is \NP-hard, and hence together with \cref{thm:all_in_np}, \NP-complete.
\end{theorem}

This tells us that the difficulty of the problem does not only lie in choosing the right operands but also in choosing the right fundamentals by selecting appropriate operation types and shifts.

\subsection{Restricted fragments}

A close inspection of the construction above shows that MCM-FT is already \NP-hard in the restricted case:
\begin{enumerate}[label=(\roman*),nosep]
    \item where all entries of all target constants have three non-zero digits in CSD; and/or
    \item when only additions and left-shift are allowed.
\end{enumerate}

\section{\texorpdfstring{\NP}{NP}-completeness of MCM}
\label{sec:mcm}

\begin{proposition}
\label{thm:mcm_NPhard}
$\mathrm{MCM}$ is \NP-hard, and hence, together with \cref{thm:all_in_np}, \NP-complete.
\end{proposition}

A machine-generated proof of this proposition is already included in the Lean repository and compiles successfully.
We are currently working on creating a human-readable version.

\section{Polynomial fragments}
\label{sec:mcm2}
We now show that the restricted fragments of \NP-hardness derived in the previous sections are tight, that is, slightly stronger restrictions make the resulting problem instances deterministically decidable in polynomial time.
We get a situation similar to Boolean Satisfiability (SAT) of formulae in conjunctive normal form (CNF): SAT for CNFs with 2 literals per clause is poly-time decidable~\cite{even_complexity_1975} while SAT for 3 literals per clause is \NP-hard~\cite{cook_complexity_1971, karp_reducibility_1972}.
Here, CMM/PCMM over binary targets with row weight 2 is poly-time decidable and row weight 3 is \NP-hard; MCM/PMCM with 2-CSD targets is poly-time decidable and 3-CSD targets are \NP-hard. 

\subsection{MCM for targets with two non-zero CSD digits}
This section shows that for targets with two non-zero CSD digits, MCM becomes decidable in deterministic polynomial time (remember that targets with only one non-zero are not allowed aside from the outlier $-1$ which can also be generated from $1$ with one instruction: $-1 = 1 - (1 \ll 1)$).

\begin{theorem}
\label{thm:mcm_two_digits_poly}
MCM restricted to target sets in which every element has exactly two non-zero CSD digits is decidable in deterministic polynomial time.
\end{theorem}

\begin{proof}
The general proof idea works as follows.
We first give a poly-time algorithm to decide whether an SLP $P$ exists with exactly $\#P = \#\mathcal C$ instructions (i.e., exactly the lower bound).
This one is \emph{not} limited to targets with CSD weight 2; it even works for arbitrary targets.
Afterwards, the restriction to CSD weight 2 is used to show that a realisation with $\#P = \#\mathcal C + 1$ instructions \emph{always} exists.

\Cref{alg:checkC}, called \texttt{checkC}, tests in deterministic polynomial time whether a set of targets $\mathcal C$, each of which with two non-zero digits in CSD representation, can be generated with exactly $\#\mathcal C$ instructions.

\begin{algorithm}[tbp]
    \caption{\texttt{checkC}: Is there an SLP $P$ that generates $\mathcal C$ with $\#P \leq \#\mathcal C$?}
    \label{alg:checkC}
    \begin{algorithmic}[1]
        \Require{$\mathcal C$} \Comment{Set of odd targets; $\forall c \in \mathcal C, \wt(c) = 2$}
        \State let $\texttt{newTargetGenerated} \gets \texttt{true}$
        \State let $P \gets []$ \Comment{empty SLP}
        \While{$\texttt{newTargetGenerated} \land \#P \neq \#\mathcal C$}
            \State $\texttt{newTargetGenerated} \gets \texttt{false}$
            \For{$c \in \mathcal C$}
                \If{$\texttt{alreadyGenerated}(c, P)$}
                    \State \textbf{continue}
                \EndIf
                \If{$\lnot \texttt{canGenerate}(c, P)$}
                    \State \textbf{continue}
                \EndIf
                \State add appropriate instruction to $P$
                \State $\texttt{newTargetGenerated} \gets \texttt{true}$
            \EndFor
        \EndWhile
        \State \Return \texttt{newTargetGenerated}
    \end{algorithmic}
\end{algorithm}

Correctness of the decision procedure is clearly given:
with $\#P = \#\mathcal C$, each instruction produces a different target; anything that can be built from a set of values can also be built from any larger set, so targets can be added as soon as they can be produced from two previous values.

It remains to show that the algorithm can be executed in polynomial time w.r.t. the input size.
The while-loop iterates at most $\#\mathcal C$ times and
in each iteration, the inner for-loop also iterates at most $\#\mathcal C$ times.
The \verb:alreadyGenerated: function internally only needs to evaluate whether $c \in \textit{eval}(P)$, which is possible in $(\# \mathcal C \cdot w)^{\mathcal{O}(1)}$ time by the definition of \textit{eval}, where $w$ is the largest word size among targets in $\mathcal C$.
This is given because $P$ can only hold members of $\mathcal C$, so internal word sizes and shifts are bounded by $w$.
It remains to show that \verb:canGenerate: also runs in time $(\#C \cdot w)^{\mathcal{O}(1)}$.
We perform \verb:canGenerate: as follows:
\begin{enumerate}
    \item Iterate over all pairs of values in $\eval(P)$ (including duplicates). 
    That amounts to $\mathcal{O} (\#P^2)$ combinations.
    \item For each pair, check all $0 \leq \lsh, \rsh \leq w$ and all three instruction types whether any of them produces $c$. 
    We have $\mathcal O(w^2)$ combinations with evaluation in $w^{\mathcal{O}(1)}$ time.
    This procedure corresponds to \enquote{pretending} that we have a labelled adder graph according to \cref{def:labeled_adder_graph} in which $c$ is built from the current candidate pair, and trying to find the shifts and operations that are needed to construct the labels according to \cref{rem:labeled_adder_graph}.
    If this construction succeeds, then we know that we can generate $c$ from $P$, and if it fails, then we cannot.
    \item Return \texttt{true} if any one of the candidate pairs work, and \texttt{false} if not.
\end{enumerate}
Since we only want to construct the value $c$ directly from all previously generated values in $P$ and each value in $P$ evaluates to an odd number with word size $\leq w$, it suffices to restrict the shifts in Step 2 to $0 \leq \lsh, \rsh \leq w$.

If \texttt{checkC} returns \texttt{false}, then the minimal SLP has length at least $\#\mathcal C+1$.
We claim that such an SLP always exists assuming that $\mathcal C$ only consists of numbers with exactly two non-zero digits in CSD representation.
We build it with \texttt{genCPlusOne} (cf.~\cref{alg:genCPlusOne}) which clearly runs in polynomial time.

\begin{algorithm}[tbp]
    \caption{\texttt{genCPlusOne}: Build an SLP $P$ that generates $\mathcal C$ with $\#P = 1 + \#\mathcal C$}
    \label{alg:genCPlusOne}
    \begin{algorithmic}[1]
        \Require{$\mathcal C$} \Comment{Set of odd targets; $\forall c \in \mathcal C, \wt(c) = 2$}
        \Ensure{$\mathcal C \subseteq \textit{eval}(P)$}
        \State let $P \gets []$ \Comment{empty SLP}
        \State append $(1, 1, \mathsf{sub}_r, 1, 0)$ to $P$ \Comment{$-1 = (1 - (1 \ll 1)) \gg 0$}
        \For{$c \in \mathcal C$}
            \State write $c$ as $a \cdot 2^s + b$ with $a,b \in \{-1, 1\}$ and $s \in \Nat$
            \If{$a < 0 \land b < 0$}
                \State append $(2, 2, \mathsf{add}, s, 0)$ to $P$
            \ElsIf{$a \geq 0 \land b < 0$}
                \State append $(1, 1, \mathsf{sub}_\ell, s, 0)$ to $P$
            \ElsIf{$a < 0 \land b \ge 0$}
                \State append $(1, 1, \mathsf{sub}_r, s, 0)$ to $P$
            \Else \Comment{$a \geq 0 \land b \geq 0$}
                \State append $(1, 1, \mathsf{add}, s, 0)$ to $P$
            \EndIf
        \EndFor
        \State \Return $P$
    \end{algorithmic}
\end{algorithm}

It remains to show that \texttt{genCPlusOne} actually generates $\mathcal C$.
This is equivalent to showing that the appended instruction in the 4-way case split generates the $c$ from the current iteration.
We have four possibilities.

The first one is $a < 0 \land b < 0 \iff c = -2^s - 1$.
Appending the instruction in Line~2 produces the value $-1$ at position 2, so the instruction in Line~6 produces the value $((-1 \ll s) + (-1)) \gg 0 = -2^s - 1$ as requested.

The remaining three cases are: 
\begin{itemize}
    \item $a \geq 0 \land b < 0 \iff c = 2^s - 1$
    \item $a < 0 \land b \geq 0 \iff c = -2^s + 1$
    \item $a \geq 0 \land b \geq 0 \iff c = 2^s + 1$
\end{itemize}
By evaluating the appended instructions w.r.t. the indexed value \enquote{1}, we easily see that they produce the requested values.
The greedy loop is correct because by the analysis above, each one of the $\#\mathcal C$ iterations produces exactly one of the $\#\mathcal C$ requested targets.

These two algorithms allow us to determine the length of one shortest SLP generating $\mathcal C$.
Hence, we can decide in polynomial time the satisfiability of the corresponding MCM problem: $K \leq \#\mathcal C-1$ is \enquote{no}, $K \geq \#\mathcal C+1$ is \enquote{yes}, and $K = \#C$ is \enquote{\texttt{checkC}}.
\end{proof}

\subsection{PMCM for targets with two non-zero CSD digits}
The procedure from the previous section is not compatible with PMCM since \texttt{checkC} and \texttt{genCPlusOne} are not aware of any stage constraints.
Instead of adapting it, we derive a new procedure, since PMCM can be decided even easier than MCM due to the pipelining constraints.

\begin{theorem}
\label{thm:pmcm_two_digits_poly}
PMCM restricted to target sets in which every element has exactly two non-zero CSD digits is decidable in deterministic polynomial time.
\end{theorem}

\begin{proof}
By \cref{lem:pmcm_slp_odd}, we can assume that all values produced by any SLP are odd. 
This lets us define the set of odd reachable stage-1 values:
\begin{equation*}
    \mathcal U := \{2^\ell + 1, 2^\ell - 1, 1 - 2^\ell \mid \ell \in \Nat \} \cap \{z \in \Int \mid \text{$z$ is odd}\}.
\end{equation*}
Note that we cannot use the set $\mathcal Z$ from \eqref{eq:pmcm_z} here, since it also contains the non-reachable values $-2^\ell -1$.
We start by observing some simple facts about PMCM:
\begin{enumerate}
    \item If $K \geq \#\mathcal C$, $X \geq 1$, and $\mathcal C \subset \mathcal U$, then we have a \enquote{yes}-instance.
    \item $K = \#\mathcal C$ with $\mathcal C \nsubseteq \mathcal U$ is a \enquote{no}-instance independent of $X$.
    \item If $K \geq \#\mathcal C + 2$, and $X \geq 2$, then we also have a \enquote{yes}-instance, because we can generate the values $1$ and $-1$ in the first stage and use them to generate all targets in stage 2.
\end{enumerate}
Clearly, the bounds in the first observation are tight:
If $K < \#\mathcal C$, then we do not have enough instructions available to represent $\#\mathcal C$ distinct targets; if $X = 0$, then the only valid solution is the empty SLP.

The second observation directly follows from the fact that we have at least one value that cannot be produced in the first stage, so all targets must lie in the second stage.
This is impossible without any budget left to spare.

The bounds in the third observation are not that straight-forward:
If $\mathcal C \nsubseteq \mathcal U$, then $X = 1$ is impossible, since at least one target is of the form $-2^\ell -1$ which cannot be computed in stage 1.
So $X=2$ is tight.
The only non-obvious check for PMCM is to decide whether $K = \#\mathcal C+1$ suffices whenever $\mathcal C \nsubseteq \mathcal U$, or if if $K = \#\mathcal C + 2$ instructions are necessary.

We therefore assume $\mathcal C \nsubseteq \mathcal U$ and $K = \#\mathcal C + 1$ in the following.
All targets must be generated in the second stage since we have at least one stage-2 value and all targets must come from the same stage.
By $K = \#\mathcal C + 1$, that leaves exactly a single stage-1 value, which we call $z \in \mathcal U$.
Since all targets must use $z$ for both operands due to \eqref{eq:wf_pipe_operands}, $z$ must divide all targets.
Additionally, $z \notin \{0, 1\}$, so $|z| \leq |c|$ for all $c \in \mathcal C$.
The bit width of $z$ is therefore bounded by $w$---the maximum bit width of all targets.
We can enumerate all possible values of $z$ in time $\mathcal O (w)$ by testing different shift values $\ell$, and check for each candidate whether all targets are reachable from it.
This is equivalent to checking whether $\forall c \in \mathcal C, c \in \mathcal A (z,z)$, which is clearly possible in deterministic polynomial time.
\end{proof}

\subsection{CMM and PCMM for binary targets with two non-zero digits}
If all CMM/PCMM targets have the form $c_x + c_y$ where $c_x$ and $c_y$ are some unit vectors over $\Int^N$, then they can directly be produced in one instruction, each.
Hence, CMM and PCMM for non-empty $\mathcal C$ can be trivially decided from $K \geq \#\mathcal C$, as targets are distinct and different from unit vectors.
For PCMM, we must also check whether $X \geq 1$. 
The following theorem is a trivial consequence of this observation.
\begin{theorem}
\label{thm:cmm_row_weight_two_poly}
CMM and PCMM restricted to target sets in which every vector has entries in $\{0,1\}$ and weight 2 are decidable in deterministic polynomial time.
\end{theorem}

\section{Conclusion and future work} \label{sec:conclusion}

We presented machine-checked \NP-completeness proofs for five problems of the constant multiplication family, all within one uniform shift-add straight-line program model: CMM, MCM, PCMM with bounded pipeline depth, PMCM with bounded pipeline depth, and MCM with fixed topology.
Each result holds in a severely restricted fragment, as summarised in \cref{tab:results}.
For CMM and PCMM the restriction is that all matrix entries are single bits, which shows that the hardness of these problems is not a consequence of large coefficient bit widths but follows from the combinatorial structure of the matrix itself.
For MCM, PMCM and MCM-FT the restriction is a constant number of three non-zero CSD digits, which shows that hardness survives the collapse of the matrix to a single column.

Two structural observations emerge from putting the five proofs side by side.
First, in every case the appropriate problem to reduce from is Vertex Cover (i.e., a covering problem) and not a chain or sequence problem such as Collection of Sums or Addition Sequences.
As discussed in \cref{sec:related_work}, the embedding of a sequence problem into CMM is not a reduction, because the extra shift operations and/or subtractions may shorten solutions.
Second, the pipelining conditions are not merely an additional constraint that makes the problem \enquote{more restricted and hence easier}.
They change the structure of the search space so thoroughly that a hardness proof for the unpipelined problem carries no information about the pipelined one, and vice versa (\cref{rem:delay}).
The reduction for PCMM and PMCM exploit this in the opposite direction: the depth bound $X=2$ restricts the shapes that any operands may have, and is therefore what makes these proofs much simpler than their non-pipelined counterparts.

Several questions remain open:

\noindent\textbf{Single Constant Multiplication.}
The most consequential open case for hardware synthesis is SCM, the restriction $N = \#\mathcal{C} = 1$.
None of the five reductions presented here degenerates usefully to a single target, since all of them derive their hardness from the interaction between several targets.
A hardness proof for SCM would therefore have to exploit the internal structure of a single constant.
Since SCM is the simplest one among all CMM variants, we consider a potential \NP-hardness proof to be the most complicated one.
At the same time, a proof of $\text{SCM} \in \mathcal P$ would cleanly separate its complexity from the \NP-hard multi-target variant MCM.

\noindent\textbf{Pipelined problems without a depth bound.}
\Cref{thm:pcmm_main} and \cref{thm:pmcm_NPhard} both fix $X = 2$.
They do \emph{not} imply hardness of the variants in which the depth is unconstrained (or bounded only by $K$), because a solution of larger depth may break soundness by cancellation between operands.

\noindent\textbf{Removing the word size assumption.}
The upper bounds of \cref{sec:upper_bound} rest on Assumption~\ref{ass:poly_W}.
It would be interesting to show that any CMM solution can be transformed into another one with polynomially bounded left shifts and equal length, as this would strengthen the \NP{} upper bound by eliminating the need for a bound on the involved word size.
We expect the corresponding statement for the pipelined problems to be easier, since the depth bound already limits how often a shift can be applied along the generation of the targets.

\section*{Chronology and AI use}
The present work started out with the original FMCAD publication \cite{fiege_optimising_2026} by Nicolai Fiege and Martin Lange as well as a draft of the MCM-FT proof by Théo Cantaloube and Christine Solnon.
Both reductions and pen-and-paper proofs were developed without AI use.

Lean code for all proofs were developed with the AI assistance (Claude by Anthropic).
The degree of AI assistance in proof development and Lean coding evolved during the time, based on the capabilities of the available models.
The first Lean proof (for \cite{fiege_optimising_2026}) started out at approx. 50\,\% of the lines of code written by hand.
AI use progressively increased while working on the project due to the rapid increase in Claude's Math/Lean skills.
The latest Lean proofs were written purely by AI, with only problem definitions and theorem statements written by humans.

We believe that the simultaneous Lean formalisation of all (intermediate) proofs positively impacted the development as follows:
The presented \NP-hardness proofs of CMM, PCMM, PMCM, and MCM are only the final iteration of several other reductions and proofs that were iteratively restricted until we reached row weight 3 (for CMM and PCMM) as well as 3 non-zero CSD digits (for the rest).
Previous iterations had unrestricted row weight (CMM in \cite{fiege_optimising_2026}), row weight 4 (PCMM), or four non-zero digits in CSD form (MCM and PMCM).
All of these reductions are still accessible in the Lean repository.
Giving the AI models access to the code and forcing them to formalise all proofs and ideas positively impacted the prevention of hallucinations and misunderstandings.

\bibliographystyle{plain}
\bibliography{bibliography}

\end{document}